\pdfoutput=1
\documentclass[11pt,a4paper]{article}
\usepackage[T1]{fontenc}
\usepackage{mathpazo}
\usepackage[margin=25mm]{geometry}
\usepackage{amsmath,amssymb,amsthm,mathtools}
\usepackage{graphicx,booktabs,array,xcolor}
\usepackage{natbib}
\setcitestyle{authoryear,round,citesep={,},aysep={}}
\usepackage[colorlinks=true,linkcolor=blue!45!black,citecolor=blue!45!black,urlcolor=blue!45!black]{hyperref}
\usepackage[font=small,labelfont=bf]{caption}
\numberwithin{equation}{section}
\newtheorem{theorem}{Theorem}[section]
\newtheorem{proposition}[theorem]{Proposition}
\newtheorem{corollary}[theorem]{Corollary}
\newtheorem{lemma}[theorem]{Lemma}
\theoremstyle{definition}
\newtheorem{assumption}[theorem]{Assumption}
\newtheorem{definition}[theorem]{Definition}
\newtheorem{problem}[theorem]{Problem}
\newtheorem{example}[theorem]{Example}
\newtheorem{remark}[theorem]{Remark}
\newcommand{\E}{\mathbb{E}}
\newcommand{\cY}{\mathcal{Y}}
\newcommand{\cH}{\mathcal{H}}
\newcommand{\cJ}{\mathcal{J}}

\newcommand{\cL}{\mathcal{L}}
\newcommand{\cS}{\mathcal{S}}
\newcommand{\cA}{\mathcal{A}}
\newcommand{\cT}{\mathcal{T}}
\newcommand{\cX}{\mathcal{X}}
\newcommand{\cK}{\mathcal{K}}

\newcommand{\tF}{\widetilde{F}}
\newcommand{\tU}{\widetilde{U}}
\newcommand{\ind}{\mathbf{1}}
\newcommand{\dd}{\mathrm{d}}

\title{Optimal consumption and portfolio choice with two adjustable spending standards}
\author{Junkee Jeon\thanks{Department of Applied Mathematics, Kyung Hee University, Yongin, Republic of Korea.\newline Email: \mbox{junkeejeon@khu.ac.kr}}}
\date{December 12, 2026}
\hypersetup{
 pdftitle={Optimal consumption and portfolio choice with two adjustable spending standards},
 pdfauthor={Junkee Jeon},
 pdfkeywords={consumption and investment, spending standards, reference dependence, singular control, optimal stopping, free boundary problem, duality approach}
}

\begin{document}
\maketitle

\begin{abstract}
This paper investigates an optimal consumption and investment problem of an
economic agent who has two spending standards: a lower standard that can only
be lowered and an upper standard that can only be raised. Consumption outside
the interval between the two standards incurs a flow utility loss, and a
revision of a standard incurs a utility cost. Using a duality approach, we
transform the problem into a singular control problem with two monotone
controls, and we characterize the preferences for which the two revision
decisions can be separated. For these preferences the dual value function is
expressed as an integral of the value functions of optimal stopping problems,
and the two free boundaries are determined by integral equations. Under a
general class of felicity functions, we provide a verification theorem and
obtain the optimal strategies by establishing a duality theorem. As an
example, we consider convex departure losses and logarithmic felicity with
several cost tiers, and provide the solutions and implications. In particular,
the agent follows the historical maximum and minimum of consumption if and
only if the revision costs do not exceed explicit critical values, and the
risky share decreases as the revision costs increase.
\end{abstract}




\section{Introduction}\label{sec:intro}

This paper investigates an optimal consumption and investment problem of an
economic agent who has two spending standards and can revise them at utility
costs. The lower standard can only be lowered and the upper standard can only
be raised, and consumption outside the interval between the two standards,
which we call the reference interval, is allowed only at a flow utility loss.

There is a growing literature on optimal consumption and portfolio choice in
which the preference of an agent depends on spending standards and a change
of the standards is costly in utility terms. For example, \citet{choi2022}
consider a utility cost of changing the consumption rate itself,
\citet{jeon2026} consider a cost of moving a pair of consumption bounds whose
ratio is fixed, and \citet{huang2026} consider costs that are incurred
whenever the historical maximum or the historical minimum of consumption is
updated. In \citet{huang2026}, the two reference levels are the consumption
records by construction. Thus the agent has to pay the adjustment cost as soon
as consumption goes beyond the range it has visited so far. However, an agent
whose consumption leaves its familiar range may prefer to bear the
inconvenience for some time and to revise the standard only if the departure
turns out to be large or persistent. For example, when wealth falls, a
household can first cut restaurant spending or postpone a holiday and keep
its housing and childcare arrangements, whereas a deeper cut requires a
change of these arrangements, which is much more disruptive. Such differences
across expenditure categories are consistent with the consumption commitments
documented by \citet{chetty2007,chetty2016}. Our model allows the agent to
choose between tolerating a departure and revising a standard, and it reduces
to the model of \citet{huang2026} when consumption is not allowed to leave the
reference interval.

To investigate our problem, we employ the dual martingale approach developed
by \citet{karatzas1987} and \citet{cox1989}. The dual problem is a singular
control problem with two monotone controls, and the associated
Hamilton--Jacobi--Bellman (HJB) equation has two gradient constraints and
three state variables. Since the benefit of raising the upper standard depends
in general on the level of the lower standard, it is difficult to solve this
equation directly. To overcome this difficulty, we first characterize in
Proposition \ref{prop:separation} the preferences for which the two revision
decisions separate once consumption is chosen optimally. For these
preferences we follow \citet{jeonkwak2024} and express the dual value
function as an integral of the value functions of optimal stopping problems,
one for each marginal level of each standard. We show that each stopping
problem is solved by a threshold, which is the unique solution to an integral
equation, and we provide a condition under which the thresholds are ordered
in the level (see Proposition \ref{prop:boundaries} and Lemma
\ref{lem:monotone}). The verification theorem (Theorem
\ref{thm:verification}) is then proved without any smoothness of the dual
value function. When the two free boundaries are strictly decreasing, we show
that the dual value function is indeed a classical solution to the HJB
equation, and we prove the duality theorem (Theorem \ref{thm:duality}), which
provides the optimal consumption, portfolio and revision strategies in
feedback form for a general class of felicity functions.

\begin{figure}[t]
\centering
\includegraphics[width=\textwidth]{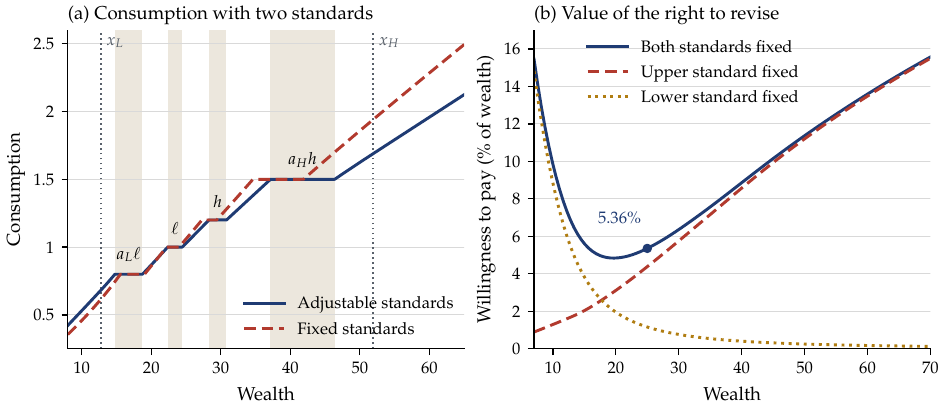}
\caption{Optimal consumption and the value of the right to revise in the
baseline example of Section \ref{sec:policy} (logarithmic felicity, two cost
tiers on each side, inherited standards $\ell=1$ and $h=1.2$). In panel (a),
consumption is plotted against wealth for adjustable and for fixed standards.
The four shaded bands indicate the wealth intervals on which consumption with
adjustable standards stays constant at $a_L\ell$, $\ell$, $h$ and $a_Hh$,
respectively, and the two dotted lines indicate the wealth thresholds $x_L$
and $x_H$ at which a standard is revised. In panel (b), we plot the fraction
of wealth that an agent would pay for the right to revise both standards when
both standards, only the upper standard, or only the lower standard are
fixed.}
\label{fig:summary}
\end{figure}

Based on the solution, we investigate how the shape of the departure loss
changes the consumption and investment behavior of the agent. The main
implications of our results are as follows.
\begin{itemize}
\item For convex departure losses, we can show that the agent follows the
historical maximum and minimum of consumption, as in the record model of
\citet{huang2026}, if and only if the revision costs do not exceed explicit
critical values, which depend only on the marginal loss of the first small
departure and on the market parameters (see Proposition \ref{prop:records}).
In this case the value function coincides with that of the record model, and
otherwise it is strictly larger.
\item If the agent has several adjustment margins whose marginal losses are
increasing, then there are several wealth intervals on which consumption does
not change with wealth, although the number of standards is only two. For
logarithmic felicity and two cost tiers on each side we find up to four such
intervals (see Figure \ref{fig:summary}(a)), and we determine the critical
revision cost at which each of the additional intervals appears.
\item The right to revise the standards has a value even at states where the
agent does not use it. In our baseline example the agent is willing to give up
5.36\% of wealth for this right at a wealth level at which neither standard is
revised (see Figure \ref{fig:summary}(b)). For logarithmic felicity we also
show that, as the revision costs increase, the wealth interval on which
neither standard is revised expands and the risky share decreases (see
Proposition \ref{prop:costs}). On the other hand, the effect on the
probability of low consumption depends on the horizon. In the baseline
example the agent with the right to revise is more likely to have low
consumption after twenty years, but at a low initial wealth this agent is
less likely to have low consumption after one year.
\end{itemize}

Our paper is closely related to the literature on consumption constraints and
on the adjustment of spending standards, which starts from the classical model
of \citet{merton1969,merton1971}. In this literature the admissible or
desirable consumption depends on past consumption through habit formation
\citep{sundaresan1989,constantinides1990}, ratcheting \citep{dybvig1995}, a
drawdown constraint \citep{jeonpark2021}, a downside constraint
\citep{lakner2006} or a habit formation constraint \citep{angoshtari2022}. The
most closely related work is \citet{huang2026}, who consider adjustment costs
with respect to the two historical consumption records and solve the problem
for power utility. We keep their structure of two reference levels, but in our
model it is the agent who decides whether and when a new extreme of
consumption becomes a standard. Since the record model is the special case in
which consumption is restricted to the reference interval, our results also
provide its solution for a general felicity function. \citet{jeon2026} study
adjustable consumption bounds for which the ratio of the upper bound to the
lower bound is fixed. In their model one process moves in both directions and
every movement changes both bounds, and for this reason the dual problem
becomes an optimal switching problem in the sense of \citet{guo2008}. In
contrast, the two standards in our model move outward independently of each
other, and consumption is allowed to leave the interval at a loss. Neither
model is a special case of the other.

Our paper is also related to the literature on preferences in which
consumption is compared with reference levels or commitments.
\citet{chetty2007,chetty2016} show that consumption commitments change risk
preferences and can generate behavior similar to habit formation, and it is
well known from \citet{grossman1990} and \citet{flavin2008} that the
adjustment costs of durable goods and housing make adjustments infrequent.
Portfolio choice problems with reference dependent preferences of the type
proposed by \citet{koszegi2006,koszegi2009} are studied by
\citet{degiorgi2011}, \citet{vanbilsen2020} and \citet{hestrub2022}, and
preferences depending on the past spending maximum are considered by
\citet{guasoni2020}, \citet{deng2022} and \citet{li2024}. \citet{choi2022}
introduce utility costs of changing consumption. We add to this literature by
making a distinction between a temporary departure from a standard and a
permanent revision of the standard.

Our dual problem involves the choice of two monotone processes. Therefore the
mathematical structure is similar to the irreversible investment problems
studied by \citet{pindyck1988}, \citet{dixit1994}, \citet{baldursson1997},
\citet{riedel2011} and \citet{ferrari2015}, where the connection between
singular control and optimal stopping established by \citet{karatzas1984}
plays a central role, and to the reversible investment problems in
\citet{merhi2007} and \citet{federico2014}. There have been many studies on
the continuous time portfolio selection problem with the feature of a
singular control (see \citet{davis1990}, \citet{hepages1993},
\citet{elkaroui1998}, \citet{jeonkookwak2024} and the references therein).
Although the mathematical structure seems to be similar, these problems have
one monotone control or two controls acting on the same state variable,
whereas our dual problem has two monotone controls acting on two different
standards. The separation property in Proposition \ref{prop:separation} is
what allows us to treat them one at a time.

We introduce our model and the optimization problem in Section
\ref{sec:model}. The dual problem, the optimal stopping problems and the
duality theorem are presented in Section \ref{sec:solution}. Section
\ref{sec:implications} provides the examples with convex departure losses and
logarithmic felicity, and discusses the implications of the solution. Finally,
Section \ref{sec:conclusion} concludes the paper. All proofs which are not
given in the main text are provided in Appendix \ref{app:proofs}, and the
explicit formulas and the details of the numerical implementation are provided
in Appendix \ref{app:additional}.

\section{Model}\label{sec:model}

\subsection{Financial market}

We consider a standard continuous time financial market which consists of two
assets: a riskless asset and a risky asset. We assume that the riskless rate
$r>0$ is constant. The price $S_t$ of the risky asset evolves as
\[
 \dd S_t/S_t=\mu\,\dd t+\sigma\,\dd B_t,
\]
where $\mu>r$ and $\sigma>0$ are constants and $(B_t)_{t\ge0}$ is a standard
Brownian motion on a probability space $(\Omega,\mathcal F,\mathbb P)$. The
$\mathbb P$-augmentation of the filtration generated by $B$ is denoted by
$\mathbb F=(\mathcal F_t)_{t\ge0}$. The market is frictionless and dynamically
complete, and the investment opportunity is constant. We make these
assumptions in order to focus on the choice of the spending standards and
its effect on consumption and portfolio choice.

Let $c_t\ge0$ be the consumption rate and $\pi_t$ the amount invested in the
risky asset at time $t$. The wealth process $X^{c,\pi}$ corresponding to
$(c,\pi)$ satisfies
\begin{equation}\label{eq:wealth}
 \dd X^{c,\pi}_t=\bigl(rX^{c,\pi}_t+(\mu-r)\pi_t-c_t\bigr)\,\dd t
 +\sigma\pi_t\,\dd B_t,\qquad X^{c,\pi}_0=x>0.
\end{equation}

\subsection{Spending standards and preferences}\label{sec:preferences}

The agent has two spending standards, a lower standard $\ell$ and an upper
standard $h$, with
\[
 (\ell,h)\in\cS:=\{(\ell,h):0<\ell\le h<\infty\}.
\]
We call $[\ell,h]$ the reference interval. Consumption inside the reference
interval is familiar to the agent. Given the standards, the admissible
consumption rates form a closed interval $\Gamma(\ell,h)\subseteq[0,\infty)$
that contains $[\ell,h]$ and whose endpoints are Borel measurable in
$(\ell,h)$, and consumption at the rate $c$ yields the flow utility
$F(c,\ell,h)$. We say that the reference interval expands when $\ell$
decreases or $h$ increases, and we assume that
$\Gamma(\ell,h)\subseteq\Gamma(\ell',h')$ whenever $\ell'\le\ell$ and
$h'\ge h$. We make the following assumptions on the flow utility.

\begin{assumption}\label{ass:flow}
The function $F$ is Borel measurable and satisfies the following conditions.
\begin{itemize}
\item[(a)] For each $(\ell,h)\in\cS$, the function $c\mapsto F(c,\ell,h)$ is
finite, strictly increasing and concave on $(0,\infty)$. Its value at $c=0$
is the right limit, which may be $-\infty$.
\item[(b)] For each $c>0$, $F(c,\ell,h)\le F(c,\ell',h')$ whenever
$\ell'\le\ell$ and $h'\ge h$.
\item[(c)] There exists a strictly increasing, strictly concave and
continuously differentiable function $U:(0,\infty)\to\mathbb R$ with
$\lim_{c\downarrow0}U'(c)=\infty$ and $\lim_{c\to\infty}U'(c)=0$ such that
\[
 F(c,\ell,h)=U(c)\qquad\text{for }\ell\le c\le h .
\]
\end{itemize}
\end{assumption}

Assumption \ref{ass:flow}(a) states that the agent has monotone preferences
and exhibits risk aversion for given standards. Assumption
\ref{ass:flow}(b) means that an expansion of the reference interval never
lowers the utility of a given consumption rate. By Assumption
\ref{ass:flow}(c) the felicity function $U$ evaluates familiar consumption,
whatever the standards are. Let $I:(0,\infty)\to(0,\infty)$ be the inverse function of $U'$, and let
\[
 \tU(y):=\sup_{c>0}\bigl(U(c)-yc\bigr)=U(I(y))-yI(y),\qquad y>0,
\]
be the convex conjugate of $U$. It is easy to see from Assumption
\ref{ass:flow}(b) and (c) that
\begin{equation}\label{eq:FleU}
 F(c,\ell,h)\le F(c,\ell\wedge c,h\vee c)=U(c)\qquad\text{for all }c>0 .
\end{equation}
In other words, the flow utility never exceeds the felicity function.

For $y>0$, we define the conjugate of the flow utility by
\begin{equation}\label{eq:conjugate}
 \tF(y,\ell,h):=\sup_{c\in\Gamma(\ell,h)}\bigl(F(c,\ell,h)-yc\bigr).
\end{equation}
As will be shown in Section \ref{sec:solution}, the variable $y$ is the
marginal utility of wealth and $\tF$ is the flow payoff in the dual problem.
Since $\ell\in\Gamma(\ell,h)$, we deduce from \eqref{eq:FleU} that
\begin{equation}\label{eq:Ftbounds}
 U(\ell)-y\ell\le\tF(y,\ell,h)\le\tU(y).
\end{equation}
In our model each standard is revised by its own control. In order to solve
the problem by the method of this paper, we need that the gain from raising
the upper standard, after consumption is chosen optimally, is not affected by
the lower standard. This property is formalized as follows.

\begin{definition}\label{def:separable}
We say that the conjugate $\tF$ is separable if
\begin{equation}\label{eq:fourpoint}
 \tF(y,\ell_1,h_1)+\tF(y,\ell_2,h_2)=\tF(y,\ell_1,h_2)+\tF(y,\ell_2,h_1)
\end{equation}
holds for all $y>0$ and all $\ell_1,\ell_2,h_1,h_2$ with
$0<\ell_1,\ell_2\le h_1,h_2<\infty$.
\end{definition}

The preferences whose conjugate is separable are characterized in the
following proposition.

\begin{proposition}\label{prop:separation}
Suppose that Assumption \ref{ass:flow} holds. Then $\tF$ is separable if and
only if there exist functions $a$, $b$, $f_L$ and $f_H$ such that, for all
$(\ell,h)\in\cS$,
\begin{equation}\label{eq:tails}
 \Gamma(\ell,h)=[a(\ell),b(h)],\qquad
 F(c,\ell,h)=\begin{cases}
 f_L(c,\ell),& c\in\Gamma(\ell,h),\ c<\ell,\\
 U(c),&\ell\le c\le h,\\
 f_H(c,h),& c\in\Gamma(\ell,h),\ c>h,
 \end{cases}
\end{equation}
where $b(h)=\infty$ means that $\Gamma(\ell,h)=[a(\ell),\infty)$. In this
case,
\begin{equation}\label{eq:decomposition}
 \tF(y,\ell,h)=\tU(y)-\lambda_L(y,\ell)-\lambda_H(y,h),
\end{equation}
where $\lambda_L,\lambda_H\ge0$ are given by
\begin{align*}
 \lambda_L(y,\ell)&:=\tU(y)-\sup_{a(\ell)\le c\le\ell}
 \bigl(F(c,\ell,\ell)-yc\bigr)\quad\text{for }y>U'(\ell),
 &\lambda_L(y,\ell)&:=0\quad\text{for }y\le U'(\ell),\\
 \lambda_H(y,h)&:=\tU(y)-\sup_{h\le c\le b(h)}
 \bigl(F(c,h,h)-yc\bigr)\quad\text{for }y<U'(h),
 &\lambda_H(y,h)&:=0\quad\text{for }y\ge U'(h).
\end{align*}
\end{proposition}

\begin{proof}
See Appendix \ref{app:separation}.
\end{proof}

Proposition \ref{prop:separation} shows that separability is a restriction
on the tails of the flow utility and on the consumption limits. The floor
of consumption and the utility below the lower standard must not depend on
the upper standard, and the ceiling and the utility above the upper
standard must not depend on the lower standard. The two tails may have
different shapes. We call $\lambda_L$ and $\lambda_H$ the dual losses of the
lower and of the upper side. Note that both dual losses are zero if $I(y)$, the optimal consumption
without the standards, belongs to the reference interval.

\begin{remark}\label{rem:differential}
If $\tF$ is twice continuously differentiable in $(\ell,h)$, then
\eqref{eq:fourpoint} holds if and only if $\partial_{\ell h}\tF=0$. Let
$\hat c$ be an interior maximizer in \eqref{eq:conjugate} and assume that
$F_{cc}<0$ there. From the envelope theorem and the first order condition
$F_c(\hat c,\ell,h)=y$ we have
\[
 \partial_{\ell h}\tF=F_{\ell h}-\frac{F_{\ell c}F_{ch}}{F_{cc}}
 \qquad\text{evaluated at }c=\hat c .
\]
Note that, under Assumption \ref{ass:flow}(c), the last term vanishes
whenever $F$ itself is additive in the two standards. To see this, let
$F(c,\ell,h)=g(c,\ell)+k(c,h)$. Then for $0<c<\ell$ and $h'\ge h$ we have
\[
 F(c,\ell,h')-F(c,\ell,h)=F(c,c,h')-F(c,c,h)=U(c)-U(c)=0,
\]
and the same holds for $c>h$ and the lower standard. Thus, if the endpoints of
$\Gamma(\ell,h)$ are of the form $a(\ell)$ and $b(h)$, the additivity of $F$
is sufficient for the separability of $\tF$ by Proposition
\ref{prop:separation}. What can destroy the separability is a consumption
limit which depends on both standards. For example, $F=U$ with
$\Gamma(\ell,h)=[\ell^2/h,h]$ satisfies Assumption \ref{ass:flow} and the
monotonicity of $\Gamma$, but $\tF$ is not separable.
\end{remark}

\subsection{Revision costs and examples}\label{sec:costs}

We assume that the agent can revise the standards at any time. We denote by
$L_t$ and $H_t$ the
lower and the upper standard at time $t$, after a possible revision at that
time, and by $L_{0-}=\ell$ and $H_{0-}=h$ the inherited standards. The
process $L$ is nonincreasing and the process $H$ is nondecreasing. Let
$P_L,P_H:(0,\infty)\to\mathbb R$ be nondecreasing and continuously
differentiable functions with derivatives $p_L=P_L'$ and $p_H=P_H'$.
Lowering the lower standard from $\ell$ to $\ell'$ costs
$P_L(\ell)-P_L(\ell')$ and raising the upper standard from $h$ to $h'$ costs
$P_H(h')-P_H(h)$, both in utility units. The cumulative revision cost up to
time $t$ is
\begin{equation}\label{eq:cost}
 \Lambda_t:=P_L(\ell)-P_L(L_t)+P_H(H_t)-P_H(h),\qquad \Lambda_{0-}=0 .
\end{equation}
The cost depends only on the levels that have been crossed. A revision in
several steps costs as much as a revision in one step. The agent discounts
utility at the rate $\rho>0$ and evaluates a strategy by
\begin{equation}\label{eq:objective}
 \E\left[\int_0^\infty e^{-\rho t}F(c_t,L_t,H_t)\,\dd t
 -\int_{[0,\infty)}e^{-\rho t}\,\dd\Lambda_t\right],
\end{equation}
where the second integral includes a revision at time zero.

\begin{remark}\label{rem:irreversible}
Utility costs of adjustment are used by \citet{choi2022}, \citet{jeon2026}
and \citet{huang2026}. We assume that revisions are irreversible. This is
the case in the record model, in which a standard is the highest or the
lowest consumption rate that the agent has experienced. If a standard can
move in both directions, the two endpoints of the reference interval
interact and the dual problem is of a different type, see \citet{jeon2026}.
\end{remark}

We now present the specifications that are used in this paper. A summary is given in Table \ref{tab:models}.

\begin{example}\label{ex:record}
Let $\Gamma(\ell,h)=[\ell,h]$ and $F(c,\ell,h)=U(c)$, and let the cost
potentials be $(P_L,P_H)=(\beta U,\alpha U)$ for some constants
$\alpha,\beta\ge0$. In this case $c_s\in[L_s,H_s]\subseteq[L_t,H_t]$ for all
$s\le t$, and thus any admissible pair of standards must satisfy
\[
 L_t\le\ell\wedge\inf_{0\le s\le t}c_s,\qquad
 H_t\ge h\vee\sup_{0\le s\le t}c_s .
\]
Since $H$ is right continuous and nondecreasing, the second inequality also
gives $H_t\ge\lim_{u\downarrow t}\sup_{0\le s\le u}c_s$, and similarly for $L$.
Thus the cost $\Lambda_t$ is minimized at every time by
\[
 L_t=\ell\wedge\lim_{u\downarrow t}\inf_{0\le s\le u}c_s,\qquad
 H_t=h\vee\lim_{u\downarrow t}\sup_{0\le s\le u}c_s,
\]
which are the running minimum and the running maximum of consumption if $c$
is right continuous. With these standards \eqref{eq:objective} becomes the
objective function of \citet{huang2026}, where $U$ is a power utility
function. If $\alpha=0$ or $\beta=0$, this choice of the corresponding standard
is still optimal, but it is not the only one. We note that the conditions of Proposition \ref{prop:separation}
are satisfied with $a(\ell)=\ell$ and $b(h)=h$.
\end{example}

\begin{example}\label{ex:gap}
We now allow consumption to be outside the reference interval, and we
measure a departure by the utility gaps
\[
 d_H:=\bigl(U(c)-U(h)\bigr)^+,\qquad d_L:=\bigl(U(\ell)-U(c)\bigr)^+,
\]
and define
\begin{equation}\label{eq:gapmodel}
 F(c,\ell,h)=U(c)-\Phi_H(d_H)-\Phi_L(d_L),\qquad
 \Phi_i(d)=\int_0^d\kappa_i(s)\,\dd s,\quad i\in\{H,L\}.
\end{equation}
Here $\kappa_i(s)$ is the marginal loss of covering the $s$-th unit of the
gap on side $i$. An agent who uses the least disruptive adjustments first
faces nonnegative and nondecreasing schedules $\kappa_i$. We assume that
$\kappa_H\le K_H<1$ and $\kappa_L\le K_L<\infty$. In the variable $u=U(c)$
the slope of the flow utility is $1+\kappa_L$ below the reference interval,
$1$ inside and $1-\kappa_H$ above. The slope is positive and nonincreasing.
Thus $F$ is strictly increasing and concave in $c$, and Assumption
\ref{ass:flow} holds. By Proposition \ref{prop:separation}, $\tF$ is
separable when consumption is unrestricted, $\Gamma(\ell,h)=[0,\infty)$,
and when consumption is restricted by limits of the form
$\Gamma(\ell,h)=[q_L\ell,q_Hh]$ with $0<q_L\le1\le q_H<\infty$. A constant
schedule $\kappa_i\equiv K_i$ gives a proportional loss, and a schedule with
steps describes a sequence of expenditure categories with increasing
adjustment costs.
\end{example}

\begin{table}[t]
\centering
\caption{Specifications of the consumption limits, the departure loss and
the revision costs. The gaps $d_H$ and $d_L$ are defined in Example
\ref{ex:gap}.}
\label{tab:models}
\small
\begin{tabular}{llll}
\toprule
Specification & $\Gamma(\ell,h)$ & Loss on side $i$ & Treated in\\
\midrule
\citet{merton1969,merton1971} & $[0,\infty)$ & none & benchmark\\
Record model \citep{huang2026} & $[\ell,h]$ & departure excluded
 & Example \ref{ex:recordsolution}\\
Convex losses & $[0,\infty)$ & $\Phi_i(d_i)$ convex & Section \ref{sec:convex}\\
Proportional losses & $[0,\infty)$ & $K_id_i$ & Section \ref{sec:policy}\\
Two cost tiers & $[0,\infty)$ & $k_id_i+(K_i-k_i)(d_i-\delta_i)^+$
 & Sections \ref{sec:log} to \ref{sec:welfare}\\
Gradual losses & $[0,\infty)$ & $K_i(d_i-1+e^{-d_i})$ & Appendix \ref{app:examples}\\
Consumption limits & $[q_L\ell,q_Hh]$ & $K_id_i$ & Appendix \ref{app:examples}\\
\bottomrule
\end{tabular}
\end{table}

\subsection{The agent's utility maximization problem}

\begin{definition}\label{def:admissible}
For given $x>0$ and $(\ell,h)\in\cS$, a strategy $(c,\pi,L,H)$ belongs to the
admissible class $\cA(x,\ell,h)$ if the following conditions hold.
\begin{itemize}
\item[(i)] The processes $c\ge0$ and $\pi$ are $\mathbb F$-progressively
measurable and satisfy $\int_0^t c_s\,\dd s<\infty$ and
$\int_0^t\pi_s^2\,\dd s<\infty$ almost surely for all $t\ge0$.
\item[(ii)] The processes $L$ and $H$ are $\mathbb F$-adapted and right
continuous with left limits, $L$ is nonincreasing, $H$ is nondecreasing,
$(L_{0-},H_{0-})=(\ell,h)$, and almost surely $0<L_t\le H_t<\infty$ and
$c_t\in\Gamma(L_t,H_t)$ for all $t\ge0$.
\item[(iii)] The wealth process in \eqref{eq:wealth} satisfies
$X^{c,\pi}_t\ge0$ for all $t\ge0$ almost surely.
\item[(iv)] $\E\bigl[\int_0^\infty e^{-\rho t}F(c_t,L_t,H_t)^+\,\dd t\bigr]<\infty$.
\end{itemize}
\end{definition}

\begin{problem}\label{prob:primal}
For given $x>0$ and $(\ell,h)\in\cS$, we consider the following utility
maximization problem:
\begin{equation}\label{eq:primal}
 V(x,\ell,h)=\sup_{(c,\pi,L,H)\in\cA(x,\ell,h)}
 \E\left[\int_0^\infty e^{-\rho t}F(c_t,L_t,H_t)\,\dd t
 -\int_{[0,\infty)}e^{-\rho t}\,\dd\Lambda_t\right].
\end{equation}
\end{problem}

Note that $V(x,\ell,h)>-\infty$. The agent can hold all wealth in the
riskless asset, consume at the constant rate $rx$ and expand the reference
interval once at time zero to $[\ell\wedge rx,h\vee rx]$. This strategy is
admissible and its payoff is finite.

Problem \ref{prob:primal} combines the regular control of consumption and
investment with the singular control of the two standards. Our strategy of
solving Problem \ref{prob:primal} consists of the following steps.
\begin{itemize}
\item[(Step 1)] Using the dual martingale approach of \citet{karatzas1987}
and \citet{cox1989}, we replace the wealth dynamics by a static budget
constraint and derive a dual problem, which is a singular control problem
with the two standards as controls.
\item[(Step 2)] When the conjugate $\tF$ is separable, we write the payoff of
every pair of standards as an integral over marginal levels. This leads to
a family of optimal stopping problems, one for each marginal level of a
standard.
\item[(Step 3)] We solve the optimal stopping problems, show that their
stopping times are ordered in the level, and verify that the resulting
standards solve the dual problem. We show that the dual value function is a
classical solution of the HJB equation.
\item[(Step 4)] Finally, we establish the duality theorem and characterize
the optimal strategies.
\end{itemize}

\section{Solution to the optimization problem}\label{sec:solution}

\subsection{Dual problem}\label{sec:dual}

In this subsection we use the dual martingale approach to derive the dual
problem of Problem \ref{prob:primal}. Let us define the market price of
risk and the stochastic discount factor by
\[
 \theta:=\frac{\mu-r}{\sigma},\qquad
 \cH_t:=\exp\Bigl(-\bigl(r+\tfrac12\theta^2\bigr)t-\theta B_t\Bigr).
\]
The following lemma replaces the wealth dynamics \eqref{eq:wealth} by a
static budget constraint.

\begin{lemma}\label{lem:budget}
Let $c\ge0$ be an $\mathbb F$-progressively measurable process with
$\int_0^tc_s\,\dd s<\infty$ almost surely for all $t\ge0$. There exists a
portfolio process $\pi$ satisfying condition {\rm(i)} of Definition
\ref{def:admissible} with $X^{c,\pi}_t\ge0$ for all $t\ge0$ if and only if
\begin{equation}\label{eq:budget}
 \E\left[\int_0^\infty\cH_tc_t\,\dd t\right]\le x .
\end{equation}
If \eqref{eq:budget} holds with equality, the corresponding wealth process
is
\begin{equation}\label{eq:wealthrep}
 X^{c,\pi}_t=\frac{1}{\cH_t}\,\E\left[\int_t^\infty\cH_sc_s\,\dd s\,\Big|\,
 \mathcal F_t\right],\qquad t\ge0 .
\end{equation}
\end{lemma}

\begin{proof}
See Appendix \ref{app:budget}.
\end{proof}

For $y>0$, let us define the dual process
\[
 \cY^y_t:=ye^{\rho t}\cH_t,\qquad
 \dd\cY^y_t=(\rho-r)\cY^y_t\,\dd t-\theta\cY^y_t\,\dd B_t,\quad \cY^y_0=y .
\]
Let $(c,\pi,L,H)\in\cA(x,\ell,h)$ and $y>0$. It follows from
\eqref{eq:budget} and the definition of $\tF$ in \eqref{eq:conjugate} that
\begin{align}
 &\E\left[\int_0^\infty e^{-\rho t}F(c_t,L_t,H_t)\,\dd t
 -\int_{[0,\infty)}e^{-\rho t}\,\dd\Lambda_t\right]\nonumber\\
 &\quad\le\E\left[\int_0^\infty e^{-\rho t}\bigl(F(c_t,L_t,H_t)-\cY^y_tc_t\bigr)\dd t
 -\int_{[0,\infty)}e^{-\rho t}\,\dd\Lambda_t\right]+yx\nonumber\\
 &\quad\le\E\left[\int_0^\infty e^{-\rho t}\tF(\cY^y_t,L_t,H_t)\,\dd t
 -\int_{[0,\infty)}e^{-\rho t}\,\dd\Lambda_t\right]+yx,\label{eq:lagrangian}
\end{align}
where $y$ is the Lagrange multiplier of the budget constraint. When the
expectations in \eqref{eq:lagrangian} are finite, the second inequality holds
with equality if and only if consumption attains the supremum in
\eqref{eq:conjugate} for $\dd t\otimes\dd\mathbb P$ almost every $(t,\omega)$. Since $F(\cdot,\ell,h)$ is
concave and bounded above by $U$, the supremum is attained on a compact
interval. We denote by $\hat c(y,\ell,h)$ its smallest element, which is a
Borel measurable function, and call
\begin{equation}\label{eq:candidate}
 \hat c\bigl(\cY^y_t,L_t,H_t\bigr),\qquad t\ge0,
\end{equation}
the candidate optimal consumption. If $U'(h)\le y\le U'(\ell)$, then
$\hat c(y,\ell,h)=I(y)$.

Let $\Pi(\ell,h)$ be the set of all pairs $(L,H)$ that satisfy condition
(ii) of Definition \ref{def:admissible}, without the requirement on $c$,
and
\begin{equation}\label{eq:finitecost}
 \E\left[\int_{[0,\infty)}e^{-\rho t}\,\dd\Lambda_t\right]<\infty .
\end{equation}
A strategy that violates \eqref{eq:finitecost} has the payoff $-\infty$ by
condition (iv) of Definition \ref{def:admissible}. The inequality
\eqref{eq:lagrangian} leads to the following dual problem.

\begin{problem}\label{prob:dual}
For given $y>0$ and $(\ell,h)\in\cS$, we consider the singular control
problem
\begin{align*}
 J(y,\ell,h)&:=\sup_{(L,H)\in\Pi(\ell,h)}\cJ(y,\ell,h;L,H),\\
 \cJ(y,\ell,h;L,H)&:=\E\left[\int_0^\infty e^{-\rho t}
 \tF(\cY^y_t,L_t,H_t)\,\dd t-\int_{[0,\infty)}e^{-\rho t}\,\dd\Lambda_t\right].
\end{align*}
We call $J$ the dual value function.
\end{problem}

Taking the supremum over $\cA(x,\ell,h)$ in \eqref{eq:lagrangian} yields the
weak duality
\begin{equation}\label{eq:weakduality}
 V(x,\ell,h)\le\inf_{y>0}\bigl(J(y,\ell,h)+yx\bigr).
\end{equation}
We will show in Theorem \ref{thm:duality} that \eqref{eq:weakduality} holds
with equality.

Let $n_1>1$ and $n_2<0$ be the two roots of the quadratic equation
\begin{equation}\label{eq:quadratic}
 \frac{\theta^2}{2}n^2+\Bigl(\rho-r-\frac{\theta^2}{2}\Bigr)n-\rho=0 .
\end{equation}
We make the following assumption. It is a necessary and sufficient
condition for the existence of optimal policies in the problem of
\citet{merton1971} with the felicity function $U$, see Section 3.9 of
\citet{karatzas1998}.

\begin{assumption}\label{ass:merton}
For every $y>0$,
\[
 \int_0^y\eta^{-n_2}I(\eta)\,\dd\eta<\infty .
\]
\end{assumption}

For a measurable function $f$ on $(0,\infty)$ such that
$\E\bigl[\int_0^\infty e^{-\rho t}|f(\cY^y_t)|\,\dd t\bigr]<\infty$ for all $y>0$,
let us denote
\[
 \Xi_f(y):=\E\left[\int_0^\infty e^{-\rho t}f(\cY^y_t)\,\dd t\right].
\]
The following result is Proposition 4.1 in \citet{knudsen1998}, stated in
our notation.

\begin{proposition}\label{prop:knudsen}
Let $f$ be a measurable function on $(0,\infty)$. Then the following
conditions are equivalent.
\begin{itemize}
\item[(i)] $\E\bigl[\int_0^\infty e^{-\rho t}|f(\cY^y_t)|\,\dd t\bigr]<\infty$ for every $y>0$.
\item[(ii)] $\int_0^y\eta^{-n_2-1}|f(\eta)|\,\dd\eta
+\int_y^\infty\eta^{-n_1-1}|f(\eta)|\,\dd\eta<\infty$ for every $y>0$.
\end{itemize}
Under {\rm(i)} or {\rm(ii)}, the following statements are true.
\begin{itemize}
\item[(a)] $\Xi_f$ has the representation
\begin{equation}\label{eq:resolvent}
 \Xi_f(y)=\frac{2}{\theta^2(n_1-n_2)}\left[y^{n_2}\int_0^y\eta^{-n_2-1}
 f(\eta)\,\dd\eta+y^{n_1}\int_y^\infty\eta^{-n_1-1}f(\eta)\,\dd\eta\right].
\end{equation}
\item[(b)] If $f$ is continuous, then $\Xi_f$ is twice continuously
differentiable and
\[
 \frac{\theta^2}{2}y^2\Xi_f''(y)+(\rho-r)y\Xi_f'(y)-\rho\Xi_f(y)+f(y)=0 .
\]
\item[(c)] $\lim_{t\to\infty}e^{-\rho t}\,\E\bigl[|\Xi_f(\cY^y_t)|\bigr]=0$.
\end{itemize}
\end{proposition}

The next lemma collects the bounds that make the dual problem well defined.

\begin{lemma}\label{lem:bounds}
Suppose that Assumptions \ref{ass:flow} and \ref{ass:merton} hold. Let
$(\ell,h)\in\cS$.
\begin{itemize}
\item[(a)] For every $y>0$,
\[
 \int_0^y\eta^{-n_2-1}|\tU(\eta)|\,\dd\eta
 +\int_y^\infty\eta^{-n_1-1}|\tU(\eta)|\,\dd\eta<\infty .
\]
In particular, $\Xi_{|\tU|}(y)<\infty$ for every $y>0$.
\item[(b)] For all $v>0$ and all $\ell'\le\ell$, $h'\ge h$,
\begin{align*}
 \bigl|\tF(v,\ell',h')\bigr|&\le\varkappa(v):=|U(\ell)|+\ell v+|\tU(v)|,\\
 0\le v\,\hat c(v,\ell',h')&\le2\bigl(\tU(v/2)-U(\ell)+\ell v\bigr).
\end{align*}
\item[(c)] For every $y>0$ and $(L,H)\in\Pi(\ell,h)$, the process
$\hat c_t=\hat c(\cY^y_t,L_t,H_t)$ satisfies
\[
 \E\left[\int_0^\infty e^{-\rho t}\bigl|\tF(\cY^y_t,L_t,H_t)\bigr|\,\dd t\right]
 \le\Xi_{\varkappa}(y)<\infty,\qquad
 \E\left[\int_0^\infty\cH_t\hat c_t\,\dd t\right]<\infty,
\]
and $\E\bigl[\int_0^\infty e^{-\rho t}F(\hat c_t,L_t,H_t)^+\,\dd t\bigr]<\infty$.
\end{itemize}
\end{lemma}

\begin{proof}
See Appendix \ref{app:bounds}.
\end{proof}

It follows from Lemma \ref{lem:bounds} that $\cJ(y,\ell,h;L,H)$ is finite
for every $(L,H)\in\Pi(\ell,h)$ and that
$|J(y,\ell,h)|\le\Xi_{\varkappa}(y)$.

\subsection{Singular control and optimal stopping}\label{sec:stopping}

By the dynamic programming principle for singular control (see Chapter VIII
of \citet{fleming2006}), the dual value function is expected to satisfy the
following HJB equation with two gradient constraints:
\begin{equation}\label{eq:hjb}
 \max\Bigl\{\cL J(y,\ell,h)+\tF(y,\ell,h),\ \partial_hJ(y,\ell,h)-p_H(h),\
 -\partial_\ell J(y,\ell,h)-p_L(\ell)\Bigr\}=0,
\end{equation}
where the differential operator $\cL$ is given by
\begin{equation}\label{eq:operator}
 \cL:=\frac{\theta^2}{2}y^2\partial_{yy}+(\rho-r)y\partial_y-\rho .
\end{equation}
The first term in \eqref{eq:hjb} vanishes while both standards are kept
fixed, and the second and the third term vanish when the upper and the
lower standard are revised, respectively. Solving \eqref{eq:hjb} directly
is difficult because the equation has three state variables and a general
inhomogeneous term. Instead, we express the payoff of every pair of
standards as an integral over marginal levels and reduce Problem
\ref{prob:dual} to a family of optimal stopping problems. This idea goes
back to \citet{karatzas1984} and is used for a problem with welfare
constraints in \citet{jeonkwak2024}. We make the following assumption.

\begin{assumption}\label{ass:separable}
The conjugate $\tF$ is separable. For each $y>0$ the dual losses
$\lambda_L(y,\cdot)$ and $\lambda_H(y,\cdot)$ in \eqref{eq:decomposition}
are continuously differentiable, and the functions
\begin{equation}\label{eq:marginalgain}
 q_H(y,z):=-\partial_z\lambda_H(y,z),\qquad
 q_L(y,z):=\partial_z\lambda_L(y,z)
\end{equation}
are continuous on $(0,\infty)^2$.
\end{assumption}

Note that $q_H(y,z)=\partial_h\tF(y,\ell,h)|_{h=z}$ is the marginal gain in
the flow payoff from raising the upper standard at the level $z$, and
$q_L(y,z)=-\partial_\ell\tF(y,\ell,h)|_{\ell=z}$ is the marginal gain from
lowering the lower standard at the level $z$. By Assumption
\ref{ass:flow}(b) and the monotonicity of $\Gamma$, both gains are
nonnegative. It follows from the definition of the dual losses in
Proposition \ref{prop:separation} that
\begin{equation}\label{eq:gainzero}
 q_H(y,z)=0\quad\text{for }y\ge U'(z),\qquad
 q_L(y,z)=0\quad\text{for }y\le U'(z).
\end{equation}
Moreover, for $0<\ell'\le\ell\le h\le h'<\infty$,
\begin{equation}\label{eq:levels}
 \tF(y,\ell',h')=\tF(y,\ell,h)+\int_{\ell'}^{\ell}q_L(y,z)\,\dd z
 +\int_h^{h'}q_H(y,z)\,\dd z .
\end{equation}
Let us define, for $i\in\{H,L\}$ and $y,z>0$,
\begin{equation}\label{eq:psi}
 \Psi(y,\ell,h):=\Xi_{\tF(\cdot,\ell,h)}(y),\qquad
 \psi_i(y,z):=\Xi_{q_i(\cdot,z)}(y),\qquad
 G_i(y,z):=\psi_i(y,z)-p_i(z).
\end{equation}
Note that, since $q_i\ge0$, the function $\psi_i$ is well defined with values in
$[0,\infty]$. Here $\Psi$ is the value of keeping the inherited standards
forever, $\psi_i(y,z)$ is the present value of the gain from the marginal
level $z$, and $G_i(y,z)$ is the net gain from acquiring this level at the
dual state $y$. For $(L,H)\in\Pi(\ell,h)$, let us denote the times at which the level
$z$ is acquired by
\[
 \tau_H(z):=\inf\{t\ge0:H_t\ge z\}\quad(z>h),\qquad
 \tau_L(z):=\inf\{t\ge0:L_t\le z\}\quad(0<z<\ell),
\]
with $\inf\emptyset=\infty$.

\begin{lemma}\label{lem:representation}
Suppose that Assumptions \ref{ass:flow}, \ref{ass:merton} and
\ref{ass:separable} hold. Let $y>0$ and $(\ell,h)\in\cS$.
\begin{itemize}
\item[(a)] We have
\begin{equation}\label{eq:massbound}
 \int_0^\ell\psi_L(y,z)\,\dd z+\int_h^\infty\psi_H(y,z)\,\dd z
 =\Xi_{\tU}(y)-\Psi(y,\ell,h)<\infty .
\end{equation}
\item[(b)] For every $(L,H)\in\Pi(\ell,h)$,
\begin{equation}\label{eq:representation}
\begin{split}
 \cJ(y,\ell,h;L,H)=\Psi(y,\ell,h)
 &+\int_h^\infty\E\Bigl[e^{-\rho\tau_H(z)}G_H\bigl(\cY^y_{\tau_H(z)},z\bigr)
 \ind_{\{\tau_H(z)<\infty\}}\Bigr]\dd z\\
 &+\int_0^\ell\E\Bigl[e^{-\rho\tau_L(z)}G_L\bigl(\cY^y_{\tau_L(z)},z\bigr)
 \ind_{\{\tau_L(z)<\infty\}}\Bigr]\dd z .
\end{split}
\end{equation}
\end{itemize}
\end{lemma}

\begin{proof}
(a) Let $0<\ell'<\ell$ and $h'>h$. It follows from \eqref{eq:levels} and
\eqref{eq:Ftbounds} that
\[
 \int_{\ell'}^{\ell}q_L(v,z)\,\dd z+\int_h^{h'}q_H(v,z)\,\dd z
 =\tF(v,\ell',h')-\tF(v,\ell,h)\le\tU(v)-\tF(v,\ell,h)
\]
for all $v>0$, and the inequality becomes an equality as soon as
$\ell'\le I(v)\le h'$. Letting $\ell'\downarrow0$ and $h'\uparrow\infty$,
replacing $v$ by $\cY^y_t$, and using the monotone convergence theorem,
Tonelli's theorem and Lemma \ref{lem:bounds}, we obtain
\eqref{eq:massbound}.

(b) Since $H$ is nondecreasing and right continuous, $H_t\ge z$ if and only
if $\tau_H(z)\le t$. Similarly, $L_t\le z$ if and only if $\tau_L(z)\le t$.
It follows from \eqref{eq:levels} and \eqref{eq:cost} that
\begin{align*}
 \tF(\cY^y_t,L_t,H_t)&=\tF(\cY^y_t,\ell,h)
 +\int_0^\ell q_L(\cY^y_t,z)\ind_{\{\tau_L(z)\le t\}}\dd z
 +\int_h^\infty q_H(\cY^y_t,z)\ind_{\{\tau_H(z)\le t\}}\dd z,\\
 \Lambda_t&=\int_0^\ell p_L(z)\ind_{\{\tau_L(z)\le t\}}\dd z
 +\int_h^\infty p_H(z)\ind_{\{\tau_H(z)\le t\}}\dd z .
\end{align*}
By Tonelli's theorem and the strong Markov property of $\cY^y$,
\[
 \E\left[\int_0^\infty e^{-\rho t}q_i(\cY^y_t,z)
 \ind_{\{\tau_i(z)\le t\}}\dd t\right]
 =\E\Bigl[e^{-\rho\tau_i(z)}\psi_i\bigl(\cY^y_{\tau_i(z)},z\bigr)
 \ind_{\{\tau_i(z)<\infty\}}\Bigr]\le\psi_i(y,z),
\]
where the inequality holds because $q_i\ge0$. Moreover,
\[
 \E\left[\int_{[0,\infty)}e^{-\rho t}\,\dd\Lambda_t\right]
 =\int_0^\ell p_L(z)\,\E\bigl[e^{-\rho\tau_L(z)}\bigr]\dd z
 +\int_h^\infty p_H(z)\,\E\bigl[e^{-\rho\tau_H(z)}\bigr]\dd z,
\]
with the convention $e^{-\rho\tau}=0$ on $\{\tau=\infty\}$. The gains are
integrable in $z$ by part (a) and the costs are integrable by
\eqref{eq:finitecost}. Subtracting the costs from the gains, we deduce
\eqref{eq:representation}.
\end{proof}

In \eqref{eq:representation} every level $z$ contributes the discounted net
gain at the time at which it is acquired. Motivated by Lemma
\ref{lem:representation}, we consider the following optimal stopping
problems.

\begin{problem}\label{prob:stopping}
Let $\cT$ be the set of all $\mathbb F$-stopping times with values in
$[0,\infty]$. For given $y>0$, $z>0$ and $i\in\{H,L\}$, we consider
\begin{equation}\label{eq:stopping}
 \phi_i(y,z):=\sup_{\tau\in\cT}\E\Bigl[e^{-\rho\tau}G_i\bigl(\cY^y_\tau,z\bigr)
 \ind_{\{\tau<\infty\}}\Bigr].
\end{equation}
\end{problem}

For a fixed $\tau\in\cT$, the map
$z\mapsto\E[e^{-\rho\tau}G_i(\cY^y_\tau,z)\ind_{\{\tau<\infty\}}]$ is lower
semicontinuous by Fatou's lemma and the continuity of $q_i$ and $p_i$. Thus
$\phi_i(y,\cdot)$ is lower semicontinuous and, in particular, Borel
measurable. Lemma \ref{lem:representation} and the definition of $\phi_i$
imply the upper bound
\begin{equation}\label{eq:upperbound}
 J(y,\ell,h)\le\Psi(y,\ell,h)+\int_h^\infty\phi_H(y,z)\,\dd z
 +\int_0^\ell\phi_L(y,z)\,\dd z .
\end{equation}
We will show that \eqref{eq:upperbound} holds with equality. For this
purpose the optimal stopping times of Problem \ref{prob:stopping} must be
ordered in the level $z$. Then the acquired levels form an interval
next to the inherited standards.

\subsection{Solution to the optimal stopping problems}\label{sec:boundaries}

Let $z>0$ be a level such that $\psi_i(y,z)<\infty$ for all $y>0$. Since
$\Xi_1=1/\rho$, the net gain is
$G_i(\cdot,z)=\Xi_{q_i(\cdot,z)-\rho p_i(z)}$. By the strong Markov property,
for every $\tau\in\cT$,
\begin{equation}\label{eq:delay}
 G_i(y,z)-\E\Bigl[e^{-\rho\tau}G_i\bigl(\cY^y_\tau,z\bigr)\ind_{\{\tau<\infty\}}\Bigr]
 =\E\left[\int_0^\tau e^{-\rho t}\bigl(q_i(\cY^y_t,z)-\rho p_i(z)\bigr)\dd t\right].
\end{equation}
Waiting gives up the flow gain $q_i$ and saves the interest $\rho p_i$ on
the revision cost. We make the following assumption on the marginal gains
and the revision costs.

\begin{assumption}\label{ass:gains}
For $i\in\{H,L\}$, the function $p_i$ is continuous and positive,
$\psi_i(y,z)<\infty$ for all $y,z>0$, and the following conditions hold.
\begin{itemize}
\item[(a)] For each $z>0$, the function $y\mapsto q_H(y,z)$ is nonincreasing
with $\lim_{y\downarrow0}q_H(y,z)>\rho p_H(z)$, and the function
$y\mapsto q_L(y,z)$ is nondecreasing with
$\lim_{y\to\infty}q_L(y,z)>\rho p_L(z)$.
\item[(b)] For each $y>0$, the function $z\mapsto q_H(y,z)/p_H(z)$ is
nonincreasing and the function $z\mapsto q_L(y,z)/p_L(z)$ is nondecreasing.
\end{itemize}
\end{assumption}

Assumption \ref{ass:gains}(a) states that raising the upper standard is
more valuable when the marginal utility of wealth is low, that lowering the
lower standard is more valuable when it is high, and that each revision is
worthwhile in sufficiently extreme states. By \eqref{eq:delay}, Assumption
\ref{ass:gains}(b) implies that, whenever it is optimal to acquire a level,
it is also optimal to acquire every level that is closer to the inherited
standard. The following proposition provides the solution to Problem
\ref{prob:stopping}.

\begin{proposition}\label{prop:boundaries}
Suppose that Assumptions \ref{ass:flow}, \ref{ass:merton},
\ref{ass:separable} and \ref{ass:gains}(a) hold. For each $z>0$ there exist
unique $\zeta_H(z)\in(0,U'(z))$ and $\zeta_L(z)\in(U'(z),\infty)$ such that
\begin{align}
 \int_{\zeta_H(z)}^\infty\eta^{-n_1-1}\bigl(q_H(\eta,z)-\rho p_H(z)\bigr)\dd\eta&=0,
 \label{eq:zetaH}\\
 \int_0^{\zeta_L(z)}\eta^{-n_2-1}\bigl(q_L(\eta,z)-\rho p_L(z)\bigr)\dd\eta&=0 .
 \label{eq:zetaL}
\end{align}
The stopping times
\begin{equation}\label{eq:optimaltimes}
 \hat\tau_H(z):=\inf\{t\ge0:\cY^y_t\le\zeta_H(z)\},\qquad
 \hat\tau_L(z):=\inf\{t\ge0:\cY^y_t\ge\zeta_L(z)\}
\end{equation}
are optimal for Problem \ref{prob:stopping}, and the value functions are
\begin{equation}\label{eq:phi}
\begin{aligned}
 \phi_H(y,z)&=\begin{cases}
 G_H(y,z),& y\le\zeta_H(z),\\[2pt]
 G_H(\zeta_H(z),z)\Bigl(\dfrac{y}{\zeta_H(z)}\Bigr)^{n_2},& y>\zeta_H(z),
 \end{cases}\\[4pt]
 \phi_L(y,z)&=\begin{cases}
 G_L(\zeta_L(z),z)\Bigl(\dfrac{y}{\zeta_L(z)}\Bigr)^{n_1},& y<\zeta_L(z),\\[2pt]
 G_L(y,z),& y\ge\zeta_L(z).
 \end{cases}
\end{aligned}
\end{equation}
Moreover, $\phi_i(\cdot,z)$ is continuously differentiable, $\phi_i>0$,
$\phi_i(y,z)>G_i(y,z)$ in the continuation region, and
$q_i(\zeta_i(z),z)>\rho p_i(z)$.
\end{proposition}

\begin{proof}
See Appendix \ref{app:boundaries}.
\end{proof}

The equations \eqref{eq:zetaH} and \eqref{eq:zetaL} can be interpreted as
follows. At the boundary $\zeta_H(z)$, the average of the flow gain
$q_H(\cdot,z)$ over the dual states $\eta\ge\zeta_H(z)$ with the weight
$\eta^{-n_1-1}$ is equal to the interest $\rho p_H(z)$ on the revision cost.
Similarly, at the boundary $\zeta_L(z)$ the average of $q_L(\cdot,z)$ over the
dual states $\eta\le\zeta_L(z)$ with the weight $\eta^{-n_2-1}$ is equal to
$\rho p_L(z)$. In both cases the average is taken over the states in which
the agent waits at the level $z$. Note that these equations determine the
boundaries, and they need not hold at the current dual state when the initial
state is inside a revision region. The
next lemma shows that the free boundaries are ordered.

\begin{lemma}\label{lem:monotone}
Suppose that Assumptions \ref{ass:flow}, \ref{ass:merton},
\ref{ass:separable} and \ref{ass:gains} hold. Then $\zeta_H$ and $\zeta_L$
are continuous and nonincreasing on $(0,\infty)$,
\begin{equation}\label{eq:gap}
 \zeta_H(z)<U'(z)<\zeta_L(z)\quad\text{for all }z>0,\qquad
 \lim_{z\to\infty}\zeta_H(z)=0,\qquad\lim_{z\downarrow0}\zeta_L(z)=\infty,
\end{equation}
and $\psi_i$, $G_i$, $\phi_i$ and $\partial_y\phi_i$ are continuous on
$(0,\infty)^2$.
\end{lemma}

\begin{proof}
See Appendix \ref{app:monotone}.
\end{proof}

\subsection{Solution to the dual problem}\label{sec:dualsolution}

By Lemma \ref{lem:monotone}, for the inherited standards $(\ell,h)$ the
upper level $z>h$ is acquired when the running minimum of the dual process
reaches $\zeta_H(z)$, and the lower level $z<\ell$ when the running maximum
reaches $\zeta_L(z)$. Since $\zeta_H(h)<U'(h)\le U'(\ell)<\zeta_L(\ell)$,
both standards are kept while the dual process stays strictly between
$\zeta_H(h)$ and $\zeta_L(\ell)$. Let us define the generalized inverses
\[
 \zeta_H^{-1}(y):=\sup\{z>0:\zeta_H(z)\ge y\},\qquad
 \zeta_L^{-1}(y):=\inf\{z>0:\zeta_L(z)\le y\},
\]
with $\sup\emptyset=0$ and $\inf\emptyset=\infty$, and the candidate optimal
standards
\begin{equation}\label{eq:optimalstandards}
 H^*_t:=h\vee\zeta_H^{-1}\Bigl(\min_{0\le s\le t}\cY^y_s\Bigr),\qquad
 L^*_t:=\ell\wedge\zeta_L^{-1}\Bigl(\max_{0\le s\le t}\cY^y_s\Bigr),
 \qquad t\ge0 .
\end{equation}
We are now ready to state the verification theorem for the dual problem.

\begin{theorem}\label{thm:verification}
Suppose that Assumptions \ref{ass:flow}, \ref{ass:merton},
\ref{ass:separable} and \ref{ass:gains} hold. Let $y>0$ and
$(\ell,h)\in\cS$.
\begin{itemize}
\item[(a)] The pair $(L^*,H^*)$ in \eqref{eq:optimalstandards} belongs to
$\Pi(\ell,h)$.
\item[(b)] The pair $(L^*,H^*)$ is optimal for Problem \ref{prob:dual}, and
the dual value function is
\begin{equation}\label{eq:dualvalue}
 J(y,\ell,h)=\cJ(y,\ell,h;L^*,H^*)=\Psi(y,\ell,h)
 +\int_h^\infty\phi_H(y,z)\,\dd z+\int_0^\ell\phi_L(y,z)\,\dd z .
\end{equation}
\end{itemize}
\end{theorem}

\begin{proof}
See Appendix \ref{app:verification}.
\end{proof}

\begin{remark}\label{rem:inactive}
If $q_i(y,z)\le\rho p_i(z)$ for all $y>0$ at some level $z$, then
$G_i(\cdot,z)\le0$ by \eqref{eq:delay}, $\phi_i(\cdot,z)=0$, and it is
optimal never to stop in Problem \ref{prob:stopping} for this level. If this holds for all levels of one side, the
corresponding standard is never revised, the corresponding integral in
\eqref{eq:dualvalue} vanishes, and Theorem \ref{thm:verification} remains
valid with $\zeta_H\equiv0$ or $\zeta_L\equiv\infty$. The same formula with
one or both integrals removed gives the dual value function when one or
both standards are fixed exogenously. We use these benchmark problems in
Section \ref{sec:implications}.
\end{remark}

The verification in Theorem \ref{thm:verification} uses only the level
representation and does not require smoothness of $J$. The next proposition
shows that $J$ is a classical solution of the HJB equation \eqref{eq:hjb}
when the free boundaries are strictly decreasing.

\begin{proposition}\label{prop:regularity}
Suppose that the assumptions of Theorem \ref{thm:verification} hold and
that $\zeta_H$ and $\zeta_L$ are strictly decreasing. Then the following
statements are true.
\begin{itemize}
\item[(a)] The derivatives $\partial_yJ$, $\partial_{yy}J$, $\partial_\ell J$,
$\partial_hJ$, $\partial_{y\ell}J$ and $\partial_{yh}J$ exist and are
continuous on $(0,\infty)\times\cS$, with one sided derivatives in $\ell$
and $h$ on the diagonal $\ell=h$.
\item[(b)] We have
\begin{equation}\label{eq:gradients}
\begin{aligned}
 \partial_hJ(y,\ell,h)-p_H(h)&=G_H(y,h)-\phi_H(y,h)\le0,\\
 -\partial_\ell J(y,\ell,h)-p_L(\ell)&=G_L(y,\ell)-\phi_L(y,\ell)\le0,
\end{aligned}
\end{equation}
with equality if and only if $y\le\zeta_H(h)$ and $y\ge\zeta_L(\ell)$,
respectively.
\item[(c)] $J$ satisfies the HJB equation \eqref{eq:hjb}, and
$\cL J+\tF=0$ for $\zeta_H(h)<y<\zeta_L(\ell)$.
\end{itemize}
\end{proposition}

\begin{proof}
See Appendix \ref{app:regularity}.
\end{proof}

Guided by the HJB equation \eqref{eq:hjb}, we define the upper revision
region, the lower revision region and the inaction region in the dual
domain by
\begin{align*}
 \mathrm{UR}^{\rm dual}&:=\{(y,\ell,h):\partial_hJ=p_H(h)\}=\{y\le\zeta_H(h)\},\\
 \mathrm{LR}^{\rm dual}&:=\{(y,\ell,h):-\partial_\ell J=p_L(\ell)\}=\{y\ge\zeta_L(\ell)\},\\
 \mathrm{IR}^{\rm dual}&:=\{(y,\ell,h):\zeta_H(h)<y<\zeta_L(\ell)\}.
\end{align*}
Note that each revision region depends on one standard only. This is the separation
of the two decisions in the dual domain.

\subsection{Duality theorem and optimal strategies}\label{sec:duality}

In this subsection we establish the duality between the value function $V$
of Problem \ref{prob:primal} and the dual value function $J$ of Problem
\ref{prob:dual}, and derive the optimal strategies.

\begin{lemma}\label{lem:budgetidentity}
Suppose that the assumptions of Proposition \ref{prop:regularity} hold. Let
$(\ell,h)\in\cS$ and, for $y>0$, let $(L^*,H^*)$ be given by
\eqref{eq:optimalstandards}.
\begin{itemize}
\item[(a)] For every $y>0$,
\begin{equation}\label{eq:budgetidentity}
 -\partial_yJ(y,\ell,h)=\E\left[\int_0^\infty\cH_t\,
 \hat c\bigl(\cY^y_t,L^*_t,H^*_t\bigr)\dd t\right].
\end{equation}
\item[(b)] $\partial_{yy}J(y,\ell,h)>0$ for every $y>0$.
\item[(c)] $\lim_{y\downarrow0}\partial_yJ(y,\ell,h)=-\infty$ and
$\lim_{y\to\infty}\partial_yJ(y,\ell,h)=0$.
\end{itemize}
\end{lemma}

\begin{proof}
See Appendix \ref{app:budgetidentity}.
\end{proof}

We now state the duality theorem.

\begin{theorem}\label{thm:duality}
Suppose that the assumptions of Proposition \ref{prop:regularity} hold. Let
$x>0$ and $(\ell,h)\in\cS$ be given.
\begin{itemize}
\item[(a)] There exists a unique $y^*=y^*(x,\ell,h)>0$ such that
$x=-\partial_yJ(y^*,\ell,h)$.
\item[(b)] The value function $V$ and the dual value function $J$ satisfy
the duality relationship
\begin{equation}\label{eq:duality}
 V(x,\ell,h)=\inf_{y>0}\bigl(J(y,\ell,h)+yx\bigr)=J(y^*,\ell,h)+y^*x .
\end{equation}
\item[(c)] Let $\cY^*_t:=y^*e^{\rho t}\cH_t$. The optimal standards are
\[
 H^*_t=h\vee\zeta_H^{-1}\Bigl(\min_{0\le s\le t}\cY^*_s\Bigr),\qquad
 L^*_t=\ell\wedge\zeta_L^{-1}\Bigl(\max_{0\le s\le t}\cY^*_s\Bigr).
\]
\item[(d)] The optimal consumption and portfolio are
\begin{equation}\label{eq:optimalpolicy}
 c^*_t=\hat c\bigl(\cY^*_t,L^*_t,H^*_t\bigr),\qquad
 \pi^*_t=\frac{\theta}{\sigma}\,\cY^*_t\,\partial_{yy}J\bigl(\cY^*_t,L^*_t,H^*_t\bigr),
\end{equation}
and the corresponding wealth process is
$X^*_t=-\partial_yJ(\cY^*_t,L^*_t,H^*_t)$.
\end{itemize}
\end{theorem}

\begin{proof}
(a) By Lemma \ref{lem:budgetidentity}, the function
$y\mapsto-\partial_yJ(y,\ell,h)$ is continuous and strictly decreasing from
$\infty$ to $0$. We can conclude that there exists a unique $y^*>0$ such that
$x=-\partial_yJ(y^*,\ell,h)$, and $y^*$ is the unique minimizer of
$J(y,\ell,h)+yx$ over $y>0$.

(b) and (c) Let $(L^*,H^*)$ and $c^*$ be as in the statement of the theorem.
It follows from Lemma \ref{lem:budgetidentity}(a) that
\[
 \E\left[\int_0^\infty\cH_tc^*_t\,\dd t\right]=-\partial_yJ(y^*,\ell,h)=x .
\]
By Lemma \ref{lem:budget}, there exists a portfolio process $\pi^*$ such
that $X^{c^*,\pi^*}_t\ge0$ for all $t\ge0$. Theorem \ref{thm:verification}(a)
and Lemma \ref{lem:bounds}(c) imply that
$(c^*,\pi^*,L^*,H^*)\in\cA(x,\ell,h)$. Since $c^*_t$ attains the supremum in
\eqref{eq:conjugate} at $(\cY^*_t,L^*_t,H^*_t)$ and
$e^{-\rho t}\cY^*_t=y^*\cH_t$, we deduce from Theorem
\ref{thm:verification}(b) and the weak duality \eqref{eq:weakduality} that
\begin{align*}
 V(x,\ell,h)&\ge\E\left[\int_0^\infty e^{-\rho t}F(c^*_t,L^*_t,H^*_t)\,\dd t
 -\int_{[0,\infty)}e^{-\rho t}\,\dd\Lambda^*_t\right]\\
 &=\cJ(y^*,\ell,h;L^*,H^*)+y^*\,\E\left[\int_0^\infty\cH_tc^*_t\,\dd t\right]\\
 &=J(y^*,\ell,h)+y^*x\ge\inf_{y>0}\bigl(J(y,\ell,h)+yx\bigr)\ge V(x,\ell,h),
\end{align*}
where $\Lambda^*$ is the cost process \eqref{eq:cost} of $(L^*,H^*)$. We can conclude that
\eqref{eq:duality} holds and the strategy $(c^*,\pi^*,L^*,H^*)$ is optimal.

(d) By \eqref{eq:wealthrep},
$X^*_t=\cH_t^{-1}\,\E\bigl[\int_t^\infty\cH_sc^*_s\,\dd s\,|\,\mathcal F_t\bigr]$.
For $s\ge t$ the standards satisfy
\[
 H^*_s=H^*_t\vee\zeta_H^{-1}\Bigl(\min_{t\le u\le s}\cY^*_u\Bigr),\qquad
 L^*_s=L^*_t\wedge\zeta_L^{-1}\Bigl(\max_{t\le u\le s}\cY^*_u\Bigr).
\]
That is, the strategy after time $t$ is the strategy \eqref{eq:optimalstandards}
started from the state $(\cY^*_t,L^*_t,H^*_t)$. By the Markov property and
Lemma \ref{lem:budgetidentity}(a),
\[
 X^*_t=-\partial_yJ\bigl(\cY^*_t,L^*_t,H^*_t\bigr),\qquad t\ge0 .
\]
The function $-\partial_yJ$ is continuously differentiable by Proposition
\ref{prop:regularity}, the processes $L^*$ and $H^*$ are monotone, and they
are continuous because $\zeta_H$ and $\zeta_L$ are strictly decreasing. Thus the quadratic covariation of $X^*$ and $B$
is
\[
 \dd[X^*,B]_t=-\partial_{yy}J\bigl(\cY^*_t,L^*_t,H^*_t\bigr)\,\dd[\cY^*,B]_t
 =\theta\,\cY^*_t\,\partial_{yy}J\bigl(\cY^*_t,L^*_t,H^*_t\bigr)\,\dd t,
\]
see Appendix \ref{app:covariation}. On the other hand, \eqref{eq:wealth}
gives $\dd[X^*,B]_t=\sigma\pi^*_t\,\dd t$. Comparing the two expressions, we
see that $\pi^*$ is equal to the right-hand side of \eqref{eq:optimalpolicy}
for $\dd t\otimes\dd\mathbb P$ almost every $(t,\omega)$, and we take this
continuous version.
\end{proof}

Theorem \ref{thm:duality}(a) establishes a one-to-one correspondence between
the dual variable and wealth for given standards. We can therefore define
the wealth thresholds that correspond to the two free boundaries by
\begin{equation}\label{eq:wealththresholds}
 \cX_H(\ell,h):=-\partial_yJ\bigl(\zeta_H(h),\ell,h\bigr),\qquad
 \cX_L(\ell,h):=-\partial_yJ\bigl(\zeta_L(\ell),\ell,h\bigr).
\end{equation}
By \eqref{eq:gap} and Lemma \ref{lem:budgetidentity}(b),
$\cX_L(\ell,h)<\cX_H(\ell,h)$. Since $\zeta_H$ and $\zeta_L$ are strictly
decreasing, we have $\zeta_H^{-1}(\zeta_H(h))=h$ and
$\zeta_L^{-1}(\zeta_L(\ell))=\ell$. Thus $H^*_0>h$ if and only if
$x>\cX_H(\ell,h)$, $L^*_0<\ell$ if and only if $x<\cX_L(\ell,h)$, and both
standards are kept at time zero if
$\cX_L(\ell,h)\le x\le\cX_H(\ell,h)$. If $x=\cX_H(\ell,h)$ or
$x=\cX_L(\ell,h)$, the state is on a free boundary and the size of the
revision at time zero is zero. Although each free boundary in the dual domain
depends on one standard only, the wealth thresholds are obtained from
$-\partial_yJ$, which is the price of the whole consumption plan. Therefore
$\cX_H$ and $\cX_L$ depend on both standards and on both revision costs.

\begin{remark}\label{rem:marginal}
Theorem \ref{thm:duality}(b) and Lemma \ref{lem:budgetidentity}(b) imply
that $V$ is twice continuously differentiable in $x$ with
\[
 \partial_xV(x,\ell,h)=y^*,\qquad
 \partial_{xx}V(x,\ell,h)=-\frac{1}{\partial_{yy}J(y^*,\ell,h)}<0 .
\]
This justifies calling $y$ the marginal utility of wealth. Since
$\theta>0$, the optimal risky investment in \eqref{eq:optimalpolicy} is
strictly positive. The relative risk aversion revealed by the portfolio is
\begin{equation}\label{eq:rra}
 \mathcal R(x,\ell,h):=\frac{\mu-r}{\sigma^2}\,\frac{x}{\pi^*}
 =\frac{x}{y^*\,\partial_{yy}J(y^*,\ell,h)}
 =-\frac{x\,\partial_{xx}V(x,\ell,h)}{\partial_xV(x,\ell,h)} .
\end{equation}
\end{remark}

\section{Departure losses and properties of optimal rules}\label{sec:implications}

In this section, we apply our results in Section \ref{sec:solution} to the
losses in utility gaps of Example \ref{ex:gap}. We first verify the
assumptions for convex losses and characterize when the agent follows the
consumption records. We then consider logarithmic felicity with two cost
tiers on each side, for which the solution is explicit, and present
numerical results on consumption, portfolio choice and the value of the
right to revise.

\subsection{Convex losses and the record rule}\label{sec:convex}

In this subsection we consider the flow utility \eqref{eq:gapmodel} of
Example \ref{ex:gap} when there is no restriction on consumption, i.e.,
$\Gamma(\ell,h)=[0,\infty)$, and we impose the following conditions on the
departure losses and the revision costs.

\begin{assumption}\label{ass:convex}
For each $i\in\{H,L\}$, the loss function $\Phi_i:[0,\infty)\to[0,\infty)$ is
convex and satisfies $\Phi_i(0)=0$ and $\Phi_i(d)>0$ for all $d>0$. Its right
derivative is bounded above by a constant $K_i$ with $K_H<1$ and
$K_L<\infty$. The revision costs are given by
\[
 \rho\,p_i(z)=A_i(z)\,U'(z),\qquad z>0,
\]
for continuous and positive functions $A_H$ and $A_L$ such that $A_H$ is
nondecreasing and $A_L$ is nonincreasing.
\end{assumption}

Since $\rho p_i(z)$ is the interest on the cost of a marginal revision at the
level $z$, the function $A_i(z)$ measures this interest in units of the
marginal utility at the standard. For a constant
$A_i$ we have $P_i=(A_i/\rho)U$, as in Example \ref{ex:record}. For
$y<U'(z)$, let $\hat c_H(y,z)$ be the unique maximizer of
$c\mapsto U(c)-\Phi_H\bigl((U(c)-U(z))^+\bigr)-yc$, and for $y>U'(z)$ let
$\hat c_L(y,z)$ be the unique maximizer of
$c\mapsto U(c)-\Phi_L\bigl((U(z)-U(c))^+\bigr)-yc$. Let us define the marginal
losses at the optimum by
\begin{equation}\label{eq:beta}
 \beta_H(y,z):=1-\frac{y}{U'(\hat c_H(y,z))}\quad\text{for }y<U'(z),\qquad
 \beta_L(y,z):=\frac{y}{U'(\hat c_L(y,z))}-1\quad\text{for }y>U'(z),
\end{equation}
and $\beta_H(y,z):=0$ for $y\ge U'(z)$, $\beta_L(y,z):=0$ for $y\le U'(z)$.
By the first order condition, $\beta_i$ is a slope of $\Phi_i$ at the
optimal gap. Let $\bar\beta_H(z)$ and $\bar\beta_L(z)$ denote the supremum
of the slopes of $\Phi_H$ on $[0,U(\infty)-U(z))$ and of $\Phi_L$ on
$[0,U(z)-U(0+))$, respectively.

\begin{proposition}\label{prop:convex}
Suppose that $U$ satisfies Assumption \ref{ass:flow}(c) and that
Assumptions \ref{ass:merton} and \ref{ass:convex} hold. Then the following
statements are true.
\begin{itemize}
\item[(a)] Assumptions \ref{ass:flow} and \ref{ass:separable} hold, and the
marginal gains are
\[
 q_H(y,z)=U'(z)\,\beta_H(y,z),\qquad q_L(y,z)=U'(z)\,\beta_L(y,z).
\]
\item[(b)] The function $\beta_H$ is nonincreasing in $y$ and in $z$, and
$\beta_L$ is nondecreasing in $y$ and in $z$. Assumption \ref{ass:gains}
holds if and only if
\begin{equation}\label{eq:active}
 A_H(z)<\bar\beta_H(z)\quad\text{and}\quad A_L(z)<\bar\beta_L(z)
 \qquad\text{for all }z>0 .
\end{equation}
\item[(c)] If \eqref{eq:active} holds, the free boundaries $\zeta_H$ and
$\zeta_L$ are strictly decreasing. Thus all the results of Section
\ref{sec:solution} apply. With $T_i(z):=\zeta_i(z)/U'(z)$, the equations
\eqref{eq:zetaH} and \eqref{eq:zetaL} are equivalent to
\begin{align}
 n_1\,T_H(z)^{n_1}\int_{T_H(z)}^\infty t^{-n_1-1}\beta_H\bigl(tU'(z),z\bigr)\dd t&=A_H(z),
 \label{eq:triggerH}\\
 (-n_2)\,T_L(z)^{n_2}\int_0^{T_L(z)}t^{-n_2-1}\beta_L\bigl(tU'(z),z\bigr)\dd t&=A_L(z).
 \label{eq:triggerL}
\end{align}
\end{itemize}
\end{proposition}

\begin{proof}
See Appendix \ref{app:convex}.
\end{proof}

We call $T_H(z)<1$ and $T_L(z)>1$ the normalized triggers. Note that
the left-hand sides of \eqref{eq:triggerH} and \eqref{eq:triggerL} are averages of the
marginal loss with respect to the probability densities
$n_1T^{n_1}t^{-n_1-1}$ on $(T,\infty)$ and $(-n_2)T^{n_2}t^{-n_2-1}$ on
$(0,T)$. That is, $T_H(z)$ is the point at which the average marginal loss over the
normalized dual states above it is equal to the interest $A_H(z)$ on the
revision cost, and $T_L(z)$ is the point at which the average marginal loss
over the normalized dual states below it is equal to $A_L(z)$.
The condition \eqref{eq:active} states that this interest is smaller than
the largest attainable marginal loss. If it fails on one side at every
level, that standard is never revised, see Remark \ref{rem:inactive}.

Let us define, for $\nu\in\{n_1,n_2\}$ and $m>0$,
\begin{equation}\label{eq:upsilon}
 \Upsilon_\nu(m):=\frac{m^\nu-1-\nu(m-1)}{|\nu-1|} .
\end{equation}
The function $\Upsilon_{n_1}$ decreases from $1$ to $0$ on $(0,1]$ and the
function $\Upsilon_{n_2}$ increases from $0$ to $\infty$ on $[1,\infty)$.
The record model is solved by these two functions for a general felicity
function.

\begin{example}\label{ex:recordsolution}
Consider the record model of Example \ref{ex:record} with
$0<\alpha<1/\rho$ and $\beta>0$. Since consumption is restricted to
$[\ell,h]$, we have $\hat c(y,\ell,h)=\ell\vee I(y)\wedge h$ and
\[
 q_H(y,z)=\bigl(U'(z)-y\bigr)^+,\qquad q_L(y,z)=\bigl(y-U'(z)\bigr)^+,\qquad
 \rho p_H=\rho\alpha U',\qquad\rho p_L=\rho\beta U' .
\]
It is easy to check that Assumptions \ref{ass:separable} and \ref{ass:gains}
are satisfied. By computing the integrals in \eqref{eq:zetaH} and
\eqref{eq:zetaL} directly, we obtain
\[
 \zeta_H(z)=T_HU'(z),\qquad\zeta_L(z)=T_LU'(z),
\]
where $T_H\in(0,1)$ and $T_L\in(1,\infty)$ are the unique solutions of
\[
 \Upsilon_{n_1}(T_H)=\rho\alpha,\qquad\Upsilon_{n_2}(T_L)=\rho\beta .
\]
Thus the optimal standards are given by
$H^*_t=h\vee I(\min_{s\le t}\cY^*_s/T_H)$ and
$L^*_t=\ell\wedge I(\max_{s\le t}\cY^*_s/T_L)$, and the optimal consumption is
equal to $H^*_t$ if $T_HU'(H^*_t)\le\cY^*_t\le U'(H^*_t)$, equal to $L^*_t$ if
$U'(L^*_t)\le\cY^*_t\le T_LU'(L^*_t)$, and equal to $I(\cY^*_t)$ otherwise. For
power utility this structure coincides with the one obtained by
\citet{huang2026}. We remark that the upper standard is raised only if
$\rho\alpha<1$.
\end{example}

We now come back to the case of convex losses and ask whether the agent
departs from a standard before revising it. The answer is given in the
following proposition.

\begin{proposition}\label{prop:records}
Suppose that the assumptions of Proposition \ref{prop:convex} and the
condition \eqref{eq:active} hold, and define $k_i:=\Phi_i'(0+)$,
$m_H:=1-k_H$, $m_L:=1+k_L$ and
\begin{equation}\label{eq:Arec}
 A_H^{\rm rec}:=\Upsilon_{n_1}(m_H),\qquad A_L^{\rm rec}:=\Upsilon_{n_2}(m_L).
\end{equation}
Let $V^{\rm rec}$ be the value function of Problem \ref{prob:primal} under the
additional constraint $c_t\in[L_t,H_t]$ for all $t\ge0$.
\begin{itemize}
\item[(a)] Assume that $A_H(h)>A_H^{\rm rec}$. Then $T_H(h)<m_H$, and we can
find an open interval of wealth levels on which neither standard is revised
and the optimal consumption is strictly greater than $h$. In the same way, if
$A_L(\ell)>A_L^{\rm rec}$, then $T_L(\ell)>m_L$ and on some open interval of
wealth levels neither standard is revised and the optimal consumption is
strictly less than $\ell$.
\item[(b)] Assume that $A_H(z)\le A_H^{\rm rec}$ for all $z\ge h$ and
$A_L(z)\le A_L^{\rm rec}$ for all $z\le\ell$. Then the optimal standards are
the consumption records, that is,
\[
 L^*_t=\ell\wedge\inf_{0\le s\le t}c^*_s,\qquad
 H^*_t=h\vee\sup_{0\le s\le t}c^*_s,\qquad t\ge0 .
\]
Consequently, $V^{\rm rec}(x,\ell,h)=V(x,\ell,h)$ for all $x>0$, and the
optimal strategy is not changed by the constraint $c_t\in[L_t,H_t]$.
\item[(c)] Assume that $A_H(z_0)>A_H^{\rm rec}$ for some $z_0\ge h$ or
$A_L(z_0)>A_L^{\rm rec}$ for some $z_0\le\ell$. Then, with positive
probability, there exists a time interval of positive length on which
$c^*_t\notin[L^*_t,H^*_t]$. Moreover,
\[
 V^{\rm rec}(x,\ell,h)<V(x,\ell,h)\qquad\text{for all }x>0 .
\]
\end{itemize}
\end{proposition}

\begin{proof}
See Appendix \ref{app:records}.
\end{proof}

According to Proposition \ref{prop:records}, following the consumption
records can be optimal even if the agent is free to depart from the
standards. By parts (b) and (c), this is the case if and only if
$A_H(z)\le A_H^{\rm rec}$ for all $z\ge h$ and $A_L(z)\le A_L^{\rm rec}$ for
all $z\le\ell$, and this condition is also equivalent to $V^{\rm rec}=V$. Note
that the condition involves all levels which the standards can reach, and not
only the inherited standards (see the example with level dependent costs in
Appendix \ref{app:examples}). What matters for the condition is only $k_i$, the marginal loss of the
first small departure, and the size of the loss for large departures plays no
role. In the case $n_1=2$ and $n_2=-1$ the critical costs are simply
$A_H^{\rm rec}=k_H^2$ and $A_L^{\rm rec}=k_L^2/(2(1+k_L))$. We also note that
$A_i^{\rm rec}=0$ when $\Phi_i$ is differentiable at zero with
$\Phi_i'(0)=0$. In this case, however small the revision cost is, the agent
leaves the standard first and revises it later.

\subsection{Logarithmic felicity and cost tiers}\label{sec:log}

In the rest of this section we take $U(c)=\log c$ and
$P_i(z)=(A_i/\rho)\log z$ for constants $A_i>0$. Then $\rho p_i(z)=A_i/z$,
which means that the agent pays the utility cost $A_i$ per year for each unit
by which the logarithm of a standard is changed. If consumption and both
standards are multiplied by the same positive constant, the flow utility
changes only by an additive constant, and the gaps and the revision costs
remain the same. Due to this homogeneity, the marginal losses are functions
of $t=yz$ alone, say $\beta_i(y,z)=B_i(yz)$, and the normalized triggers do
not depend on $z$. Therefore the free boundaries are given by
\begin{equation}\label{eq:logboundaries}
 \zeta_H(z)=\frac{T_H}{z},\qquad\zeta_L(z)=\frac{T_L}{z},\qquad
 \cA_H(T_H)=A_H,\qquad\cA_L(T_L)=A_L,
\end{equation}
where $\cA_H$ and $\cA_L$ are defined, in view of \eqref{eq:triggerH} and
\eqref{eq:triggerL}, by
\begin{equation}\label{eq:averages}
 \cA_H(T):=n_1T^{n_1}\int_T^\infty t^{-n_1-1}B_H(t)\,\dd t,\qquad
 \cA_L(T):=(-n_2)T^{n_2}\int_0^Tt^{-n_2-1}B_L(t)\,\dd t .
\end{equation}
Since $B_H$ is nonincreasing and $B_L$ is nondecreasing, $\cA_H$ is
nonincreasing and $\cA_L$ is nondecreasing. It follows that $T_H$ decreases as
the cost $A_H$ increases and $T_L$ increases as the cost $A_L$ increases,
whereas the trigger of one side is not affected by the cost of the other
side.

We now specify the departure loss. On side $i$ the agent can cover up to
$\delta_i>0$ units of the utility gap by a less disruptive adjustment at
the marginal loss $k_i$. The remaining gap has the marginal loss $K_i\ge
k_i$. With $0<k_i\le K_i$ and $K_H<1$, the smallest flow loss is
\begin{equation}\label{eq:tiers}
 \Phi_i(d)=\min_{0\le u\le\delta_i\wedge d}\bigl(k_iu+K_i(d-u)\bigr)
 =k_id+(K_i-k_i)(d-\delta_i)^+ .
\end{equation}
Note that the capacity $\delta_i$ is available at every date and the
allocation adds no state variable. For $K_i=k_i$ the loss is proportional. Let
\begin{gather*}
 a_H:=e^{\delta_H}>1,\qquad a_L:=e^{-\delta_L}<1,\\
 m_H:=1-k_H,\qquad M_H:=1-K_H,\qquad m_L:=1+k_L,\qquad M_L:=1+K_L .
\end{gather*}
The capacity of the cheap adjustment is used up when consumption is equal to
$a_Hh$ on the upper side and to $a_L\ell$ on the lower side. Hence the flow
utility has four kinks, two at the standards and two at these levels. At a
kink the left and the right marginal utilities are different, and the optimal
consumption remains at the kink as long as the dual variable is between them.
For fixed standards with $0<\ell<h$, the corresponding ranges of the dual
variable are as follows.
\begin{center}
\begin{tabular}{lll}
\toprule
 & At the standard & At the capacity limit\\
\midrule
Upper side & $c=h$ for $m_H\le yh\le1$ & $c=a_Hh$ for $M_H/a_H\le yh\le m_H/a_H$\\
Lower side & $c=\ell$ for $1\le y\ell\le m_L$ & $c=a_L\ell$ for $m_L/a_L\le y\ell\le M_L/a_L$\\
\bottomrule
\end{tabular}
\end{center}
Outside these ranges $y\hat c$ is equal to the slope of the flow utility with
respect to $\log c$. By Proposition \ref{prop:convex}(a), the marginal losses are
\begin{equation}\label{eq:tiergains}
\begin{aligned}
 B_H(t)&=(1-t)^+-(m_H-t)^++(m_H-a_Ht)^+-(M_H-a_Ht)^+,\\
 B_L(t)&=(t-1)^+-(t-m_L)^++(a_Lt-m_L)^+-(a_Lt-M_L)^+,
\end{aligned}
\end{equation}
and the candidate optimal consumption satisfies
\begin{equation}\label{eq:logconsumption}
 y\,\hat c(y,\ell,h)=1-B_H(yh)+B_L(y\ell).
\end{equation}
Note that each term in \eqref{eq:tiergains} is a hinge function, for which the
integrals in \eqref{eq:averages} are elementary. For $s>0$, let
\begin{equation}\label{eq:hinge}
\begin{aligned}
 \cK^{\rm tr}_H(s,T)&:=\frac{(n_1-1)s+T^{n_1}s^{1-n_1}-n_1T}{n_1-1}\,\ind_{\{T<s\}},\\
 \cK^{\rm tr}_L(s,T)&:=\frac{T^{n_2}s^{1-n_2}-n_2T-(1-n_2)s}{1-n_2}\,\ind_{\{T>s\}} .
\end{aligned}
\end{equation}
Then
\begin{equation}\label{eq:tieraverage}
\begin{aligned}
 \cA_H(T)&=\cK^{\rm tr}_H(1,T)-\cK^{\rm tr}_H(m_H,T)+\cK^{\rm tr}_H(m_H,a_HT)
 -\cK^{\rm tr}_H(M_H,a_HT),\\
 \cA_L(T)&=\cK^{\rm tr}_L(1,T)-\cK^{\rm tr}_L(m_L,T)+\cK^{\rm tr}_L(m_L,a_LT)
 -\cK^{\rm tr}_L(M_L,a_LT).
\end{aligned}
\end{equation}
For $n_1=2$ and $n_2=-1$ we have $\cK^{\rm tr}_H(s,T)=((s-T)^+)^2/s$ and
$\cK^{\rm tr}_L(s,T)=((T-s)^+)^2/(2T)$. Since $\cA_H(0+)=K_H$ and
$\cA_L(\infty)=K_L$, the condition \eqref{eq:active} reads $0<A_i<K_i$.
The dual value function, the wealth and the portfolio are also explicit.
By Appendix \ref{app:logformulas},
\begin{equation}\label{eq:logwealth}
 x=\frac{Z(y)}{\rho y},\qquad
 \frac{\pi^*}{x}=\frac{\theta}{\sigma}\Bigl(1-\frac{yZ'(y)}{Z(y)}\Bigr),\qquad
 Z(y):=1-R_H(yh)+R_L(y\ell),
\end{equation}
where $R_H$ and $R_L$ are given in closed form in \eqref{eq:Rfunctions}.

The next proposition determines when the capacity limit of the cheap
adjustment affects the optimal strategy.

\begin{proposition}\label{prop:tiers}
Let $U(c)=\log c$ and $P_i(z)=(A_i/\rho)\log z$, and suppose that $\Phi_i$
is the loss in \eqref{eq:tiers} with $0<k_i<K_i$. For $i\in\{H,L\}$ we define
\begin{equation}\label{eq:Ae}
 A_i^{e}:=k_i-a_i^{-\nu_i}\bigl(k_i-\Upsilon_{\nu_i}(m_i)\bigr),
\end{equation}
where $\nu_H:=n_1$ and $\nu_L:=n_2$. Then $0<A_i^{\rm rec}<A_i^e<k_i$, and the
following statements hold.
\begin{itemize}
\item[(a)] If $0<A_i\le A_i^e$, then the trigger $T_i$, the value function and
the optimal strategy do not change for any initial state when $K_i$ is
replaced by $k_i$.
\item[(b)] If $A_i^e<A_i<K_i$, then we can find a nonempty open interval of
wealth levels on which neither standard is revised and the optimal
consumption is equal to the capacity limit, that is, to $a_Hh$ when $i=H$ and
to $a_L\ell$ when $i=L$. On this interval the agent's marginal propensity to
consume out of wealth is zero, whereas the amount invested in the risky asset
is strictly positive.
\end{itemize}
\end{proposition}

\begin{proof}
See Appendix \ref{app:tiers}.
\end{proof}

When $n_1=2$ and $n_2=-1$, the critical costs in \eqref{eq:Ae} reduce to
$A_H^e=k_H(1-m_H/a_H^2)$ and $A_L^e=k_L-a_Lk_L(2+k_L)/(2m_L)$. We can see from
Proposition \ref{prop:tiers} that, on each side, there are three cases
according to the size of the revision cost. If $A_i\le A_i^{\rm rec}$, the
agent revises the standard before consumption departs from it. If
$A_i^{\rm rec}<A_i\le A_i^e$, consumption departs from the standard, but the
revision takes place before the cheap adjustment is used up. If $A_i>A_i^e$,
consumption reaches the capacity limit and remains there on a wealth
interval. It is worth noting that for $k_i\le A_i<K_i$ the standard is revised
only because of the second tier, since under the proportional loss $k_id$ the
agent would never revise it. The same argument works for an arbitrary number
of tiers, which gives the following corollary.

\begin{corollary}\label{cor:counting}
Let $0<\ell<h$ and $0<A_i<K_i$. Assume that, on side $i$, the loss $\Phi_i$
is piecewise linear, that its slopes are $0<k_{i1}<\dots<k_{in_i}=K_i$, and
that the slope changes at the gaps $0<\delta_{i1}<\dots<\delta_{i,n_i-1}$. We
write $a_{ij}:=e^{\delta_{Hj}}$ for $i=H$ and $a_{ij}:=e^{-\delta_{Lj}}$ for
$i=L$, and we set $u_{Hj}:=(1-k_{Hj})/a_{Hj}$ and
$u_{Lj}:=(1+k_{Lj})/a_{Lj}$. Then the number of maximal wealth intervals with
positive length on which the optimal initial consumption
$c^*_0=\hat c(y^*,L^*_0,H^*_0)$ in \eqref{eq:optimalpolicy} is constant is
equal to
\[
 2+\sum_{i\in\{H,L\}}\sum_{j=1}^{n_i-1}\ind_{\{A_i>\cA_i(u_{ij})\}},
\]
where $\cA_i$ is the function in \eqref{eq:averages} corresponding to the
marginal loss of side $i$.
\end{corollary}

\begin{proof}
See Appendix \ref{app:tiers}.
\end{proof}

Corollary \ref{cor:counting} shows that the number of intervals of constant
consumption need not equal the number of reference levels. With two
standards and $n_H+n_L$ cost tiers there can be up to $n_H+n_L$ such
intervals, and adjustment margins beyond the revision trigger have no
effect on the optimal strategy. In the boundary case $A_i=\cA_i(u_{ij})$ the
dual state can reach $u_{ij}$, but no interval of positive length is added.

\subsection{Consumption and portfolio rules}\label{sec:policy}

We now present a numerical example of our model. The annual market
parameters are
\[
 r=0.04,\qquad\mu=0.08,\qquad\sigma=0.2,\qquad\rho=0.04,
\]
so that $\theta=0.2$, $n_1=2$ and $n_2=-1$. The inherited standards are
$\ell=1$ and $h=1.2$. That is, consumption and wealth are measured in units of
the lower standard, and the riskless income $rx$ of the wealth $x=25$, which
is the initial wealth in the examples below, equals the lower standard. The parameters of the departure losses and
the revision costs are given in Table \ref{tab:parameters}. The cheap
adjustment allows consumption to fall to $0.8\ell$ or to rise to $1.25h$
before the higher marginal loss applies. The parameters are illustrative
and are not estimated from household data. Table \ref{tab:parameters} also
reports the critical costs of Propositions \ref{prop:records} and
\ref{prop:tiers}. Note that both revision costs exceed $A_i^e$. Thus on each
side consumption departs from the standard and reaches the capacity limit
before the standard is revised.

\begin{table}[t]
\centering
\caption{Baseline departure losses and revision costs, and the critical
costs $A_i^{\rm rec}$ in \eqref{eq:Arec} and $A_i^e$ in \eqref{eq:Ae}.}
\label{tab:parameters}
\small
\begin{tabular}{lcccccc}
\toprule
Side & $k_i$ & $K_i$ & $a_i$ & $A_i$ & $A_i^{\rm rec}$ & $A_i^e$\\
\midrule
Upper & 0.1 & 0.3 & 1.25 & 0.15 & 0.01 & 0.0424\\
Lower & 0.12 & 0.5 & 0.8 & 0.16 & 0.0064 & 0.0291\\
\bottomrule
\end{tabular}
\end{table}

\begin{figure}[t]
\centering
\includegraphics[width=\textwidth]{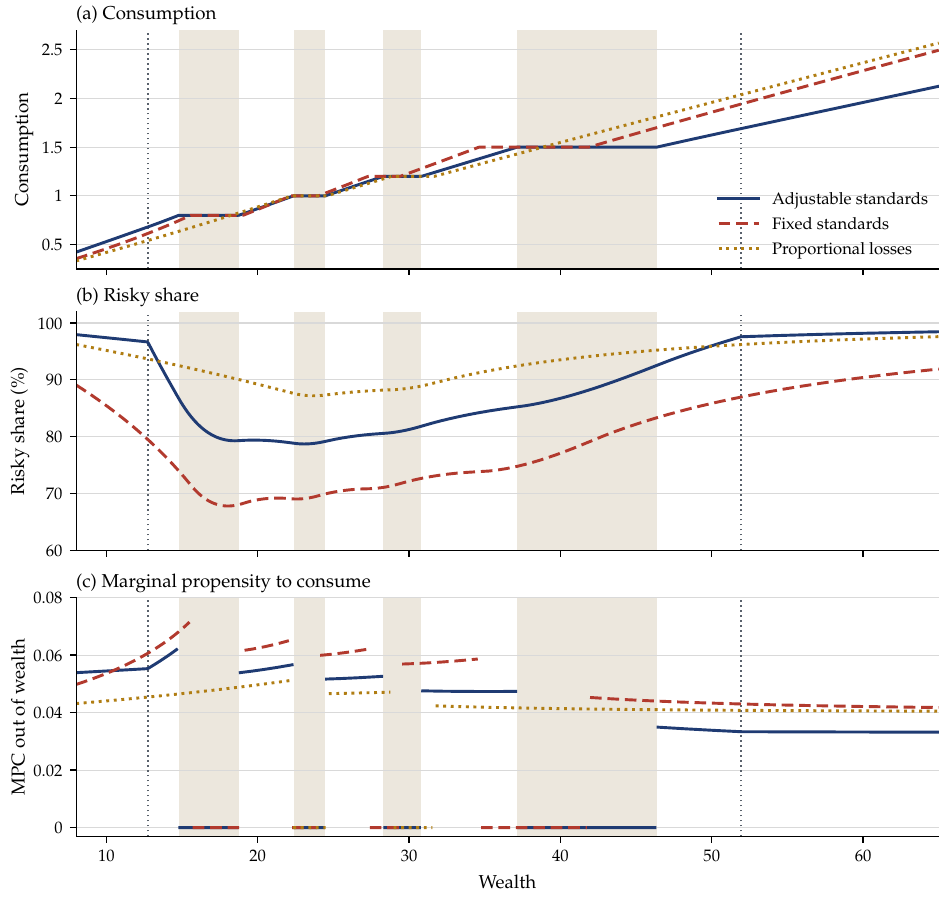}
\caption{Optimal consumption, risky share and marginal propensity to
consume out of wealth for inherited standards $\ell=1$ and $h=1.2$. The
shaded bands are the four intervals of constant consumption in the baseline
with adjustable standards, and the dotted lines are its wealth thresholds
$x_L$ and $x_H$. The agent with fixed standards has the baseline flow
utility. The agent with proportional losses has $K_i=k_i$ and the baseline
revision costs. The MPC is computed on the smooth segments of the
consumption rule.}
\label{fig:policy}
\end{figure}

The normalized triggers are $T_H=0.4971$ and $T_L=2.2043$, and the wealth
thresholds in \eqref{eq:wealththresholds} are $x_L:=\cX_L(1,1.2)=12.732$
and $x_H:=\cX_H(1,1.2)=51.9306$. Both standards are kept between these
wealth levels. Figure \ref{fig:policy} shows consumption, the risky share
$\pi^*/x$ and the marginal propensity to consume (MPC) out of wealth for
three specifications. The first is the baseline with adjustable standards.
The second has the same flow utility and the same inherited standards, but
the standards are fixed forever. The third has proportional losses,
$K_i=k_i$, and the same revision costs. In this case $A_i>k_i$ and the
standards are never revised, see Remark \ref{rem:inactive}. The comparison
with fixed standards isolates the effect of the right to revise, and the
comparison with proportional losses isolates the effect of the second cost
tier.

The baseline has four intervals of constant consumption, which are listed
in Table \ref{tab:plateaus}. Two of them are at the inherited standards and
two are at the capacity limits outside the reference interval. At a wealth
of $16$ a small windfall leaves consumption at $0.8$. At a wealth of $20$
it raises consumption, and at a wealth of $23$ the response is zero again
because consumption has reached the lower standard. Thus the response to a
windfall alternates between zero and positive values before either
standard is revised. With proportional losses there are only the two
intervals at the standards.

\begin{table}[t]
\centering
\caption{Intervals of constant consumption in the baseline with adjustable
standards.}
\label{tab:plateaus}
\small
\begin{tabular}{lcc}
\toprule
Adjustment margin & Consumption & Wealth interval\\
\midrule
Capacity limit below the lower standard & 0.8 & $[14.7672,\,18.739]$\\
Lower standard & 1 & $[22.3644,\,24.4544]$\\
Upper standard & 1.2 & $[28.2945,\,30.8175]$\\
Capacity limit above the upper standard & 1.5 & $[37.1478,\,46.3624]$\\
\bottomrule
\end{tabular}
\end{table}

The risky investment is positive on these intervals although the MPC is
zero, see Proposition \ref{prop:tiers}(b). By \eqref{eq:rra}, the risky
share depends on the sensitivity of the price of the whole consumption plan
to the marginal utility of wealth, and not on the local response of
consumption. At $x=23$ all three agents consume $1$ and have a zero MPC.
Their risky shares are nevertheless $78.7189\%$ with adjustable standards,
$69.0842\%$ with fixed standards and $87.3053\%$ with proportional losses.
Future consumption opportunities distinguish the portfolios even when
current consumption and its local response to wealth coincide. The second
cost tier lowers the risky share at $x=23$ relative to proportional losses,
and the right to revise raises it relative to fixed standards. The ranking
of the three risky shares is not the same at every wealth level. At a
wealth of $60$ the baseline share is $98.1939\%$ and exceeds the share
$97.1774\%$ under proportional losses.

\subsection{Effects of the revision costs}\label{sec:comparative}

We have seen in Section \ref{sec:log} that $T_H$ decreases in $A_H$, $T_L$
increases in $A_L$, and the trigger of one side does not depend on the cost
of the other side. In the wealth domain, however, both thresholds
$x_H:=\cX_H(\ell,h)$ and $x_L:=\cX_L(\ell,h)$ depend on both costs. The
following proposition provides the comparative statics of the wealth
thresholds and of the risky share with respect to the revision costs.

\begin{proposition}\label{prop:costs}
Let $U(c)=\log c$ and $P_i(z)=(A_i/\rho)\log z$ with constants $A_i>0$, and
suppose that Assumption \ref{ass:convex} and \eqref{eq:active} hold. Let
$(\ell,h)\in\cS$ and $\Delta(y):=Z(y)-yZ'(y)$, where $Z$ is the function in
\eqref{eq:logwealth}.
\begin{itemize}
\item[(a)] The wealth threshold $x_H$ is strictly increasing in $A_H$ and in
$A_L$, and the wealth threshold $x_L$ is strictly decreasing in $A_H$ and in
$A_L$.
\item[(b)] Let $x\in(x_L,x_H)$ and let $y$ be the dual variable with
$x=Z(y)/(\rho y)$. Then $n_2<y\Delta'(y)/\Delta(y)<n_1$, and the derivatives
of the risky share with respect to the revision costs for fixed $x$ are given
by
\begin{equation}\label{eq:sharederivative}
\begin{aligned}
 \frac{\partial}{\partial A_H}\log\frac{\pi^*}{x}
 &=-\Bigl(\frac{yh}{T_H}\Bigr)^{n_2}\frac{1}{\Delta(y)}
 \Bigl(\frac{y\Delta'(y)}{\Delta(y)}-n_2\Bigr)<0,\\
 \frac{\partial}{\partial A_L}\log\frac{\pi^*}{x}
 &=\Bigl(\frac{y\ell}{T_L}\Bigr)^{n_1}\frac{1}{\Delta(y)}
 \Bigl(\frac{y\Delta'(y)}{\Delta(y)}-n_1\Bigr)<0 .
\end{aligned}
\end{equation}
In particular, the risky share at a given wealth level in $(x_L,x_H)$ is
strictly decreasing in $A_H$ and in $A_L$.
\end{itemize}
\end{proposition}

\begin{proof}
See Appendix \ref{app:costs}.
\end{proof}

\begin{figure}[t]
\centering
\includegraphics[width=\textwidth]{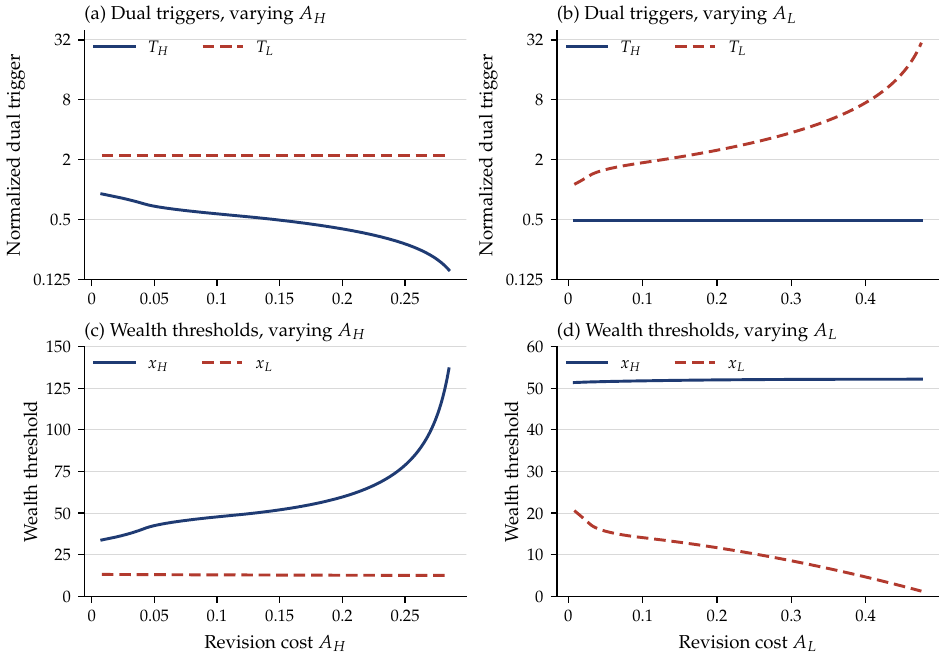}
\caption{Effects of the revision costs. Panels (a) and (c) vary $A_H$ and
panels (b) and (d) vary $A_L$. The top panels show the normalized triggers
$T_H$ and $T_L$ on a logarithmic scale, and the bottom panels show the
wealth thresholds $x_H$ and $x_L$ for inherited standards $\ell=1$ and
$h=1.2$. All other parameters keep their baseline values.}
\label{fig:comparative}
\end{figure}

We can see from Proposition \ref{prop:costs} that a higher revision cost on
either side enlarges the wealth interval $(x_L,x_H)$ on which both standards
are kept, and that it lowers the risky share at every wealth level in this
interval. In other words, an agent for whom future revisions are cheaper
takes more risk at the same wealth level. Figure \ref{fig:comparative}
illustrates these results by varying one revision cost and keeping all other
parameters at their baseline values.

As $A_H$ increases from $0.03$ to $0.15$ and $0.27$, $x_H$ increases from
$37.6653$ to $51.9306$ and $98.8019$, and $x_L$ decreases from $13.0436$ to
$12.732$ and $12.5379$, although $T_L$ does not change. Similarly, as $A_L$
increases from $0.04$ to $0.16$ and $0.4$, $x_L$ decreases from $16.2221$ to
$12.732$ and $4.6334$, while $x_H$ increases from $51.565$ to $51.9306$ and
$52.166$. At the wealth level $x=25$ the risky share decreases from
$85.5102\%$ to $79.4856\%$ and $74.6596\%$ for the three values of $A_H$, and
from $85.8115\%$ to $79.4856\%$ and $75.0781\%$ for the three values of
$A_L$.

\subsection{Simulated consumption and wealth}\label{sec:simulation}

\begin{figure}[t]
\centering
\includegraphics[width=\textwidth]{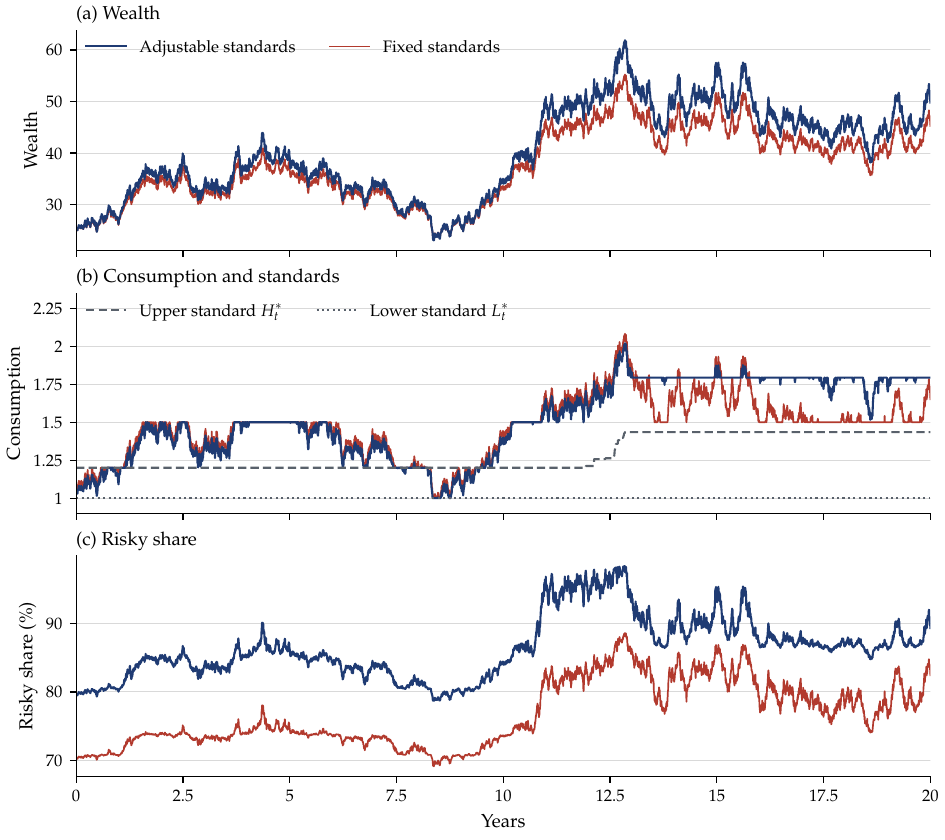}
\caption{One simulated path over twenty years starting from the initial wealth
$25$. The agent with adjustable standards and the agent with fixed standards
face the same Brownian path. In panel (b), we plot the consumption of the two
agents together with the standards $L^*_t$ and $H^*_t$ of the agent with
adjustable standards. All strategies are evaluated at 252 dates per year.}
\label{fig:paths}
\end{figure}

We simulate twenty years from the initial wealth $x=25$. The dual process
is simulated exactly, the standards follow \eqref{eq:optimalstandards} and
wealth, consumption and the risky share are given by the feedback formulas
of Theorem \ref{thm:duality}. The agent with fixed standards faces the same
Brownian path and has the same flow utility. Its dual variable is chosen
separately to clear the budget at the same initial wealth. Both agents
continue to optimize after year twenty. Figure \ref{fig:paths} shows one
path. We can see that the times at which consumption changes and the times
at which the standards are revised are different. In particular, consumption
stays above the upper standard for a long time before the standard is finally
raised around year twelve, and the two agents consume differently once the
revision has taken place.

\begin{figure}[t]
\centering
\includegraphics[width=\textwidth]{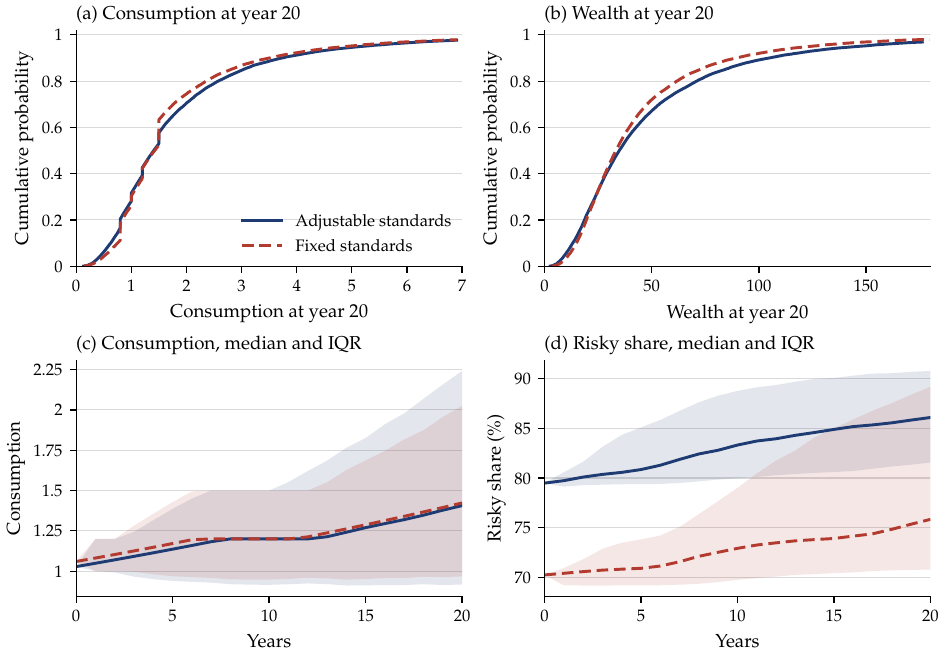}
\caption{Simulated distributions with adjustable and with fixed standards
under the same flow utility. Panels (a) and (b) show the distribution
functions of consumption and wealth at year twenty, truncated at $7$ and
$180$. Panels (c) and (d) show the median and the interquartile range
(IQR) across paths at annual dates. The bands describe the dispersion
across paths and are not confidence intervals.}
\label{fig:distributions}
\end{figure}

To examine the distribution of outcomes, we generate $20{,}000$ paths, which
consist of $10{,}000$ antithetic pairs, and report the results in Figure
\ref{fig:distributions} and Table \ref{tab:simulation}. Compared with the
agent with fixed standards, the agent with the right to revise has a higher
median wealth at year twenty ($34.8712$ against $33.3047$), and the
distribution of consumption is more dispersed. The 5th
percentile of consumption is $0.4575$ compared with $0.5362$, and the 95th
percentile is $5.1832$ compared with $4.8966$. The median
risky share is $86.0925\%$ compared with $75.8325\%$. The probability that
consumption at year twenty is below $0.8$ is $16.595\%$ with adjustable
standards and $11.22\%$ with fixed standards. The corresponding exact probabilities in continuous time, which are
obtained in Appendix \ref{app:numerics} from the joint distribution of the
dual process and its running maximum, are $16.5546\%$ and $11.2156\%$. We
should note, however, that this ordering does not follow from the higher risky
share alone. With the right to revise, the dual variable which clears the
budget and the future lower standard are both different, and the comparison
can go in either direction. For example, at the initial wealth $x=16$ both
agents consume $0.8$ at time zero, and the risky share is $82.3079\%$ with
adjustable standards and $70.2422\%$ with fixed standards. Nevertheless, the
probability that consumption is below $0.8$ after one year is $30.0233\%$
with adjustable standards and $38.4368\%$ with fixed standards, whereas after
twenty years it is $40.9313\%$ and $31.1855\%$, respectively. The ordering is
reversed at a horizon of about $2.2$ years.

\begin{table}[t]
\centering
\caption{Simulated outcomes at year twenty from the initial wealth $25$.
Standard errors in parentheses are computed from the $10{,}000$ antithetic
pair averages.}
\label{tab:simulation}
\small
\begin{tabular}{lcc}
\toprule
Outcome & Adjustable standards & Fixed standards\\
\midrule
Wealth, 5th percentile & 9.5777 & 11.4131\\
Wealth, median & 34.8712 & 33.3047\\
Wealth, 95th percentile & 145.7902 & 123.7567\\
Consumption, 5th percentile & 0.4575 & 0.5362\\
Consumption, median & 1.4064 & 1.4232\\
Consumption, 95th percentile & 5.1832 & 4.8966\\
Risky share, median (\%) & 86.0925 & 75.8325\\
Probability of consumption below 0.8 (\%) & 16.595 (0.2355) & 11.22 (0.2086)\\
\bottomrule
\end{tabular}
\end{table}

The probabilities that the upper and the lower standard are revised at
least once within twenty years are $49.5119\%$ and $22.7809\%$. These are
exact first passage probabilities of the dual process, see Appendix
\ref{app:numerics}, where we also report checks of the simulation against
the exact budget and the exact value.

\subsection{The value of the right to revise}\label{sec:welfare}

To measure the value of the right to revise, we keep the flow utility, the
inherited standards and the financial market fixed. For a subset
$\mathcal I\subseteq\{L,H\}$, let $V^{\mathcal I}$ be the value function when
the standards in $\mathcal I$ are fixed forever and the other standard can
be revised. We define the willingness to pay for the right to revise both
standards as the fraction $\omega_{\mathcal I}(x)\in[0,1)$ of wealth such that
\begin{equation}\label{eq:wtp}
 V\bigl((1-\omega_{\mathcal I}(x))x,\ell,h\bigr)=V^{\mathcal I}(x,\ell,h).
\end{equation}
Since the restriction reduces the admissible class, we have
$V\ge V^{\mathcal I}$,
and \eqref{eq:wtp} has a unique solution because $V$ is strictly increasing
in $x$ and tends to $-\infty$ as $x\downarrow0$, see Appendix
\ref{app:logformulas}. Note that both sides of \eqref{eq:wtp} are evaluated with the
dual variable that clears the respective budget.

Figure \ref{fig:summary}(b) shows the willingness to pay. At the initial
wealth $25$ neither standard is revised at time zero, and yet
$\omega_{\{L,H\}}(25)=5.3565\%$. The right to revise the standards later is
valuable before it is exercised. The corresponding values are $9.8383\%$
at a wealth of $10$ and $13.5926\%$ at a wealth of $60$, and on the wealth
range $[7,70]$ of Figure \ref{fig:summary}(b) the smallest value is
$4.8396\%$, which is attained at $x=19.6383$. The two sides matter at
different wealth levels. At a wealth of $10$ the right to lower the lower
standard is worth $8.832\%$ of wealth when the upper standard is already
adjustable, and the right to raise the upper standard is worth $1.2957\%$
when the lower standard is already adjustable. At a wealth of $60$ these
values are $0.1741\%$ and $13.4829\%$. The flexibility of the lower
standard is valuable at low wealth and the flexibility of the upper
standard at high wealth.

Combining Figure \ref{fig:summary}(b) with Table \ref{tab:simulation}, we
can see that welfare and protection against low consumption are different
things. In the baseline example the right to revise raises the value of the
problem and the risky share (see Figure \ref{fig:policy}), and at year twenty
it also raises the probability that consumption is below $0.8$. As shown in
Section \ref{sec:simulation}, the sign of the latter comparison depends on
the horizon. Thus, if we evaluated the right to revise only by how often
consumption is low, we would overlook the value of having a larger choice
set.

\subsection{Smooth departure losses}\label{sec:smoothing}

The intervals of constant consumption at the capacity limits in the previous
subsections are due to the kink of the departure loss. One may wonder whether
consumption is still insensitive to wealth near the capacity limit if the
marginal loss increases smoothly instead of jumping. To answer this question,
for $\varepsilon>0$ we consider the smooth loss
\begin{equation}\label{eq:smoothloss}
 \Phi_i^\varepsilon(d):=k_id+(K_i-k_i)\,\varepsilon\Bigl[
 \log\bigl(1+e^{(d-\delta_i)/\varepsilon}\bigr)
 -\log\bigl(1+e^{-\delta_i/\varepsilon}\bigr)\Bigr],\qquad d\ge0,
\end{equation}
in place of \eqref{eq:tiers}. It is easy to check that $\Phi_i^\varepsilon$
is convex, that $\Phi_i^\varepsilon(0)=0$, and that its derivative is
increasing with values between $k_i$ and $K_i$. Therefore Proposition
\ref{prop:convex} can be applied to $\Phi_i^\varepsilon$. Let
$m_H^\varepsilon:=1-(\Phi_H^\varepsilon)'$ and
$m_L^\varepsilon:=1+(\Phi_L^\varepsilon)'$, evaluated at the optimal gap.
For consumption outside the reference interval the first order condition is
$y\hat c=m_i^\varepsilon$, and differentiation yields
\begin{equation}\label{eq:elasticity}
 -\frac{\partial\log\hat c}{\partial\log y}
 =\frac{m_i^\varepsilon}{m_i^\varepsilon+(\Phi_i^\varepsilon)''}\in(0,1).
\end{equation}
Consumption responds to the dual variable everywhere outside the reference
interval, but the response is small near the capacity limit, where the
curvature of the loss is large.

\begin{figure}[t]
\centering
\includegraphics[width=\textwidth]{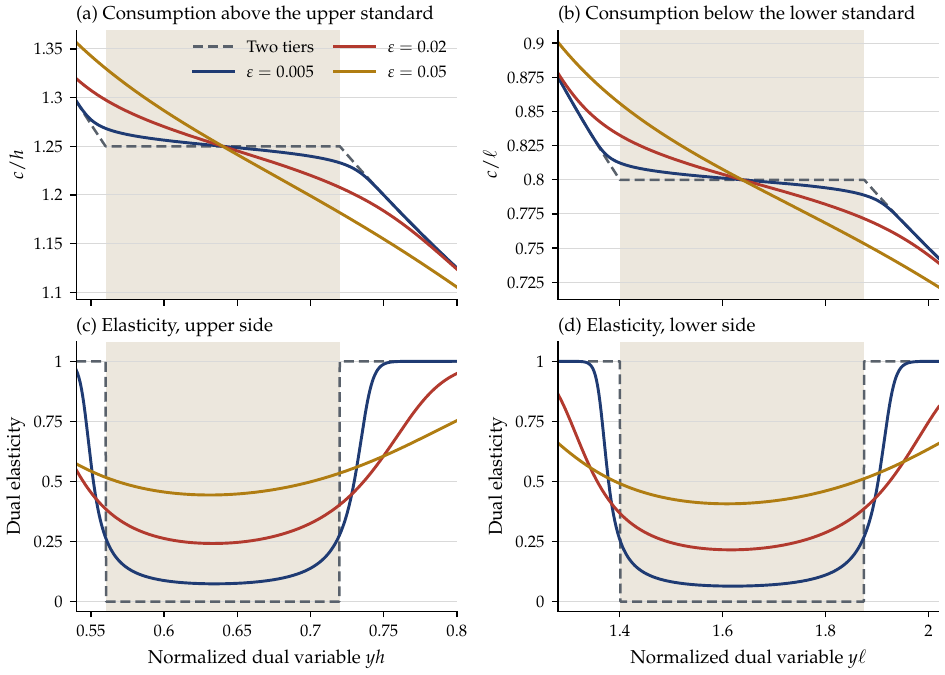}
\caption{Consumption under the smooth departure losses \eqref{eq:smoothloss}
with three values of $\varepsilon$, compared with consumption under the two
cost tiers \eqref{eq:tiers}. In the top panels we plot consumption divided by
the standard, and in the bottom panels the elasticity \eqref{eq:elasticity}
of consumption with respect to the dual variable. The shaded band corresponds
to the interval on which consumption is constant in the case of two cost
tiers. For every specification, the dual states shown in the figure belong to
the inaction region.}
\label{fig:smoothing}
\end{figure}

In Figure \ref{fig:smoothing} we keep the baseline parameters and take
$\varepsilon=0.005$, $0.02$ and $0.05$. When $\varepsilon=0.005$, the
elasticity \eqref{eq:elasticity} at the center of the interval on which
consumption was constant is only $0.0741$ on the upper side and $0.0645$ on
the lower side, and when $\varepsilon=0.02$ it is $0.2424$ and $0.2162$,
respectively. On the other hand, the normalized triggers are hardly affected
by the smoothing. We have $(T_H,T_L)=(0.4971,2.2043)$ for the two tiers and
$(0.4965,2.2057)$, $(0.4945,2.2108)$ and $(0.4907,2.2218)$ for
$\varepsilon=0.005$, $0.02$ and $0.05$, respectively. The following proposition shows that
the value functions converge uniformly.

\begin{proposition}\label{prop:smoothing}
Let $V^\varepsilon$ and $J^\varepsilon$ be the value function and the dual
value function for the losses \eqref{eq:smoothloss}, and $V^0$ and $J^0$
those for the losses \eqref{eq:tiers}, with the same market, the same
consumption limits and the same revision costs. Let
$C_\varepsilon:=(\varepsilon\log2/\rho)\max_{i\in\{H,L\}}(K_i-k_i)$. Then, for
all $x,y>0$ and $(\ell,h)\in\cS$,
\[
 \bigl|V^\varepsilon(x,\ell,h)-V^0(x,\ell,h)\bigr|\le C_\varepsilon
 \qquad\text{and}\qquad
 \bigl|J^\varepsilon(y,\ell,h)-J^0(y,\ell,h)\bigr|\le C_\varepsilon .
\]
\end{proposition}

\begin{proof}
See Appendix \ref{app:smoothing}.
\end{proof}

\section{Concluding remarks}\label{sec:conclusion}

We have studied the optimal consumption and portfolio choice problem of an
agent who has two spending standards and can revise them irreversibly by
paying utility costs. In our model a departure of consumption from the
reference interval can be handled in two ways, either by bearing a flow loss
while the departure lasts or by expanding the interval once and for all. We
have shown exactly when these two revision decisions separate in the dual
problem, and for this class of preferences we have derived the dual problem,
which becomes a singular control problem with two monotone controls. The dual
value function is obtained as an integral of the value functions of optimal
stopping problems, the two free boundaries are characterized by integral
equations, and the verification theorem and the duality theorem are
established for a general class of felicity functions. The optimal
consumption, portfolio and revision strategies are provided in feedback form.

Our results show that the shape of the departure loss matters for more than
the location of the free boundaries. When the revision cost does not exceed
an explicit critical value, the agent follows the consumption records
voluntarily, although departures are allowed. When there are several cost
tiers, consumption is constant on several wealth intervals even with two
standards, and the tiers which lie beyond the revision trigger are never
used. We have also seen that the right to revise has a positive value before
it is exercised, that the risky share decreases as the revision costs
increase, and that the effect of the right to revise on the probability of
low consumption depends on the horizon.

There are several limitations of our analysis. We have assumed a constant
investment opportunity and a complete market, and the standards in our model
can move only outward. If the investment opportunity is stochastic, the additional state variable
enters the optimal stopping problems, and the one dimensional stopping
problems and the integral formula of this paper are no longer available,
although the additive separation of the two controls may survive in a
complete market. If labor income cannot be hedged or if the standards can be
moved back, the two revision decisions interact with each other. We should also mention that the numerical results in
this paper are intended to illustrate the mechanisms of the model and that
the parameters are not calibrated to data. It would be an interesting topic
for future research to extend our analysis in these directions and to
confront the model with data on expenditure and portfolio holdings.

\appendix

\section{Proofs}\label{app:proofs}

In this appendix we frequently use the constant
\[
 \vartheta:=\frac{2}{\theta^2(n_1-n_2)}
\]
and the identities $n_1n_2=-2\rho/\theta^2$ and
$(n_1-1)(1-n_2)=2r/\theta^2$, which follow from \eqref{eq:quadratic}.
In particular, the representation \eqref{eq:resolvent} yields $\Xi_1=1/\rho$ and
$\Xi_{\mathrm{id}}(y)=y/r$ for the identity function $\mathrm{id}(y)=y$.

\subsection{Proof of Proposition \ref{prop:separation}}\label{app:separation}

Let $y>0$ and $(\ell,h)\in\cS$. We first show that
\begin{equation}\label{eq:inside}
 \tF(y,\ell,h)=\tU(y)\qquad\text{whenever }U'(h)\le y\le U'(\ell).
\end{equation}
In this case $I(y)\in[\ell,h]\subseteq\Gamma(\ell,h)$ and
$F(I(y),\ell,h)=U(I(y))$ by Assumption \ref{ass:flow}(c). Hence
$\tF(y,\ell,h)\ge\tU(y)$, and \eqref{eq:inside} follows from
\eqref{eq:Ftbounds}.

\emph{Sufficiency.} Suppose that \eqref{eq:tails} holds. Let $y>U'(\ell)$.
Then $I(y)<\ell$ and the function $c\mapsto U(c)-yc$ is decreasing on
$[\ell,\infty)$. It follows from \eqref{eq:FleU} that
\[
 F(c,\ell,h)-yc\le U(c)-yc\le U(\ell)-y\ell=F(\ell,\ell,h)-y\ell
 \qquad\text{for all }c\in\Gamma(\ell,h),\ c\ge\ell .
\]
That is, the supremum in \eqref{eq:conjugate} can be restricted to
$[a(\ell),\ell]$. On this interval $F(c,\ell,h)=F(c,\ell,\ell)$ by
\eqref{eq:tails}, and we deduce that
$\tF(y,\ell,h)=\tU(y)-\lambda_L(y,\ell)$. Moreover, $\lambda_H(y,h)=0$
since $y>U'(\ell)\ge U'(h)$. Similarly,
$\tF(y,\ell,h)=\tU(y)-\lambda_H(y,h)$ and $\lambda_L(y,\ell)=0$ for
$y<U'(h)$. Together with \eqref{eq:inside}, this proves
\eqref{eq:decomposition} for all $y>0$. The dual losses are nonnegative by
\eqref{eq:Ftbounds}, and \eqref{eq:decomposition} implies
\eqref{eq:fourpoint}.

\emph{Necessity.} Suppose that $\tF$ is separable. We proceed in three steps.

\noindent(Step 1) Let $h'\ge h$ and $y\ge U'(\ell)$. Then $I(y)\le\ell$, and
we can apply \eqref{eq:fourpoint} with
$(\ell_1,\ell_2,h_1,h_2)=(\ell,I(y),h,h')$. By \eqref{eq:inside},
$\tF(y,I(y),h)=\tF(y,I(y),h')=\tU(y)$. We can deduce that
\begin{equation}\label{eq:noupper}
 \tF(y,\ell,h')=\tF(y,\ell,h)\qquad\text{for all }y\ge U'(\ell),\ h'\ge h .
\end{equation}
Similarly, \eqref{eq:fourpoint} with
$(\ell_1,\ell_2,h_1,h_2)=(\ell,\ell',h,I(y))$ yields
\begin{equation}\label{eq:nolower}
 \tF(y,\ell',h)=\tF(y,\ell,h)\qquad\text{for all }y\le U'(h),\ \ell'\le\ell .
\end{equation}

\noindent(Step 2) Let $\underline a(\ell,h)$ and $\bar b(\ell,h)$ be the
left and the right endpoint of $\Gamma(\ell,h)$. Suppose that
$\underline a(\ell,h')<\underline a(\ell,h)=:\underline a$ for some
$h'\ge h$, and choose $c\in(\underline a(\ell,h'),\underline a)$. For
$y\ge U'(\underline a)$ the function $d\mapsto U(d)-yd$ is decreasing on
$[\underline a,\infty)$, and \eqref{eq:FleU} gives
$\tF(y,\ell,h)\le U(\underline a)-y\underline a$. On the other hand,
$\tF(y,\ell,h')\ge F(c,\ell,h')-yc$. Since $\underline a-c>0$, we have
$F(c,\ell,h')-yc>U(\underline a)-y\underline a$ for sufficiently large $y$,
which contradicts \eqref{eq:noupper}. Thus $\underline a(\ell,h)$ does not
depend on $h$, and we denote it by $a(\ell)$.

Suppose next that $\bar b(\ell',h)>\bar b(\ell,h)=:\bar b$ for some
$\ell'\le\ell$, and choose $c\in\Gamma(\ell',h)$ with $c>\bar b$. Since $F$
is strictly increasing in $c$ and satisfies Assumption \ref{ass:flow}(b),
\[
 \tF(y,\ell,h)\le F(\bar b,\ell,h)\le F(\bar b,\ell',h)<F(c,\ell',h)
 \qquad\text{for all }y>0 .
\]
On the other hand, $\tF(y,\ell',h)\ge F(c,\ell',h)-yc>F(\bar b,\ell',h)$ for
sufficiently small $y$, which contradicts \eqref{eq:nolower}. Hence
$\bar b(\ell,h)$ does not depend on $\ell$, and we denote it by $b(h)$.

\noindent(Step 3) Let $c\in\Gamma(\ell,h)$ with $0<c<\ell$. Then
$c\in\Gamma(\ell,\ell)$ by Step 2. Since $F(\cdot,\ell,\ell)$ is concave and
strictly increasing, there exists $y>0$ such that
$F(d,\ell,\ell)\le F(c,\ell,\ell)+y(d-c)$ for all $d\ge0$. Taking $d=\ell$
and using \eqref{eq:FleU} and the concavity of $U$, we obtain
\[
 y\ge\frac{U(\ell)-F(c,\ell,\ell)}{\ell-c}\ge\frac{U(\ell)-U(c)}{\ell-c}
 \ge U'(\ell).
\]
Since $c$ attains the supremum in \eqref{eq:conjugate} for the standards
$(\ell,\ell)$, it follows from \eqref{eq:noupper} that
\[
 F(c,\ell,\ell)-yc=\tF(y,\ell,\ell)=\tF(y,\ell,h)\ge F(c,\ell,h)-yc .
\]
Together with Assumption \ref{ass:flow}(b), we deduce that
$F(c,\ell,h)=F(c,\ell,\ell)=:f_L(c,\ell)$. If $c=0$, the same identity is obtained by letting $c\downarrow0$. Next, let
$c\in\Gamma(\ell,h)$ with $c>h$, and let $y$ be a supergradient of
$F(\cdot,h,h)$ at $c$. By the same reasoning as above,
\[
 0<y\le\frac{F(c,h,h)-U(h)}{c-h}\le\frac{U(c)-U(h)}{c-h}\le U'(h),
\]
and it follows from \eqref{eq:nolower} that
$F(c,\ell,h)=F(c,h,h)=:f_H(c,h)$. This completes the proof of
\eqref{eq:tails}.
\hfill$\square$

\subsection{Proof of Lemma \ref{lem:budget}}\label{app:budget}

\emph{Necessity.} Suppose that there exists a portfolio process $\pi$
satisfying condition (i) of Definition \ref{def:admissible} such that
$X_t:=X^{c,\pi}_t\ge0$ for all $t\ge0$. Since
$\dd\cH_t=-r\cH_t\,\dd t-\theta\cH_t\,\dd B_t$ and $\mu-r=\sigma\theta$,
It\^o's formula gives
\begin{equation}\label{eq:deflated}
 \dd\Bigl(\cH_tX_t+\int_0^t\cH_sc_s\,\dd s\Bigr)
 =\cH_t(\sigma\pi_t-\theta X_t)\,\dd B_t .
\end{equation}
The process on the left-hand side is a nonnegative local martingale and
therefore a supermartingale. It follows that
$\E\bigl[\int_0^T\cH_tc_t\,\dd t\bigr]\le x$ for every $T>0$, and
\eqref{eq:budget} follows from the monotone convergence theorem.

\emph{Sufficiency.} Suppose that \eqref{eq:budget} holds and let us define
the martingale
\[
 M_t:=\E\left[\int_0^\infty\cH_sc_s\,\dd s\,\Big|\,\mathcal F_t\right],
 \qquad t\ge0 .
\]
By the martingale representation theorem there exists an $\mathbb F$-progressively
measurable process $\varphi$ with $\int_0^t\varphi_s^2\,\dd s<\infty$ almost
surely for all $t\ge0$ such that $M_t=M_0+\int_0^t\varphi_s\,\dd B_s$. Let
\[
 \widehat X_t:=\frac{1}{\cH_t}\Bigl(M_t-\int_0^t\cH_sc_s\,\dd s\Bigr)
 =\frac{1}{\cH_t}\,\E\left[\int_t^\infty\cH_sc_s\,\dd s\,\Big|\,\mathcal F_t\right]\ge0,
 \qquad
 \pi_t:=\frac{1}{\sigma}\Bigl(\frac{\varphi_t}{\cH_t}+\theta\widehat X_t\Bigr).
\]
The process $\widehat X$ is continuous, and $\pi$ satisfies condition (i)
of Definition \ref{def:admissible}, since $\widehat X$ and $1/\cH$ are
bounded on compact time intervals. Applying It\^o's formula to
$\widehat X_t=\cH_t^{-1}(M_t-\int_0^t\cH_sc_s\,\dd s)$, we can easily check
that $\widehat X$ satisfies \eqref{eq:wealth} with the initial wealth
$M_0\le x$. Investing the remaining wealth $x-M_0$ in the riskless asset
gives $X^{c,\pi}_t=\widehat X_t+(x-M_0)e^{rt}\ge0$. If \eqref{eq:budget}
holds with equality, then $M_0=x$ and \eqref{eq:wealthrep} follows for this
portfolio. The same representation holds for every portfolio $\pi$ with
$X_t=X^{c,\pi}_t\ge0$. To see this, let $S_t$ denote the supermartingale on
the left-hand side of \eqref{eq:deflated}. By the supermartingale property
and the monotone convergence theorem, $S_t\ge M_t$ for all $t\ge0$, and
$\E[S_t]\le x=\E[M_t]$. Hence $S_t=M_t$ almost surely.
\hfill$\square$

\subsection{Proof of Lemma \ref{lem:bounds}}\label{app:bounds}

(a) The function $\tU$ is convex and continuously differentiable with
$\tU'=-I$. Let $y>0$. For $0<\eta\le y$ we have
$|\tU(\eta)|\le|\tU(y)|+\int_\eta^yI(s)\,\dd s$, and Tonelli's theorem and
Assumption \ref{ass:merton} yield
\[
 \int_0^y\eta^{-n_2-1}\int_\eta^yI(s)\,\dd s\,\dd\eta
 =\frac{1}{-n_2}\int_0^ys^{-n_2}I(s)\,\dd s<\infty .
\]
For $\eta\ge y$ we have $|\tU(\eta)|\le|\tU(y)|+I(y)(\eta-y)$ since $I$ is
decreasing, and $\int_y^\infty\eta^{-n_1}\,\dd\eta<\infty$ since $n_1>1$.
We can conclude that the two integrals in part (a) are finite, and
$\Xi_{|\tU|}(y)<\infty$ by Proposition \ref{prop:knudsen}.

(b) Let $\ell'\le\ell$ and $h'\ge h$. By Assumption \ref{ass:flow}(b), the
monotonicity of $\Gamma$ and \eqref{eq:Ftbounds},
\[
 U(\ell)-\ell v\le\tF(v,\ell,h)\le\tF(v,\ell',h')\le\tU(v),
\]
and the first bound follows. For the second bound, let
$c\in\Gamma(\ell',h')$. It follows from \eqref{eq:FleU} that
\begin{equation}\label{eq:half}
 F(c,\ell',h')-vc\le U(c)-\frac v2c-\frac v2c\le\tU(v/2)-\frac v2c .
\end{equation}
The function $c\mapsto F(c,\ell',h')-vc$ is concave and continuous on
$\Gamma(\ell',h')$, where the value at $c=0$ is the right limit. By
\eqref{eq:half} it tends to $-\infty$ as $c\to\infty$. Thus its maximizers
form a nonempty compact interval, and $\hat c(v,\ell',h')$ is well defined.
Taking $c=\hat c(v,\ell',h')$ in \eqref{eq:half}, we obtain
\[
 \frac v2\,\hat c(v,\ell',h')\le\tU(v/2)-\tF(v,\ell',h')
 \le\tU(v/2)-U(\ell)+\ell v .
\]
To see that $\hat c$ is Borel measurable, let $\mathcal C(\ell,h)$ be the
countable set of points
$\underline a+q(\bar b\wedge(\underline a+N)-\underline a)$ with rational
$q\in[0,1]$ and $N\in\mathbb N$, where $\underline a$ and $\bar b$ are the endpoints of
$\Gamma(\ell,h)$. By continuity, $\tF(y,\ell,h)$ is the supremum of
$F(c,\ell,h)-yc$ over $c\in\mathcal C(\ell,h)$ and is Borel measurable. For
$n\in\mathbb N$, the infimum of all $c\in\mathcal C(\ell,h)$ with
$F(c,\ell,h)-yc>\tF(y,\ell,h)-1/n$ is Borel measurable, and these infima
increase to $\hat c(y,\ell,h)$ as $n\to\infty$.

(c) Since $L_t\le\ell$ and $H_t\ge h$, part (b) and the identity
$e^{-\rho t}\cY^y_t=y\cH_t$ yield
\begin{align*}
 \E\left[\int_0^\infty e^{-\rho t}\bigl|\tF(\cY^y_t,L_t,H_t)\bigr|\,\dd t\right]
 &\le\Xi_{\varkappa}(y)=\frac{|U(\ell)|}{\rho}+\frac{\ell y}{r}+\Xi_{|\tU|}(y)<\infty,\\
 \E\left[\int_0^\infty\cH_t\hat c_t\,\dd t\right]
 &\le\frac2y\Bigl(\Xi_{|\tU|}(y/2)+\frac{|U(\ell)|}{\rho}+\frac{\ell y}{r}\Bigr)<\infty .
\end{align*}
The last assertion follows from
$F(\hat c_t,L_t,H_t)=\tF(\cY^y_t,L_t,H_t)+\cY^y_t\hat c_t$. Note that
$\int_0^t\hat c_s\,\dd s<\infty$ almost surely for all $t\ge0$, because
$\cH$ is bounded away from zero on compact time intervals.
\hfill$\square$

\subsection{Proof of Proposition \ref{prop:boundaries}}\label{app:boundaries}

Let $z>0$ be fixed. For $i\in\{H,L\}$ and $\eta>0$, let us define
\[
 g_i(\eta):=q_i(\eta,z)-\rho p_i(z),\quad
 \Theta_H(b):=\int_b^\infty\eta^{-n_1-1}g_H(\eta)\,\dd\eta,\quad
 \Theta_L(b):=\int_0^b\eta^{-n_2-1}g_L(\eta)\,\dd\eta .
\]
Since $\psi_i(\cdot,z)<\infty$, Proposition \ref{prop:knudsen} implies that
$\Theta_H$ and $\Theta_L$ are finite and continuously differentiable on
$(0,\infty)$. Moreover, $G_i(\cdot,z)=\Xi_{g_i}$ is twice continuously
differentiable, $\cL G_i=-g_i$, and by \eqref{eq:resolvent}
\begin{equation}\label{eq:Grep}
\begin{aligned}
 G_H(y,z)&=\vartheta\Bigl[y^{n_2}\int_0^y\eta^{-n_2-1}g_H(\eta)\,\dd\eta
 +y^{n_1}\Theta_H(y)\Bigr],\\
 G_L(y,z)&=\vartheta\Bigl[y^{n_2}\Theta_L(y)
 +y^{n_1}\int_y^\infty\eta^{-n_1-1}g_L(\eta)\,\dd\eta\Bigr].
\end{aligned}
\end{equation}

\noindent(Step 1) We consider the upper side. By Assumption
\ref{ass:gains}(a) and \eqref{eq:gainzero}, the function $g_H$ is continuous
and nonincreasing with $g_H(0+)>0$ and $g_H(\eta)=-\rho p_H(z)<0$ for
$\eta\ge U'(z)$. Consequently, there exists $y_H\in(0,U'(z))$ such that $g_H>0$ on
$(0,y_H)$ and $g_H\le0$ on $[y_H,\infty)$. Since
$\Theta_H'(b)=-b^{-n_1-1}g_H(b)$, the function $\Theta_H$ is strictly
decreasing on $(0,y_H)$. Moreover, $\Theta_H(b)<0$ for $b\ge y_H$ and
$\Theta_H(0+)=\infty$, since $g_H$ is bounded below by a positive constant
near zero. We can deduce that there exists a unique
$\zeta_H=\zeta_H(z)\in(0,y_H)$ with
$\Theta_H(\zeta_H)=0$, which is \eqref{eq:zetaH}, and
\begin{equation}\label{eq:signH}
 \Theta_H>0\ \text{on }(0,\zeta_H),\qquad\Theta_H<0\ \text{on }(\zeta_H,\infty),
 \qquad g_H(\zeta_H)>0 .
\end{equation}
Differentiating \eqref{eq:Grep}, we can easily check that
\begin{equation}\label{eq:ratioH}
 \frac{\partial}{\partial y}\Bigl(y^{-n_2}G_H(y,z)\Bigr)
 =\frac{2}{\theta^2}\,y^{n_1-n_2-1}\,\Theta_H(y).
\end{equation}
By \eqref{eq:signH} and \eqref{eq:ratioH}, the function
$y\mapsto y^{-n_2}G_H(y,z)$ is strictly increasing on $(0,\zeta_H)$ and
strictly decreasing on $(\zeta_H,\infty)$. Let $\phi$ denote the function on
the right-hand side of \eqref{eq:phi} for $i=H$. We deduce the following
properties.
\begin{itemize}
\item[(i)] $\phi>G_H(\cdot,z)$ on $(\zeta_H,\infty)$, since
$y^{-n_2}G_H(y,z)<\zeta_H^{-n_2}G_H(\zeta_H,z)$ for $y>\zeta_H$.
\item[(ii)] $\phi>0$. For $y\le\zeta_H$ both terms in \eqref{eq:Grep} are
nonnegative and the first one is positive, since $g_H>0$ on $(0,y]$ and
$\Theta_H(y)\ge0$.
\item[(iii)] $\phi$ is continuously differentiable. To see this, note that
the derivative in \eqref{eq:ratioH} is zero at $y=\zeta_H$, and this is
exactly the smooth fit condition
$\zeta_H\partial_yG_H(\zeta_H,z)=n_2G_H(\zeta_H,z)$.
\item[(iv)] On $(0,\infty)\setminus\{\zeta_H\}$ the function $\phi$ is twice
continuously differentiable, and we have $\cL\phi=-g_H<0$ on $(0,\zeta_H)$
and $\cL\phi=0$ on $(\zeta_H,\infty)$.
\end{itemize}
Since $\phi$ is continuously differentiable and its derivative is absolutely
continuous, we can apply It\^o's formula to $e^{-\rho t}\phi(\cY^y_t)$ (see
Section 3.7 of \citet{karatzas1991}). It follows from (iv) that this process
is a nonnegative local supermartingale, and hence it is a supermartingale.
Now let $\tau\in\cT$ be arbitrary. Optional sampling and Fatou's lemma yield
\[
 \E\Bigl[e^{-\rho\tau}G_H(\cY^y_\tau,z)\ind_{\{\tau<\infty\}}\Bigr]
 \le\E\Bigl[e^{-\rho\tau}\phi(\cY^y_\tau)\ind_{\{\tau<\infty\}}\Bigr]\le\phi(y).
\]
Thus $\phi_H(\cdot,z)\le\phi$. For the reverse inequality, consider
$\hat\tau_H(z)$ in \eqref{eq:optimaltimes}. If $y\le\zeta_H$, then
$\hat\tau_H(z)=0$ and the payoff is $G_H(y,z)=\phi(y)$. If $y>\zeta_H$, the
process $e^{-\rho(t\wedge\hat\tau_H(z))}
(\cY^y_{t\wedge\hat\tau_H(z)}/\zeta_H)^{n_2}$ is a martingale with values in
$[0,1]$, since $n_2<0$ is a root of \eqref{eq:quadratic}. Letting
$t\to\infty$, we obtain
$\E\bigl[e^{-\rho\hat\tau_H(z)}\ind_{\{\hat\tau_H(z)<\infty\}}\bigr]
=(y/\zeta_H)^{n_2}$, and the payoff of $\hat\tau_H(z)$ is
$G_H(\zeta_H,z)(y/\zeta_H)^{n_2}=\phi(y)$. We can conclude that $\phi_H(\cdot,z)=\phi$ and that
$\hat\tau_H(z)$ is optimal.

\noindent(Step 2) The lower side is symmetric. The function $g_L$ is
continuous and nondecreasing with $g_L(\eta)=-\rho p_L(z)<0$ for
$\eta\le U'(z)$ and $g_L(\infty)>0$. As in Step 1, there exists $y_L>U'(z)$ such that
$g_L\le0$ on $(0,y_L]$ and $g_L>0$ on $(y_L,\infty)$. Since
$\Theta_L'(b)=b^{-n_2-1}g_L(b)$, we have $\Theta_L<0$ on $(0,y_L]$, the
function $\Theta_L$ is strictly increasing on $(y_L,\infty)$, and
$\Theta_L(\infty)=\infty$ since $\int_1^\infty\eta^{-n_2-1}\,\dd\eta=\infty$.
Thus there exists a unique $\zeta_L=\zeta_L(z)>y_L$ with
$\Theta_L(\zeta_L)=0$, which is \eqref{eq:zetaL}, and
\begin{equation}\label{eq:signL}
 \Theta_L<0\ \text{on }(0,\zeta_L),\qquad\Theta_L>0\ \text{on }(\zeta_L,\infty),
 \qquad g_L(\zeta_L)>0 .
\end{equation}
In this case
\[
 \frac{\partial}{\partial y}\Bigl(y^{-n_1}G_L(y,z)\Bigr)
 =-\frac{2}{\theta^2}\,y^{n_2-n_1-1}\,\Theta_L(y),
\]
and the function $y\mapsto y^{-n_1}G_L(y,z)$ attains its unique maximum at
$\zeta_L$. The properties (i) to (iv) hold for the function in
\eqref{eq:phi} with the two regions interchanged, and for $y<\zeta_L$ the
process $e^{-\rho(t\wedge\hat\tau_L(z))}
(\cY^y_{t\wedge\hat\tau_L(z)}/\zeta_L)^{n_1}$ is a martingale with values in
$[0,1]$. The rest of the proof is the same as in Step 1.
\hfill$\square$

\subsection{Proof of Lemma \ref{lem:monotone}}\label{app:monotone}

The inequalities in \eqref{eq:gap} are contained in Proposition
\ref{prop:boundaries}, and the two limits follow from
$\lim_{z\to\infty}U'(z)=0$ and $\lim_{z\downarrow0}U'(z)=\infty$.

\emph{Monotonicity.} Let us define $e_i(\eta,z):=q_i(\eta,z)/p_i(z)-\rho$
and
\[
 E_H(b,z):=\int_b^\infty\eta^{-n_1-1}e_H(\eta,z)\,\dd\eta,\qquad
 E_L(b,z):=\int_0^b\eta^{-n_2-1}e_L(\eta,z)\,\dd\eta .
\]
Let $0<z_1<z_2$. By Assumption \ref{ass:gains}(b),
$e_H(\cdot,z_2)\le e_H(\cdot,z_1)$. We deduce that
$E_H(\zeta_H(z_1),z_2)\le E_H(\zeta_H(z_1),z_1)=0$, and \eqref{eq:signH}
applied to the level $z_2$ implies that $\zeta_H(z_1)\ge\zeta_H(z_2)$.
Similarly, $e_L(\cdot,z_1)\le e_L(\cdot,z_2)$ yields
$E_L(\zeta_L(z_2),z_1)\le E_L(\zeta_L(z_2),z_2)=0$, and \eqref{eq:signL}
applied to the level $z_1$ implies that $\zeta_L(z_2)\le\zeta_L(z_1)$.

\emph{Continuity.} Let $0<u<v<\infty$. Then Assumption \ref{ass:gains}(b) implies that, for all $z\in[u,v]$ and
$\eta>0$,
\begin{equation}\label{eq:majorant}
 q_H(\eta,z)\le\frac{\max_{[u,v]}p_H}{p_H(u)}\,q_H(\eta,u),\qquad
 q_L(\eta,z)\le\frac{\max_{[u,v]}p_L}{p_L(v)}\,q_L(\eta,v).
\end{equation}
Recall that $\psi_H(\cdot,u)$ and $\psi_L(\cdot,v)$ are finite. Hence, by
Proposition \ref{prop:knudsen}, the functions on the right-hand side of
\eqref{eq:majorant} are integrable with respect to $\eta^{-n_2-1}\dd\eta$ near
zero and with respect to $\eta^{-n_1-1}\dd\eta$ near infinity. Since $q_i$ and
$p_i$ are continuous, we can apply the dominated convergence theorem to the
two integrals in \eqref{eq:resolvent} with $f=q_i(\cdot,z)$ and conclude that
they are continuous in $(y,z)$. This proves the continuity of $\psi_i$ and
$G_i$ on $(0,\infty)^2$. The same holds for
\begin{equation}\label{eq:psiy}
 y\,\partial_y\psi_i(y,z)=\vartheta\Bigl[n_2y^{n_2}\int_0^y\eta^{-n_2-1}q_i(\eta,z)\,\dd\eta
 +n_1y^{n_1}\int_y^\infty\eta^{-n_1-1}q_i(\eta,z)\,\dd\eta\Bigr],
\end{equation}
and for $E_i$. Let $z_0>0$ and $\varepsilon\in(0,\zeta_H(z_0))$. By
\eqref{eq:signH}, $E_H(\zeta_H(z_0)-\varepsilon,z_0)>0>
E_H(\zeta_H(z_0)+\varepsilon,z_0)$. These inequalities remain true for $z$
in a neighborhood of $z_0$, and \eqref{eq:signH} implies that
$|\zeta_H(z)-\zeta_H(z_0)|<\varepsilon$ there. That is, $\zeta_H$ is continuous.
The continuity of $\zeta_L$ follows in the same way. Finally, $\phi_i$ and
$\partial_y\phi_i$ are continuous on $(0,\infty)^2$ by \eqref{eq:phi}, the
continuity of $G_i$, $\partial_yG_i$ and $\zeta_i$, and the smooth fit
condition.
\hfill$\square$

\subsection{Proof of Theorem \ref{thm:verification}}\label{app:verification}

(a) Let $m_t:=\min_{0\le s\le t}\cY^y_s$ and
$M_t:=\max_{0\le s\le t}\cY^y_s$. Since $\zeta_H$ is continuous and
nonincreasing with $\zeta_H(z)\to0$ as $z\to\infty$, the set
$\{z>0:\zeta_H(z)\ge v\}$ is either empty or equal to
$(0,\zeta_H^{-1}(v)]$ with $\zeta_H^{-1}(v)<\infty$, for every $v>0$. Thus,
for $z>h$,
\begin{equation}\label{eq:acquireH}
 H^*_t\ge z\iff\zeta_H(z)\ge m_t\iff\hat\tau_H(z)\le t .
\end{equation}
Similarly, the set $\{z>0:\zeta_L(z)\le v\}$ is either empty or equal to
$[\zeta_L^{-1}(v),\infty)$ with $\zeta_L^{-1}(v)>0$, and for $0<z<\ell$,
\begin{equation}\label{eq:acquireL}
 L^*_t\le z\iff\zeta_L(z)\le M_t\iff\hat\tau_L(z)\le t .
\end{equation}
It follows that $H^*$ is nondecreasing, $L^*$ is nonincreasing, both
processes are $\mathbb F$-adapted, and $0<L^*_t\le\ell\le h\le H^*_t<\infty$.
The events in \eqref{eq:acquireH} and \eqref{eq:acquireL} are closed under
decreasing limits of $t$, since $m$ and $M$ are continuous. Thus $H^*$ and
$L^*$ are right continuous, and left limits exist by monotonicity.

It remains to verify \eqref{eq:finitecost}. By \eqref{eq:acquireH} and
\eqref{eq:acquireL}, the times at which $(L^*,H^*)$ acquires the level $z$
are $\hat\tau_L(z)$ and $\hat\tau_H(z)$. On $\{\hat\tau_i(z)<\infty\}$ we
have $G_i(\cY^y_{\hat\tau_i(z)},z)=\phi_i(\cY^y_{\hat\tau_i(z)},z)>0$, that
is, $p_i(z)<\psi_i(\cY^y_{\hat\tau_i(z)},z)$. As in the proof of Lemma
\ref{lem:representation}, we deduce that
\[
 p_i(z)\,\E\bigl[e^{-\rho\hat\tau_i(z)}\bigr]
 \le\E\Bigl[e^{-\rho\hat\tau_i(z)}\psi_i\bigl(\cY^y_{\hat\tau_i(z)},z\bigr)
 \ind_{\{\hat\tau_i(z)<\infty\}}\Bigr]\le\psi_i(y,z).
\]
Integrating over $z$ and using \eqref{eq:massbound}, we obtain
\[
 \E\left[\int_{[0,\infty)}e^{-\rho t}\,\dd\Lambda^*_t\right]
 \le\int_h^\infty\psi_H(y,z)\,\dd z+\int_0^\ell\psi_L(y,z)\,\dd z<\infty .
\]

(b) By part (a) and Lemma \ref{lem:representation}(b), the representation
\eqref{eq:representation} holds for $(L^*,H^*)$ with
$\tau_i(z)=\hat\tau_i(z)$. Since $\hat\tau_i(z)$ is optimal for Problem
\ref{prob:stopping} by Proposition \ref{prop:boundaries}, we deduce that
\[
 \cJ(y,\ell,h;L^*,H^*)=\Psi(y,\ell,h)+\int_h^\infty\phi_H(y,z)\,\dd z
 +\int_0^\ell\phi_L(y,z)\,\dd z .
\]
Together with the upper bound \eqref{eq:upperbound}, this proves
\eqref{eq:dualvalue}.
\hfill$\square$

\subsection{Proof of Proposition \ref{prop:regularity}}\label{app:regularity}

\noindent(Step 1) We first derive bounds that are uniform in the level.
Since $q_i\ge0$, \eqref{eq:psiy} implies that
$|y\partial_y\psi_i|\le(n_1\vee|n_2|)\psi_i$. Let
\[
 \delta_H:=\E\left[\int_0^\infty e^{-\rho t}\ind_{\{\cY^1_t\le1\}}\,\dd t\right]>0,
 \qquad
 \delta_L:=\E\left[\int_0^\infty e^{-\rho t}\ind_{\{\cY^1_t\ge1\}}\,\dd t\right]>0 .
\]
Since $\cY^y_t=y\cY^1_t$ and $q_H(\cdot,z)$ is nonincreasing, we have
$\psi_H(y,z)\ge\delta_Hq_H(y,z)$. Similarly,
$\psi_L(y,z)\ge\delta_Lq_L(y,z)$. By the equation
$\frac{\theta^2}{2}y^2\partial_{yy}\psi_i=\rho\psi_i-(\rho-r)y\partial_y\psi_i-q_i$,
we obtain $|y^2\partial_{yy}\psi_i|\le C\psi_i$ for a constant $C$ that does not
depend on $z$. In the stopping region, $\phi_i=\psi_i-p_i$ and
$0<\phi_i\le\psi_i$. In the continuation region, $\phi_i$ is a power
function of $y$, and $\phi_i\le\psi_i$ because
$\phi_i(y,z)=\E[e^{-\rho\hat\tau_i(z)}(\psi_i-p_i)(\cY^y_{\hat\tau_i(z)},z)
\ind_{\{\hat\tau_i(z)<\infty\}}]$. We can deduce that there exists a constant $C$ such that
\begin{equation}\label{eq:derivbound}
 \phi_i+|y\,\partial_y\phi_i|+|y^2\,\partial_{yy}\phi_i|\le C\,\psi_i(y,z)
 \qquad\text{for all }z>0\text{ and }y\ne\zeta_i(z).
\end{equation}
Since $\psi_H$ is nonincreasing and $\psi_L$ is nondecreasing in $y$, for
$0<y_1\le y\le y_2$ the right-hand side of \eqref{eq:derivbound} is bounded
by $C\psi_H(y_1,z)$ and $C\psi_L(y_2,z)$, respectively. These functions are
integrable over $z\in(h,\infty)$ and $z\in(0,\ell)$ by \eqref{eq:massbound}.

\noindent(Step 2) Let $\Phi_H(y,h):=\int_h^\infty\phi_H(y,z)\,\dd z$ and
$\Phi_L(y,\ell):=\int_0^\ell\phi_L(y,z)\,\dd z$. By Step 1, Lemma
\ref{lem:monotone} and the dominated convergence theorem, $\Phi_H$ is
continuously differentiable in $y$ with
$\partial_y\Phi_H=\int_h^\infty\partial_y\phi_H\,\dd z$. For fixed $z$, the
function $\partial_y\phi_H(\cdot,z)$ is absolutely continuous. Thus, by
Fubini's theorem,
\[
 \partial_y\Phi_H(y_2,h)-\partial_y\Phi_H(y_1,h)
 =\int_{y_1}^{y_2}\int_h^\infty\partial_{yy}\phi_H(v,z)
 \ind_{\{\zeta_H(z)\ne v\}}\,\dd z\,\dd v .
\]
Let $v_n\to v$. The integrand of the inner integral at $v_n$ converges to
the integrand at $v$ for every $z$ with $\zeta_H(z)\ne v$. Since $\zeta_H$
is strictly decreasing, this holds for all $z$ with at most one exception.
By \eqref{eq:derivbound} and the dominated convergence theorem, the inner
integral is continuous in $v$. We can conclude that $\Phi_H$ is twice
continuously
differentiable in $y$, and the same argument gives the continuity of
$\partial_y\Phi_H$ and $\partial_{yy}\Phi_H$ in $(y,h)$. Moreover,
$\partial_h\Phi_H=-\phi_H(y,h)$ and
$\partial_{yh}\Phi_H=-\partial_y\phi_H(y,h)$, which are continuous by Lemma
\ref{lem:monotone}. The function $\Phi_L$ is treated in the same way, with
$\partial_\ell\Phi_L=\phi_L(y,\ell)$.

\noindent(Step 3) Since $\tF(\cdot,\ell,h)$ is convex and therefore
continuous, $\Psi$ is twice continuously differentiable in $y$ with
$\cL\Psi+\tF=0$ by Proposition \ref{prop:knudsen}. By
\eqref{eq:levels} and Tonelli's theorem,
\[
 \Psi(y,\ell',h')=\Psi(y,\ell,h)+\int_{\ell'}^{\ell}\psi_L(y,z)\,\dd z
 +\int_h^{h'}\psi_H(y,z)\,\dd z,\qquad 0<\ell'\le\ell\le h\le h' .
\]
This implies that $\partial_h\Psi=\psi_H(y,h)$ and $\partial_\ell\Psi=-\psi_L(y,\ell)$.
The derivatives $\partial_y\Psi$, $\partial_{yy}\Psi$,
$\partial_{yh}\Psi=\partial_y\psi_H(y,h)$ and
$\partial_{y\ell}\Psi=-\partial_y\psi_L(y,\ell)$ are continuous by the
representation \eqref{eq:resolvent}, the bound in Lemma
\ref{lem:bounds}(b) and the dominated convergence theorem.

\noindent(Step 4) By \eqref{eq:dualvalue}, $J=\Psi+\Phi_H+\Phi_L$, and part
(a) follows from Steps 2 and 3. Moreover,
\[
 \partial_hJ-p_H(h)=\psi_H(y,h)-p_H(h)-\phi_H(y,h),\qquad
 -\partial_\ell J-p_L(\ell)=\psi_L(y,\ell)-p_L(\ell)-\phi_L(y,\ell),
\]
which is \eqref{eq:gradients}. By Proposition \ref{prop:boundaries},
$G_i\le\phi_i$ with equality exactly in the stopping region. This proves
part (b). For part (c), Step 2 and property (iv) in the proof of Proposition
\ref{prop:boundaries} yield
\begin{equation}\label{eq:residual}
 \cL J+\tF=-\int_h^\infty\bigl(q_H(y,z)-\rho p_H(z)\bigr)\ind_{\{y<\zeta_H(z)\}}\,\dd z
 -\int_0^\ell\bigl(q_L(y,z)-\rho p_L(z)\bigr)\ind_{\{y>\zeta_L(z)\}}\,\dd z .
\end{equation}
Both integrands are nonnegative, and $\cL J+\tF\le0$. If
$\zeta_H(h)<y<\zeta_L(\ell)$, the monotonicity of $\zeta_H$ and $\zeta_L$
implies that $y>\zeta_H(z)$ for all $z>h$ and $y<\zeta_L(z)$ for all
$z<\ell$. Thus both integrals in \eqref{eq:residual} vanish and
$\cL J+\tF=0$. If $y\le\zeta_H(h)$ or $y\ge\zeta_L(\ell)$, one of the two
gradient constraints holds with equality by part (b). Therefore the maximum in \eqref{eq:hjb} is equal to zero in all cases.
\hfill$\square$

\subsection{Proof of Lemma \ref{lem:budgetidentity}}\label{app:budgetidentity}

Throughout this proof, for $y>0$ we denote by $(L^y,H^y)$ the optimal
standards \eqref{eq:optimalstandards} for the initial dual state $y$, and we
write $\hat c^y_t:=\hat c(\cY^y_t,L^y_t,H^y_t)$ and
$\mathfrak B(y):=\E\bigl[\int_0^\infty\cH_t\hat c^y_t\,\dd t\bigr]$. Note that
$\mathfrak B(y)<\infty$ by Lemma \ref{lem:bounds}(c).

(a) Let $v>0$ be given. Recall that $\hat c^y_t\in\Gamma(L^y_t,H^y_t)$ attains
the supremum in \eqref{eq:conjugate} at the dual state $\cY^y_t$ and that
$e^{-\rho t}\cY^v_t=v\cH_t$. Then we have
\[
 \tF(\cY^v_t,L^y_t,H^y_t)\ge F(\hat c^y_t,L^y_t,H^y_t)-\cY^v_t\hat c^y_t
 =\tF(\cY^y_t,L^y_t,H^y_t)-(v-y)e^{\rho t}\cH_t\hat c^y_t .
\]
Taking expectations and using Theorem \ref{thm:verification}, we obtain
\begin{equation}\label{eq:tangent}
 J(v,\ell,h)\ge\cJ(v,\ell,h;L^y,H^y)\ge J(y,\ell,h)-(v-y)\mathfrak B(y)
 \qquad\text{for all }v>0,
\end{equation}
with equality at $v=y$. Since $J$ is differentiable in $y$ by Proposition
\ref{prop:regularity}, \eqref{eq:tangent} implies that
$\partial_yJ(y,\ell,h)=-\mathfrak B(y)$.

(b) For a function $f$ and $\varepsilon>0$, let
$\Delta_\varepsilon f(v):=f(v+\varepsilon)+f(v-\varepsilon)-2f(v)$. Fix
$y>0$ and $z>h$. Evaluating the standards $(L^y,H^y)$ at the dual states
$y\pm\varepsilon$, we obtain from Theorem \ref{thm:verification} that
\begin{equation}\label{eq:seconddiff}
 \Delta_\varepsilon J(\cdot,\ell,h)(y)\ge\E\left[\int_0^\infty e^{-\rho t}
 \Delta_{\varepsilon\cY^1_t}\tF(\cdot,L^y_t,H^y_t)(\cY^y_t)\,\dd t\right],
\end{equation}
because the revision costs cancel. The integrand in \eqref{eq:seconddiff}
is nonnegative by the convexity of $\tF$ in its first argument. Let
\[
 A:=\bigl\{\zeta_H(z)/2\le\cY^y_1\le\zeta_H(z)\bigr\},
\]
and choose $0<a<b$ with $[a,b]\subset(U'(z),U'(\ell))$. On the event $A$ we
have $H^y_t\ge z$ for $t\ge1$ by \eqref{eq:acquireH}. Thus, on
$A\cap\{\cY^y_t\in[a,b]\}$ with $t\ge1$ and for sufficiently small
$\varepsilon$, the three dual states
$\cY^y_t$ and $\cY^y_t\pm\varepsilon\cY^1_t$ lie in $[U'(H^y_t),U'(L^y_t)]$,
and $\tF(\cdot,L^y_t,H^y_t)=\tU$ at these states by \eqref{eq:inside}.
Conditionally on $\cY^y_1$, the random variable $\cY^y_t$ has a lognormal
density that is continuous and positive. Thus there exists $\underline m>0$
such that the measure $\mathbb P(A\cap\{\cY^y_t\in\dd v\})$ has a density
bounded below by $\underline m$ on $[a,b]$, for all $t\in[2,3]$. We now use the fact that, for a convex function $f$, the second difference
$\Delta_\eta f(v)$ is nondecreasing in $\eta$. Since $\cY^1_t\ge a/y$ on
$\{\cY^y_t\ge a\}$, we deduce from \eqref{eq:seconddiff} with
$\eta:=\varepsilon a/y$ that
\begin{equation}\label{eq:curvature}
 \Delta_\varepsilon J(\cdot,\ell,h)(y)\ge\underline m
 \Bigl(\int_2^3e^{-\rho t}\,\dd t\Bigr)\int_a^b\Delta_\eta\tU(v)\,\dd v .
\end{equation}
By a change of variables,
\[
 \int_a^b\Delta_\eta\tU(v)\,\dd v=\int_0^\eta\Bigl[\tU(b+s)-\tU(b-s)
 -\tU(a+s)+\tU(a-s)\Bigr]\dd s .
\]
Note that $\tU'=-I$ is continuous. Thus, if we divide the right-hand side by
$\eta^2$ and let $\eta\downarrow0$, the limit is $I(a)-I(b)>0$. Dividing
\eqref{eq:curvature} by $\varepsilon^2$ and letting
$\varepsilon\downarrow0$, we deduce from Proposition
\ref{prop:regularity}(a) that
\[
 \partial_{yy}J(y,\ell,h)\ge\underline m\,\frac{a^2}{y^2}
 \Bigl(\int_2^3e^{-\rho t}\,\dd t\Bigr)\bigl(I(a)-I(b)\bigr)>0 .
\]

(c) Let $\varepsilon>0$. The strategy that consumes at the constant rate
$r\varepsilon$ after one revision of the standards to
$[\ell\wedge r\varepsilon,h\vee r\varepsilon]$ at time zero has a finite
payoff $w_\varepsilon$ in \eqref{eq:objective}, and
$\E\bigl[\int_0^\infty\cH_tr\varepsilon\,\dd t\bigr]=\varepsilon$. It follows that
$J(y,\ell,h)\ge w_\varepsilon-y\varepsilon$. On the other hand,
\eqref{eq:tangent} with $v=1$ gives
$J(y,\ell,h)\le J(1,\ell,h)-(y-1)\mathfrak B(y)$. For $y>1$ we obtain
\[
 (y-1)\mathfrak B(y)\le J(1,\ell,h)-w_\varepsilon+y\varepsilon,
\]
and $\limsup_{y\to\infty}\mathfrak B(y)\le\varepsilon$. Since
$\varepsilon$ is arbitrary, $\lim_{y\to\infty}\partial_yJ(y,\ell,h)=0$.

Let now $N>h$ and $t\ge0$. Since $\zeta_H(N+1)>0$ and
$U'(N)>0$, for all sufficiently small $y$ we have
$m_t=\min_{0\le s\le t}\cY^y_s\le\zeta_H(N+1)$ and $\cY^y_t<U'(N)$. Then
$L^y_t\le\ell<N<H^y_t$ by \eqref{eq:acquireH}, and the concave function
$c\mapsto F(c,L^y_t,H^y_t)-\cY^y_tc$ has the positive derivative
$U'(N)-\cY^y_t$ at $c=N$. Hence $\hat c^y_t\ge N$. By Fatou's lemma,
\[
 \liminf_{y\downarrow0}\mathfrak B(y)\ge\E\left[\int_0^\infty\cH_t
 \liminf_{y\downarrow0}\hat c^y_t\,\dd t\right]\ge\frac Nr .
\]
Since $N$ is arbitrary, $\lim_{y\downarrow0}\partial_yJ(y,\ell,h)=-\infty$.
\hfill$\square$

\subsection{The quadratic covariation in the proof of Theorem \ref{thm:duality}}\label{app:covariation}

Let $f:=-\partial_yJ$, which is continuously differentiable in
$(y,\ell,h)$ by Proposition \ref{prop:regularity}, and let
$Z_t:=(\cY^*_t,L^*_t,H^*_t)$. Then $X^*_t=f(Z_t)$. Fix $t>0$ and consider
partitions $0=t_0<t_1<\dots<t_n=t$ whose mesh tends to zero. Applying the mean value theorem to each increment, we can write
\[
 X^*_{t_{k+1}}-X^*_{t_k}=\partial_yf(\xi_k)\,\Delta_k\cY^*
 +\partial_\ell f(\xi_k)\,\Delta_kL^*+\partial_hf(\xi_k)\,\Delta_kH^*
\]
for some point $\xi_k$ on the line segment between $Z_{t_k}$ and
$Z_{t_{k+1}}$, where $\Delta_k$ stands for the increment over
$[t_k,t_{k+1}]$. We first consider the terms with $L^*$ and $H^*$. Since these
processes are continuous and monotone on $[0,t]$, we have
\[
 \Bigl|\sum_k\bigl(\partial_\ell f(\xi_k)\Delta_kL^*
 +\partial_hf(\xi_k)\Delta_kH^*\bigr)\Delta_kB\Bigr|
 \le C\bigl(L^*_0-L^*_t+H^*_t-H^*_0\bigr)\max_k|\Delta_kB|\to0,
\]
where $C$ is a bound of the derivatives of $f$ on the convex hull of the
range of the path, which is compact. Next, the uniform continuity of
$\partial_yf$ on this set and
the Cauchy--Schwarz inequality imply that
\[
 \Bigl|\sum_k\bigl(\partial_yf(\xi_k)-\partial_yf(Z_{t_k})\bigr)
 \Delta_k\cY^*\Delta_kB\Bigr|
 \le\max_k\bigl|\partial_yf(\xi_k)-\partial_yf(Z_{t_k})\bigr|
 \Bigl(\sum_k(\Delta_k\cY^*)^2\Bigr)^{1/2}\Bigl(\sum_k(\Delta_kB)^2\Bigr)^{1/2}
\]
converges to zero in probability. Finally, the sum
$\sum_k\partial_yf(Z_{t_k})\Delta_k\cY^*\Delta_kB$ converges in probability to
$\int_0^t\partial_yf(Z_s)\,\dd[\cY^*,B]_s$. Combining these facts with
$\dd[\cY^*,B]_s=-\theta\cY^*_s\,\dd s$ and $\partial_yf=-\partial_{yy}J$, we
conclude that
$[X^*,B]_t=\theta\int_0^t\cY^*_s\partial_{yy}J(Z_s)\,\dd s$.

\subsection{Proof of Proposition \ref{prop:convex}}\label{app:convex}

We write $C:=U^{-1}$ for the inverse of $U$, which is strictly increasing,
strictly convex and continuously differentiable on the range of $U$.

(a) In the variable $u=U(c)$ the flow utility \eqref{eq:gapmodel} is
$u-\Phi_H((u-U(h))^+)-\Phi_L((U(\ell)-u)^+)$. This function is concave in
$u$, and its slopes are bounded below by $1-K_H>0$. Since $U$ is strictly
increasing and concave, $F$ is strictly increasing and concave in $c$. An
expansion of the reference interval reduces the gaps, and $F=U$ on
$[\ell,h]$. That is, Assumption \ref{ass:flow} holds, and $\tF$ is separable by
Proposition \ref{prop:separation} with $a\equiv0$ and $b\equiv\infty$.

Let $y<U'(z)$ and $s=U(z)$. With the gap $d=U(c)-s$ as the variable,
Proposition \ref{prop:separation} gives
\[
 \tU(y)-\lambda_H(y,z)=\sup_{0\le d<U(\infty)-s}\bigl(s+d-\Phi_H(d)-yC(s+d)\bigr),
\]
where $U(\infty):=\lim_{c\to\infty}U(c)\in(-\infty,\infty]$.
Note that $\hat c_H(y,z)\ge z$, because $c\mapsto U(c)-yc$ is increasing on
$(0,z]$. The function in the supremum is strictly concave in $d$ and its
maximizer $\hat d=U(\hat c_H(y,z))-s$ is unique and depends continuously on
$(y,s)$. Since $\hat c_H(y,z)$ is finite, the maximizer stays away from the
open endpoint $U(\infty)-s$, and the envelope argument below can be applied
on a compact interval of gaps.
The first order condition states that $1-yC'(s+\hat d)=\beta_H(y,z)$ is a
slope of $\Phi_H$ at $\hat d$, where a slope at $d=0$ is a number in
$[0,\Phi_H'(0+)]$. Since the function in the supremum is differentiable in
$s$ for fixed $d$, the envelope theorem yields
\[
 q_H(y,z)=-\partial_z\lambda_H(y,z)=U'(z)\bigl(1-yC'(s+\hat d)\bigr)
 =U'(z)\,\beta_H(y,z).
\]
As $y\uparrow U'(z)$ we have $\hat c_H(y,z)\to z$ and $\beta_H(y,z)\to0$.
Thus $q_H$ is continuous on $(0,\infty)^2$. The lower side is treated in
the same way with the gap $d=s-U(c)\in[0,s-U(0+))$, for which the first order condition
states that $yC'(s-\hat d)-1=\beta_L(y,z)$ is a slope of $\Phi_L$ at
$\hat d$. We can conclude that Assumption \ref{ass:separable} holds.

(b) The slopes of a convex function are nondecreasing in the following
sense. If $\beta$ and $\beta'$ are slopes of $\Phi_i$ at $d$ and $d'$ and
$\beta<\beta'$, then $d\le d'$. Let $w_H:=s+\hat d$ and consider the upper
side. If $y$ increases, then $\hat c_H$ and the gap do not increase. If the
gap decreases strictly, $\beta_H$ does not increase. If the gap is
unchanged, then $\hat c_H$ is unchanged and $\beta_H=1-y/U'(\hat c_H)$
decreases. Hence $\beta_H$ is nonincreasing in $y$. Suppose that
$\beta_H(y,z_2)>\beta_H(y,z_1)$ for some $z_1<z_2$. Since
$\beta_H=1-yC'(w_H)$ and $C'$ is strictly increasing, the maximizers satisfy
$w_H(z_2)<w_H(z_1)$. On the other hand, the gap at $z_2$ is not smaller than
the gap at $z_1$, that is,
$w_H(z_2)-U(z_2)\ge w_H(z_1)-U(z_1)$, which implies $w_H(z_2)>w_H(z_1)$.
This is a contradiction, and $\beta_H$ is nonincreasing in $z$. The same
arguments show that $\beta_L$ is nondecreasing in $y$ and in $z$.

Since $0\le\beta_i\le K_i$, we have $\psi_i\le K_iU'(z)/\rho<\infty$. As
$y\downarrow0$, the first order condition
$U'(\hat c_H)=y/(1-\beta_H)\le y/(1-K_H)$ shows that the gap on the upper
side increases to $U(\infty)-U(z)$, and $\beta_H(y,z)$ increases to
$\bar\beta_H(z)$. Similarly, $\beta_L(y,z)$ increases to $\bar\beta_L(z)$ as
$y\to\infty$. Thus Assumption \ref{ass:gains}(a) is equivalent to
\eqref{eq:active}. Assumption \ref{ass:gains}(b) holds because
$q_H/p_H=\rho\beta_H/A_H$ is nonincreasing in $z$ and
$q_L/p_L=\rho\beta_L/A_L$ is nondecreasing in $z$.

(c) We first note that
\begin{equation}\label{eq:betapositive}
 \beta_H(y,z)>0\quad\text{for }y<U'(z),\qquad
 \beta_L(y,z)>0\quad\text{for }y>U'(z).
\end{equation}
If $\beta_H(y,z)=0$ for some $y<U'(z)$, the first order condition gives
$\hat c_H=I(y)>z$. Then zero is a slope of $\Phi_H$ at a positive gap, and
$\Phi_H$ vanishes at this gap, which contradicts Assumption
\ref{ass:convex}. The lower side is the same. Let $z_1<z_2$ and suppose that
$\zeta_H(z_1)=\zeta_H(z_2)=:b$. In the notation of the proof of Lemma
\ref{lem:monotone}, $E_H(b,z_1)=E_H(b,z_2)=0$ and
$e_H(\cdot,z_2)\le e_H(\cdot,z_1)$. By the continuity of $e_H$ in its
first argument, we can deduce that
$e_H(\eta,z_1)=e_H(\eta,z_2)$ for all $\eta\ge b$. Since $b<U'(z_2)$, this
contradicts \eqref{eq:betapositive} and \eqref{eq:gainzero}, which give
$e_H(\eta,z_1)>-\rho=e_H(\eta,z_2)$ for $U'(z_2)\le\eta<U'(z_1)$. We can conclude that
$\zeta_H$ is strictly decreasing. The same argument on the interval
$U'(z_2)<\eta\le U'(z_1)$ shows that $\zeta_L$ is strictly decreasing.
Finally, the substitution $\eta=tU'(z)$ in \eqref{eq:zetaH} and
\eqref{eq:zetaL}, together with
$\int_T^\infty t^{-n_1-1}\,\dd t=T^{-n_1}/n_1$ and
$\int_0^Tt^{-n_2-1}\,\dd t=T^{-n_2}/(-n_2)$, yields \eqref{eq:triggerH} and
\eqref{eq:triggerL}.
\hfill$\square$

\subsection{Proof of Proposition \ref{prop:records}}\label{app:records}

For $z>0$ and $T>0$, let $\cA_H(T,z)$ and $\cA_L(T,z)$ denote the left-hand
sides of \eqref{eq:triggerH} and \eqref{eq:triggerL} with $T_i(z)$ replaced
by $T$. By \eqref{eq:signH} and \eqref{eq:signL},
\begin{equation}\label{eq:signT}
 \cA_H(T,z)<A_H(z)\iff T>T_H(z),\qquad
 \cA_L(T,z)<A_L(z)\iff T<T_L(z).
\end{equation}
Consider the upper side and let $t=y/U'(z)$. The right derivative of
$c\mapsto U(c)-\Phi_H((U(c)-U(z))^+)-yc$ at $c=z$ is $U'(z)(m_H-t)$. It follows that
$\hat c_H(y,z)=z$ and $\beta_H(y,z)=1-t$ for $m_H\le t<1$, and
$\hat c_H(y,z)>z$ for $t<m_H$. A direct integration gives
\begin{equation}\label{eq:recH}
 \cA_H(m_H,z)=n_1m_H^{n_1}\int_{m_H}^1t^{-n_1-1}(1-t)\,\dd t
 =\Upsilon_{n_1}(m_H)=A_H^{\rm rec}.
\end{equation}
Similarly, $\hat c_L(y,z)=z$ and $\beta_L(y,z)=t-1$ for $1<t\le m_L$,
$\hat c_L(y,z)<z$ for $t>m_L$, and
\begin{equation}\label{eq:recL}
 \cA_L(m_L,z)=(-n_2)m_L^{n_2}\int_1^{m_L}t^{-n_2-1}(t-1)\,\dd t
 =\Upsilon_{n_2}(m_L)=A_L^{\rm rec}.
\end{equation}

(a) If $A_H(h)>A_H^{\rm rec}$, then $T_H(h)<m_H$ by \eqref{eq:signT} and
\eqref{eq:recH}. For $T_H(h)U'(h)<y<m_HU'(h)$ the upper standard is kept
because $y>\zeta_H(h)$, the lower standard is kept because
$y<U'(h)\le U'(\ell)<\zeta_L(\ell)$, and
$\hat c(y,\ell,h)=\hat c_H(y,h)>h$. By Lemma \ref{lem:budgetidentity}, the
map $y\mapsto-\partial_yJ(y,\ell,h)$ takes this interval onto an open
interval of wealth levels. The assertion for the lower standard follows in
the same way from \eqref{eq:recL}.

(b) By \eqref{eq:signT}, \eqref{eq:recH} and \eqref{eq:recL}, the
assumption implies that $T_H(z)\ge m_H$ for $z\ge h$ and $T_L(z)\le m_L$ for
$z\le\ell$. By \eqref{eq:acquireH}, $\zeta_H(z)<\min_{0\le s\le t}\cY^*_s$
for every $z>H^*_t$, and the continuity of $\zeta_H$ gives
$\zeta_H(H^*_t)\le\cY^*_t$. Similarly, $\zeta_L(L^*_t)\ge\cY^*_t$ by
\eqref{eq:acquireL}. Thus
\begin{equation}\label{eq:sandwich}
 m_HU'(H^*_t)\le\zeta_H(H^*_t)\le\cY^*_t\le\zeta_L(L^*_t)\le m_LU'(L^*_t),
 \qquad t\ge0 .
\end{equation}
For these dual states the first part of the proof shows that
$c^*_t=L^*_t\vee I(\cY^*_t)\wedge H^*_t$. In particular, $L^*_t\le c^*_t\le H^*_t$ and
$h\vee\sup_{s\le t}c^*_s\le H^*_t$. Suppose that $H^*_t>h$ and let
$s\le t$ be a time at which $\cY^*$ attains its minimum over $[0,t]$. Then
$H^*_s=H^*_t$ and $\cY^*_s=\zeta_H(H^*_s)\in[m_HU'(H^*_s),U'(H^*_s))$, which
implies $c^*_s=H^*_s=H^*_t$. We deduce that
$H^*_t=h\vee\sup_{s\le t}c^*_s$, and the identity for $L^*$ follows in the
same way. Finally, the constraint $c_t\in[L_t,H_t]$ reduces the admissible
class and does not change the payoff of the strategies that satisfy it.
As the optimal strategy satisfies this constraint, we have $V^{\rm rec}=V$.

(c) Suppose that $A_H(z_0)>A_H^{\rm rec}$ for some $z_0\ge h$. Since $A_H$ is
nondecreasing, \eqref{eq:signT} and \eqref{eq:recH} give $T_H(z)<m_H$ for all
$z\ge z_0$. By \eqref{eq:gap} we can choose $z_1>z_0$ such that
$\zeta_H(z_1)<y^*$. Let $\tau:=\inf\{t\ge0:\cY^*_t\le\zeta_H(z_1)\}$. Since
$\log\cY^*$ is a Brownian motion with drift, we have
$\mathbb P(\tau<\infty)>0$. On $\{\tau<\infty\}$ the minimum of $\cY^*$ over
$[0,\tau]$ is $\zeta_H(z_1)$, and $H^*_\tau=z_1$ because $\zeta_H$ is
continuous and strictly decreasing. It follows that
$\cY^*_\tau=T_H(z_1)U'(H^*_\tau)<m_HU'(H^*_\tau)$. Since $\cY^*$ and $H^*$ are
continuous, the inequality $\cY^*_t<m_HU'(H^*_t)$ holds on a time interval of
positive length, and on this interval
$c^*_t=\hat c_H(\cY^*_t,H^*_t)>H^*_t$ by the first part of the proof. The case
$A_L(z_0)>A_L^{\rm rec}$ is treated in the same way, using
$\zeta_L(z)\to\infty$ as $z\downarrow0$.

It remains to compare the value functions. The problem with the constraint
$c_t\in[L_t,H_t]$ is Problem \ref{prob:primal} for the record model of
Example \ref{ex:record} with the same cost potentials, and its conjugate is
$\tF^{\rm rec}(y,\ell,h)=\sup_{\ell\le c\le h}(U(c)-yc)$. We denote the
corresponding dual objective and dual value function by $\cJ^{\rm rec}$ and
$J^{\rm rec}$. Note that $\tF^{\rm rec}\le\tF$ and that, by the first part of
the proof,
\begin{equation}\label{eq:strictconj}
 \tF^{\rm rec}(y,\ell,h)<\tF(y,\ell,h)\qquad\text{if }y<m_HU'(h)\text{ or }
 y>m_LU'(\ell).
\end{equation}
As in Example \ref{ex:recordsolution}, the marginal gains of the record model
are $(U'(z)-y)^+$ and $(y-U'(z))^+$, and $\rho p_i(z)=A_i(z)U'(z)$. Since
$A_H(z)<\bar\beta_H(z)\le K_H<1$ by \eqref{eq:active}, $A_H$ is nondecreasing
and $A_L$ is nonincreasing, it is easy to check that Assumptions
\ref{ass:separable} and \ref{ass:gains} hold for the record model. Thus
Theorem \ref{thm:verification} provides optimal standards
$(L^{\rm r},H^{\rm r})$ for $J^{\rm rec}(y,\ell,h)$, and the computation in
\eqref{eq:recH} shows that the upper free boundary of the record model is
$T^{\rm r}_H(z)U'(z)$ with $\Upsilon_{n_1}(T^{\rm r}_H(z))=A_H(z)$. For
$z\ge z_0$ we have $\Upsilon_{n_1}(T^{\rm r}_H(z))>\Upsilon_{n_1}(m_H)$, and
hence $T^{\rm r}_H(z)<m_H$ because $\Upsilon_{n_1}$ is decreasing on $(0,1]$.
Repeating the argument above for $(L^{\rm r},H^{\rm r})$, we see that, for
every $y>0$, the inequality $\cY^y_t<m_HU'(H^{\rm r}_t)$ holds on a set of
positive $\dd t\otimes\dd\mathbb P$ measure. By \eqref{eq:strictconj},
\[
 J(y,\ell,h)\ge\cJ(y,\ell,h;L^{\rm r},H^{\rm r})
 >\cJ^{\rm rec}(y,\ell,h;L^{\rm r},H^{\rm r})=J^{\rm rec}(y,\ell,h),
 \qquad y>0 .
\]
The same inequality is obtained in the case $A_L(z_0)>A_L^{\rm rec}$. Finally,
the weak duality \eqref{eq:weakduality} for the record model and Theorem
\ref{thm:duality} yield
\[
 V^{\rm rec}(x,\ell,h)\le J^{\rm rec}(y^*,\ell,h)+y^*x
 <J(y^*,\ell,h)+y^*x=V(x,\ell,h).
\]
\hfill$\square$

\subsection{Proofs of Proposition \ref{prop:tiers} and Corollary \ref{cor:counting}}\label{app:tiers}

\emph{Proof of Proposition \ref{prop:tiers}.} We define $u_H:=m_H/a_H$ and $u_L:=m_L/a_L$. Recall from the table in Section
\ref{sec:log} that consumption is at the capacity limit $a_Hh$ if
$yh\le u_H$, and at the capacity limit $a_L\ell$ if $y\ell\ge u_L$. At $T=u_H$ the last two terms in the first line of
\eqref{eq:tieraverage} vanish, and \eqref{eq:hinge} gives
\[
 \cA_H(u_H)=k_H+\frac{u_H^{n_1}\bigl(1-m_H^{1-n_1}\bigr)}{n_1-1}
 =k_H-a_H^{-n_1}\,\frac{m_H-m_H^{n_1}}{n_1-1}
 =k_H-a_H^{-n_1}\bigl(k_H-\Upsilon_{n_1}(m_H)\bigr)=A_H^e .
\]
Similarly,
\[
 \cA_L(u_L)=k_L-a_L^{-n_2}\,\frac{m_L-m_L^{n_2}}{1-n_2}
 =k_L-a_L^{-n_2}\bigl(k_L-\Upsilon_{n_2}(m_L)\bigr)=A_L^e .
\]
Since $k_i-\Upsilon_{\nu_i}(m_i)>0$, $a_H^{-n_1}<1$ and $a_L^{-n_2}<1$, we
have $0<A_i^{\rm rec}<A_i^e<k_i$.

(a) Let $i=H$ and $0<A_H\le A_H^e$. Then $T_H\ge u_H$ by \eqref{eq:signT}.
For $t\ge u_H$ the marginal loss $B_H(t)$ in \eqref{eq:tiergains} coincides
with the marginal loss $(1-t)^+-(m_H-t)^+$ of the proportional loss
$k_Hd$. This means that $T_H$ is also the solution of the trigger equation for the
problem in which $K_H$ is replaced by $k_H$. Note that this problem satisfies
\eqref{eq:active} since $A_H<k_H$. In both problems the optimal strategy
satisfies $\cY^*_tH^*_t\ge T_H\ge u_H$ for all $t\ge0$, as in
\eqref{eq:sandwich}, and hence consumption is never greater than $a_HH^*_t$,
i.e., the upper gap is at most $\delta_H$. Since the two losses are identical
on $[0,\delta_H]$ and the loss with two tiers is not smaller than the
proportional loss, we can conclude that the value functions and the optimal
strategies of the two problems are the same. The proof for $i=L$ is similar.

(b) Let $i=H$ and $A_H^e<A_H<K_H$. In this case \eqref{eq:signT} gives
$T_H<u_H$. Consider the dual states $y$ with
$\max\{M_H/a_H,T_H\}<yh<u_H$. For such $y$ the optimal consumption is $a_Hh$,
the upper standard is not revised since $yh>T_H$, and the lower standard is
not revised since $y\ell\le yh<1<T_L$. Recall from Lemma
\ref{lem:budgetidentity}(b) that $y\mapsto-\partial_yJ(y,\ell,h)$ is strictly
decreasing. Thus the image of this interval is an open interval of wealth
levels on which consumption is constant, and
$\pi^*=(\theta/\sigma)y\,\partial_{yy}J>0$ there by \eqref{eq:optimalpolicy}.
The proof for $i=L$ is similar.
\hfill$\square$

\emph{Proof of Corollary \ref{cor:counting}.} We count the intervals of dual
states on which consumption is constant and both standards are kept. First,
since $T_H<1<T_L$ and $\ell<h$, there is one such interval below $1/h$, on
which consumption is $h$, and one above $1/\ell$, on which consumption is
$\ell$, and both of them are nondegenerate. Second, at the $j$-th change of
the slope on side $i$, consumption is equal to $a_{ij}h$ or $a_{ij}\ell$ on
an interval of dual states whose endpoint on the side of the standard is
$u_{ij}$. By the argument in the proof of Proposition \ref{prop:tiers}(b), the
standard is kept at some dual states of this interval if and only if
$A_i>\cA_i(u_{ij})$. Finally, between these intervals and after a revision at
time zero the product $y\,c^*_0$ is constant, which implies that consumption
is strictly increasing in wealth. Adding up, we obtain the assertion.
\hfill$\square$

\subsection{Proof of Proposition \ref{prop:costs}}\label{app:costs}

We use the notation of Appendix \ref{app:logformulas} and write $r_H:=n_2$
and $r_L:=n_1$. Let $\kappa_H(t):=1-B_H(t)$ and $\kappa_L(t):=1+B_L(t)$. By the
first order conditions in the proof of Proposition \ref{prop:convex},
$\kappa_H(yz)=y\hat c_H(y,z)$ for $yz<1$ and $\kappa_L(yz)=y\hat c_L(y,z)$ for
$yz>1$. Since $\hat c_H(y,z)\ge z$, $\hat c_L(y,z)\le z$ and both are
nonincreasing in $y$, we have
\begin{equation}\label{eq:kappabounds}
 t\le\kappa_H(t)\le1\quad(t\le1),\qquad1\le\kappa_L(t)\le t\quad(t\ge1),\qquad
 t\mapsto\frac{\kappa_i(t)}{t}\ \text{is nonincreasing},
\end{equation}
and $\kappa_H=1$ on $[1,\infty)$, $\kappa_L=1$ on $(0,1]$.

(Step 1) We first collect some properties of $R_H$ and $R_L$. Since $B_H=0$
on $[1,\infty)$ and $B_L=0$ on $(0,1]$, the representation
\eqref{eq:resolvent} and \eqref{eq:Rfunctions} give
\begin{equation}\label{eq:Rtails}
 R_H(t)=R_H(1)\,t^{n_2}\quad(t\ge1),\qquad R_L(t)=R_L(1)\,t^{n_1}\quad(t\le1).
\end{equation}
By Proposition \ref{prop:boundaries}, $N_i(T_i)-A_i=\rho zG_i(\zeta_i(z),z)>0$,
and thus $R_i\le N_i$. It follows from \eqref{eq:kappabounds} that
$B_H(t)\le(1-t)^+$ and $B_L(t)\le(t-1)^+$, which implies
\begin{equation}\label{eq:Rone}
 R_H(1)\le\cK_H(1,1)=a_2,\qquad R_L(1)\le\cK_L(1,1)=a_1 .
\end{equation}
Moreover, using $n_1n_2=-2\rho/\theta^2$, we have
\begin{equation}\label{eq:aone}
 (1-n_2)a_2=\frac{n_1}{n_1-n_2}<1,\qquad(n_1-1)a_1=\frac{-n_2}{n_1-n_2}<1 .
\end{equation}
Since $\phi_i(\cdot,z)$ is
continuously differentiable, so is $R_i$, and $R_i(T_i)=A_i$, $R_i'(T_i)=0$.
Next, $\cA_H$ and $\cA_L$ in \eqref{eq:averages} are continuously
differentiable with
\[
 \cA_H'(T)=\frac{n_1}{T}\bigl(\cA_H(T)-B_H(T)\bigr),\qquad
 \cA_L'(T)=\frac{-n_2}{T}\bigl(B_L(T)-\cA_L(T)\bigr),
\]
and $B_i(T_i)>A_i$ by Proposition \ref{prop:boundaries}. We deduce that $T_H$
and $T_L$ are differentiable functions of $A_H$ and $A_L$, respectively, with
\begin{equation}\label{eq:Tderivative}
 \frac{\partial T_H}{\partial A_H}=-\frac{T_H}{n_1(B_H(T_H)-A_H)}<0,\qquad
 \frac{\partial T_L}{\partial A_L}=\frac{T_L}{(-n_2)(B_L(T_L)-A_L)}>0 .
\end{equation}
The derivative of the right-hand side of \eqref{eq:Rfunctions} with respect
to $T_i$ is zero by the smooth fit condition
$T_iN_i'(T_i)=r_i(N_i(T_i)-A_i)$. Hence, for $T_H/h\le y\le T_L/\ell$,
\begin{equation}\label{eq:ZA}
 \frac{\partial Z}{\partial A_H}(y)=-\Bigl(\frac{yh}{T_H}\Bigr)^{n_2},\qquad
 \frac{\partial Z}{\partial A_L}(y)=\Bigl(\frac{y\ell}{T_L}\Bigr)^{n_1}.
\end{equation}

(Step 2) We show that, for $T_H/h<y<T_L/\ell$,
\begin{equation}\label{eq:Deltabounds}
 \Delta(y)>0\qquad\text{and}\qquad n_2<\frac{y\Delta'(y)}{\Delta(y)}<n_1 .
\end{equation}
Let $\kappa(\eta):=\eta\,\hat c(\eta,\ell,h)=1-B_H(\eta h)+B_L(\eta\ell)$.
The function $\kappa$ is nondecreasing and $\kappa(\eta)/\eta$ is
nonincreasing. Thus $\kappa$ is locally Lipschitz continuous and
$g:=\kappa-\eta\kappa'$ satisfies $0\le g\le\kappa\le1+K_L$ almost
everywhere. Since $\rho\,\Xi_1=1$ and $\rho\,\Xi_{B_i(\cdot z)}(y)=N_i(yz)$,
we have $1-N_H(yh)+N_L(y\ell)=\rho\,\Xi_\kappa(y)$, and differentiation under
the expectation gives $y\,\Xi_\kappa'(y)=\Xi_{\eta\kappa'}(y)$. By
\eqref{eq:Rfunctions},
\[
 \Delta(y)=\rho\,\Xi_g(y)+(1-n_2)\chi_H(yh)^{n_2}+(n_1-1)\chi_L(y\ell)^{n_1},\qquad
 \chi_i:=\bigl(N_i(T_i)-A_i\bigr)T_i^{-r_i}>0 .
\]
Let $\Xi_g=\Xi_g^-+\Xi_g^+$ be the decomposition of $\Xi_g$ into the two
terms of \eqref{eq:resolvent}, so that
$y\,\Xi_g'(y)=n_2\Xi_g^-(y)+n_1\Xi_g^+(y)$ and $\Xi_g^\pm\ge0$. Then
\[
 y\Delta'(y)=n_2\bigl[\rho\,\Xi_g^-(y)+(1-n_2)\chi_H(yh)^{n_2}\bigr]
 +n_1\bigl[\rho\,\Xi_g^+(y)+(n_1-1)\chi_L(y\ell)^{n_1}\bigr].
\]
Since the two brackets are positive and their sum is $\Delta(y)$, we obtain
\eqref{eq:Deltabounds}.

(Step 3) We prove part (b). By \eqref{eq:logwealth},
$\pi^*/x=(\theta/\sigma)\Delta(y)/Z(y)$, where $y$ is determined by
$Z(y)=\rho xy$. Differentiating this identity with respect to $A_i$ for fixed
$x$, we get $\partial y/\partial A_i=y\,\partial_{A_i}Z/\Delta$ and
$(\partial_{A_i}Z+Z'\,\partial y/\partial A_i)/Z=\partial_{A_i}Z/\Delta$.
Moreover, \eqref{eq:ZA} implies
$\partial_{A_i}\Delta=(1-r_i)\,\partial_{A_i}Z$. Therefore
\[
 \frac{\partial}{\partial A_i}\log\frac{\Delta(y)}{Z(y)}
 =\frac{(1-r_i)\,\partial_{A_i}Z}{\Delta}
 +\frac{y\Delta'}{\Delta}\,\frac{\partial_{A_i}Z}{\Delta}
 -\frac{\partial_{A_i}Z}{\Delta}
 =\frac{\partial_{A_i}Z}{\Delta}\Bigl(\frac{y\Delta'}{\Delta}-r_i\Bigr),
\]
which is \eqref{eq:sharederivative} by \eqref{eq:ZA}. The signs follow from
\eqref{eq:Deltabounds}. Since the interval $(x_L,x_H)$ expands as a revision
cost increases by part (a), the risky share at a given wealth level in this
interval is strictly decreasing in $A_H$ and in $A_L$.

(Step 4) We prove part (a). Let $y_H:=T_H/h$ and $y_L:=T_L/\ell$. Then
$x_H=Z(y_H)/(\rho y_H)$, $x_L=Z(y_L)/(\rho y_L)$ and
$\partial_y(Z(y)/(\rho y))=-\Delta(y)/(\rho y^2)$. Since $T_H$ does not depend
on $A_L$ and $T_L$ does not depend on $A_H$, \eqref{eq:ZA} gives
\[
 \frac{\partial x_H}{\partial A_L}=\frac{1}{\rho y_H}
 \Bigl(\frac{T_H\ell}{T_Lh}\Bigr)^{n_1}>0,\qquad
 \frac{\partial x_L}{\partial A_H}=-\frac{1}{\rho y_L}
 \Bigl(\frac{T_Lh}{T_H\ell}\Bigr)^{n_2}<0 .
\]
For the remaining two derivatives we use \eqref{eq:Tderivative} and
\eqref{eq:ZA} to obtain
\[
 \frac{\partial x_H}{\partial A_H}=\frac{1}{\rho y_H}
 \Bigl(\frac{\Delta(y_H)}{n_1(B_H(T_H)-A_H)}-1\Bigr),\qquad
 \frac{\partial x_L}{\partial A_L}=\frac{1}{\rho y_L}
 \Bigl(1-\frac{\Delta(y_L)}{(-n_2)(B_L(T_L)-A_L)}\Bigr).
\]
By $R_i(T_i)=A_i$, $R_i'(T_i)=0$ and \eqref{eq:Rtails}, together with
$T_H\ell/h<1<T_Lh/\ell$,
\[
 \Delta(y_H)=1-A_H-(n_1-1)R_L(1)\Bigl(\frac{T_H\ell}{h}\Bigr)^{n_1},\qquad
 \Delta(y_L)=1+A_L-(1-n_2)R_H(1)\Bigl(\frac{T_Lh}{\ell}\Bigr)^{n_2}.
\]
In view of \eqref{eq:Rone}, \eqref{eq:aone} and $\ell\le h$, it is enough to
show that
\begin{equation}\label{eq:Wbounds}
 1-A_H-n_1\bigl(B_H(T_H)-A_H\bigr)\ge T_H^{n_1},\qquad
 1+A_L+n_2\bigl(B_L(T_L)-A_L\bigr)\ge T_L^{n_2}.
\end{equation}
Let $\kappa:=\kappa_H(T_H)\in[T_H,1)$. By \eqref{eq:averages},
$1-A_H=n_1T_H^{n_1}\int_{T_H}^\infty t^{-n_1-1}\kappa_H(t)\,\dd t$, and
\eqref{eq:kappabounds} gives $\kappa_H(t)\le\min\{\kappa t/T_H,1\}$ for
$t\ge T_H$. A direct integration yields
$(n_1-1)(1-A_H)\le n_1\kappa-\kappa^{n_1}$, and hence the left-hand side of
the first inequality in \eqref{eq:Wbounds}, which is equal to
$n_1\kappa-(n_1-1)(1-A_H)$, is not smaller than
$\kappa^{n_1}\ge T_H^{n_1}$. Similarly, let
$\kappa:=\kappa_L(T_L)\in(1,T_L]$. Then
$1+A_L=(-n_2)T_L^{n_2}\int_0^{T_L}t^{-n_2-1}\kappa_L(t)\,\dd t$ and
$\kappa_L(t)\ge\max\{\kappa t/T_L,1\}$ for $t\le T_L$, which yields
$(1-n_2)(1+A_L)\ge\kappa^{n_2}-n_2\kappa$. Thus the left-hand side of the
second inequality in \eqref{eq:Wbounds}, which is equal to
$(1-n_2)(1+A_L)+n_2\kappa$, is not smaller than
$\kappa^{n_2}\ge T_L^{n_2}$. This completes the proof.
\hfill$\square$

\subsection{Proof of Proposition \ref{prop:smoothing}}\label{app:smoothing}

We first observe that
$0\le\varepsilon\log(1+e^{v/\varepsilon})-v^+\le\varepsilon\log2$ for every
real number $v$. If we apply this inequality to $v=d-\delta_i$ and to
$v=-\delta_i$ in \eqref{eq:smoothloss}, we get
$|\Phi_i^\varepsilon(d)-\Phi_i^0(d)|\le(K_i-k_i)\varepsilon\log2$ for all
$d\ge0$, where $\Phi_i^0$ is the loss in \eqref{eq:tiers}. Since the two gaps
cannot be positive at the same time, the flow utilities $F^\varepsilon$ and
$F^0$ of the two problems satisfy
\[
 F^0(c,\ell,h)-\rho C_\varepsilon\le F^\varepsilon(c,\ell,h)
 \le F^0(c,\ell,h)+\rho C_\varepsilon
\]
for all $c\ge0$ and all standards, where both flow utilities are equal to
$-\infty$ at $c=0$. The same inequalities hold for the conjugates. Moreover,
the two problems have the same admissible strategies and the same revision
costs. Thus, for every strategy, the payoffs in the two primal problems, which
take values in $[-\infty,\infty)$, satisfy the same two inequalities with
$C_\varepsilon$ in place of $\rho C_\varepsilon$, and the same is true for the
two dual problems. The assertion follows by taking suprema.
\hfill$\square$

\section{Explicit formulas, further specifications and numerical implementation}\label{app:additional}

\subsection{Formulas for logarithmic felicity}\label{app:logformulas}

In this subsection we assume that $U(c)=\log c$ and
$P_i(z)=(A_i/\rho)\log z$, and that the departure losses are functions of the
utility gaps as in \eqref{eq:gapmodel}. As in Section \ref{sec:log}, we write
$\beta_i(y,z)=B_i(yz)$. A common scaling of consumption and of both
standards by the factor $1/\lambda$ changes the flow utility by
$-\log\lambda$ and leaves the gaps, the revision costs and the cost
$\cY^y_tc_t$ of consumption at the dual state $\lambda y$ unchanged. We can deduce that
\[
 J(\lambda y,\ell/\lambda,h/\lambda)=J(y,\ell,h)-\frac{\log\lambda}{\rho},
 \qquad\lambda>0,
\]
and differentiation at $\lambda=1$ gives
$-y\,\partial_yJ=1/\rho-h\,\partial_hJ-\ell\,\partial_\ell J$. Let us define
$R_H(yh):=\rho h\,\partial_hJ(y,\ell,h)$ and
$R_L(y\ell):=-\rho\ell\,\partial_\ell J(y,\ell,h)$. By
\eqref{eq:gradients}, \eqref{eq:phi} and
$\rho z\,\psi_i(y,z)=\rho\,\Xi_{B_i}(yz)=:N_i(yz)$,
\begin{equation}\label{eq:Rfunctions}
\begin{aligned}
 R_H(t)&=\begin{cases}
 A_H,& t\le T_H,\\[2pt]
 N_H(t)-\bigl(N_H(T_H)-A_H\bigr)\Bigl(\dfrac{t}{T_H}\Bigr)^{n_2},& t>T_H,
 \end{cases}\\[4pt]
 R_L(t)&=\begin{cases}
 N_L(t)-\bigl(N_L(T_L)-A_L\bigr)\Bigl(\dfrac{t}{T_L}\Bigr)^{n_1},& t<T_L,\\[2pt]
 A_L,& t\ge T_L .
 \end{cases}
\end{aligned}
\end{equation}
Together with Theorem \ref{thm:duality}, this proves \eqref{eq:logwealth}. If
a standard is never revised or is fixed exogenously, then $R_i=N_i$ by
Remark \ref{rem:inactive}.

For piecewise linear losses the functions $N_i$ are combinations of the
resolvents of hinge functions. For $s>0$, the representation
\eqref{eq:resolvent} yields
\begin{align*}
 \cK_H(s,t)&:=\rho\,\Xi_{(s-\,\cdot\,)^+}(t)=\begin{cases}
 s-\dfrac{\rho}{r}\,t+a_1t^{n_1}s^{1-n_1},& t\le s,\\[4pt]
 a_2t^{n_2}s^{1-n_2},& t>s,
 \end{cases}\\
 \cK_L(s,t)&:=\rho\,\Xi_{(\,\cdot\,-s)^+}(t)=\cK_H(s,t)+\frac{\rho}{r}\,t-s,
\end{align*}
where
\[
 a_1:=\frac{2\rho}{\theta^2(n_1-n_2)\,n_1(n_1-1)},\qquad
 a_2:=\frac{2\rho}{\theta^2(n_1-n_2)(-n_2)(1-n_2)} .
\]
For the two cost tiers \eqref{eq:tiergains},
\begin{align*}
 N_H(t)&=\cK_H(1,t)-\cK_H(m_H,t)+\cK_H(m_H,a_Ht)-\cK_H(M_H,a_Ht),\\
 N_L(t)&=\cK_L(1,t)-\cK_L(m_L,t)+\cK_L(m_L,a_Lt)-\cK_L(M_L,a_Lt).
\end{align*}
In the baseline market of Section \ref{sec:policy} we have
$a_1=a_2=1/3$ and $\rho/r=1$.

The dual value function is obtained by integrating the derivatives
$\partial_hJ=R_H(yh)/(\rho h)$ and
$\partial_\ell J=-R_L(y\ell)/(\rho\ell)$. For $0<a<\ell\le h<b$,
\[
 J(y,a,b)-J(y,\ell,h)=\frac1\rho\left[\int_{yh}^{yb}\frac{R_H(t)}{t}\,\dd t
 +\int_{ya}^{y\ell}\frac{R_L(t)}{t}\,\dd t\right].
\]
Note that $\Psi(y,a,b)\le J(y,a,b)\le\Xi_{\tU}(y)$ by \eqref{eq:Ftbounds},
and that $\tF(v,a,b)$ increases to $\tU(v)$ as $a\downarrow0$ and
$b\uparrow\infty$. By the monotone convergence theorem,
$J(y,a,b)\to\Xi_{\tU}(y)$, and we obtain
\begin{equation}\label{eq:logvalue}
 J(y,\ell,h)=-\frac{\log y+1}{\rho}-\frac{\rho-r-\theta^2/2}{\rho^2}
 -\frac1\rho\left[\int_{yh}^\infty\frac{R_H(t)}{t}\,\dd t
 +\int_0^{y\ell}\frac{R_L(t)}{t}\,\dd t\right],
\end{equation}
where the first two terms are the dual value function $\Xi_{\tU}(y)$ of the
problem of \citet{merton1971}. The integrals in \eqref{eq:logvalue} are
elementary. For the hinge functions we have
\begin{align*}
 \int_t^\infty\frac{\cK_H(s,v)}{v}\,\dd v&=\begin{cases}
 s\log\dfrac st-\dfrac{\rho}{r}(s-t)+\dfrac{a_1}{n_1}s^{1-n_1}\bigl(s^{n_1}-t^{n_1}\bigr)
 +\dfrac{a_2}{-n_2}\,s,& t\le s,\\[6pt]
 \dfrac{a_2}{-n_2}\,t^{n_2}s^{1-n_2},& t>s,
 \end{cases}\\
 \int_0^t\frac{\cK_L(s,v)}{v}\,\dd v&=\begin{cases}
 \dfrac{a_1}{n_1}\,t^{n_1}s^{1-n_1},& t\le s,\\[6pt]
 \dfrac{a_1}{n_1}\,s+\dfrac{a_2}{n_2}s^{1-n_2}\bigl(t^{n_2}-s^{n_2}\bigr)
 +\dfrac{\rho}{r}(t-s)-s\log\dfrac ts,& t>s .
 \end{cases}
\end{align*}
The integrals of the power terms in \eqref{eq:Rfunctions} are again power
functions. On the side of the trigger where $R_i=A_i$, the integral is
extended by a logarithmic term.

\paragraph{Benchmark problems and the willingness to pay.}
We now consider the problem in which the standards in a set
$\mathcal I\subseteq\{L,H\}$ are fixed exogenously. By Lemma \ref{lem:representation} and Proposition
\ref{prop:boundaries}, the dual value function $J^{\mathcal I}$ of the
restricted problem is given by \eqref{eq:dualvalue} without the integrals
of the fixed sides, that is, by \eqref{eq:logvalue} with $R_i=N_i$ for
$i\in\mathcal I$. The same holds for a side on which \eqref{eq:active}
fails. The proof of Lemma \ref{lem:budgetidentity}(a) applies without
change. In the specifications of Sections \ref{sec:log} to \ref{sec:smoothing},
where consumption is unrestricted and the slopes of the losses are bounded by
$K_i$, the candidate optimal consumption satisfies
$1-K_H\le y\,\hat c(y,\ell,h)\le1+K_L$. The proof of Lemma
\ref{lem:budgetidentity}(b) applies without the event $A$ if we choose an
interval $[a,b]$ on which $\hat c$ does not depend on the adjustable
standards and $\hat c(a,\ell,h)>\hat c(b,\ell,h)$. In this case the limit of
the second difference is $\hat c(a,\ell,h)-\hat c(b,\ell,h)>0$. If $\ell<h$,
we can take $[a,b]\subset(1/h,1/\ell)$. If $\ell=h$, we can take
$[a,b]\subset(0,1/h)$ when the upper standard is fixed and
$[a,b]\subset(1/\ell,\infty)$ when the lower standard is fixed, because
$\hat c(y,\ell,h)\to\infty$ as $y\downarrow0$ and $\hat c(y,\ell,h)\to0$ as
$y\to\infty$. Since
$e^{-\rho t}\cY^y_t=y\cH_t$, the wealth map of each problem satisfies
\begin{equation}\label{eq:bracket}
 \frac{1-K_H}{\rho y}\le-\partial_yJ^{\mathcal I}(y,\ell,h)
 \le\frac{1+K_L}{\rho y},\qquad y>0 .
\end{equation}
It follows from \eqref{eq:bracket} and Lemma \ref{lem:budgetidentity}(b)
that there exists a unique $y^*$ with
$-\partial_yJ^{\mathcal I}(y^*,\ell,h)=x$, it lies in
$[(1-K_H)/(\rho x),(1+K_L)/(\rho x)]$, and the proof of Theorem
\ref{thm:duality} yields the duality relationship for the value function
$V^{\mathcal I}$ of the restricted problem. Moreover,
$\partial_xV^{\mathcal I}=y^*\ge(1-K_H)/(\rho x)$, which implies that
$V^{\mathcal I}(x,\ell,h)\to-\infty$ as $x\downarrow0$. This holds in
particular for $\mathcal I=\emptyset$. Since $V$ is continuous and strictly
increasing in $x$ and $V\ge V^{\mathcal I}$, the equation \eqref{eq:wtp} has
a unique solution $\omega_{\mathcal I}(x)\in[0,1)$.

\subsection{Further specifications}\label{app:examples}

We present three further specifications with logarithmic felicity. The
figures of this subsection use the baseline market of Section
\ref{sec:policy}, for which $n_1=2$ and $n_2=-1$ and the triggers have
closed forms.

\begin{figure}[t]
\centering
\includegraphics[width=\textwidth]{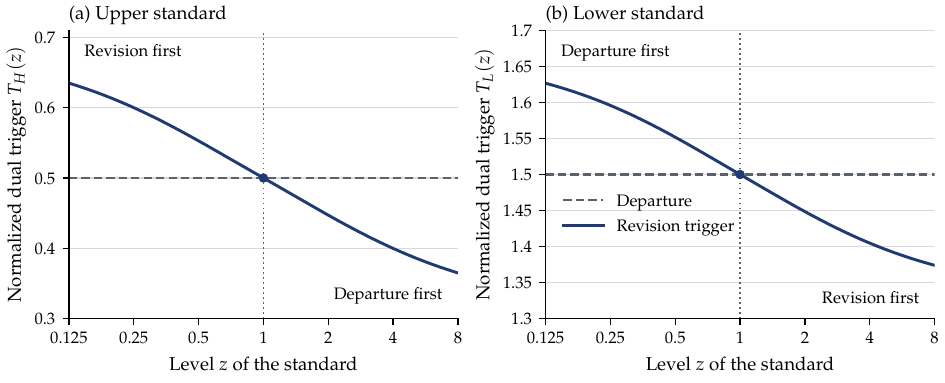}
\caption{Normalized triggers $T_H(z)$ and $T_L(z)$ for proportional losses
with $K_H=K_L=1/2$ and revision costs that depend on the level $z$ of the
standard. The dashed lines are the normalized dual states $m_H=1/2$ and
$m_L=3/2$ at which consumption leaves a fixed standard. The horizontal axis
is logarithmic.}
\label{fig:levelcosts}
\end{figure}

\paragraph{Revision costs that depend on the level.}
Let $\Phi_i(d)=K_id$ and $\rho p_i(z)=A_i(z)/z$, where $A_H$ is
nondecreasing, $A_L$ is nonincreasing and $0<A_i(z)<K_i$ for all $z>0$. If
$A_i(z)\ge K_i$ at some level $z$, this level is inactive in the sense of
Remark \ref{rem:inactive}, which corresponds to $T_H(z)=0$ and
$T_L(z)=\infty$. The marginal losses are
$B_H(t)=\min\{K_H,(1-t)^+\}$ and $B_L(t)=\min\{K_L,(t-1)^+\}$, and
\eqref{eq:triggerH} and \eqref{eq:triggerL} read
\[
 \cK^{\rm tr}_H\bigl(1,T_H(z)\bigr)-\cK^{\rm tr}_H\bigl(1-K_H,T_H(z)\bigr)=A_H(z),
 \qquad
 \cK^{\rm tr}_L\bigl(1,T_L(z)\bigr)-\cK^{\rm tr}_L\bigl(1+K_L,T_L(z)\bigr)=A_L(z).
\]
For $n_1=2$ and $n_2=-1$ the left-hand sides are $(1-T)^2$ for
$1-K_H\le T\le1$ and $K_H-K_HT^2/(1-K_H)$ for $T<1-K_H$ on the upper side,
and $(T-1)^2/(2T)$ for $1\le T\le1+K_L$ and $K_L-K_L(2+K_L)/(2T)$ for
$T>1+K_L$ on the lower side. Solving these equations, we obtain
\begin{align*}
 T_H(z)&=\begin{cases}
 1-\sqrt{A_H(z)},& A_H(z)\le K_H^2,\\[2pt]
 \sqrt{\dfrac{(K_H-A_H(z))(1-K_H)}{K_H}},& A_H(z)>K_H^2,
 \end{cases}\\[4pt]
 T_L(z)&=\begin{cases}
 1+A_L(z)+\sqrt{A_L(z)(2+A_L(z))},& A_L(z)\le\dfrac{K_L^2}{2(1+K_L)},\\[6pt]
 \dfrac{K_L(2+K_L)}{2(K_L-A_L(z))},& A_L(z)>\dfrac{K_L^2}{2(1+K_L)} .
 \end{cases}
\end{align*}
The two branches correspond to the two cases of Proposition
\ref{prop:records}, with $A_H^{\rm rec}=K_H^2$ and
$A_L^{\rm rec}=K_L^2/(2(1+K_L))$. Figure \ref{fig:levelcosts} uses
$K_H=K_L=1/2$ and
\[
 A_H(z)=0.1+\frac{0.3z}{1+z},\qquad A_L(z)=\frac1{24}+\frac{1}{12(1+z)} .
\]
Both costs equal their critical values at $z=1$. An agent with $h<1$ raises
the upper standard before consumption departs from it, and an agent with
$h>1$ first consumes above the standard. On the lower side the order is
reversed. That is, the same agent follows the record rule at some levels of the
standards and tolerates departures at other levels, although the loss
slopes are constant.

\begin{figure}[t]
\centering
\includegraphics[width=\textwidth]{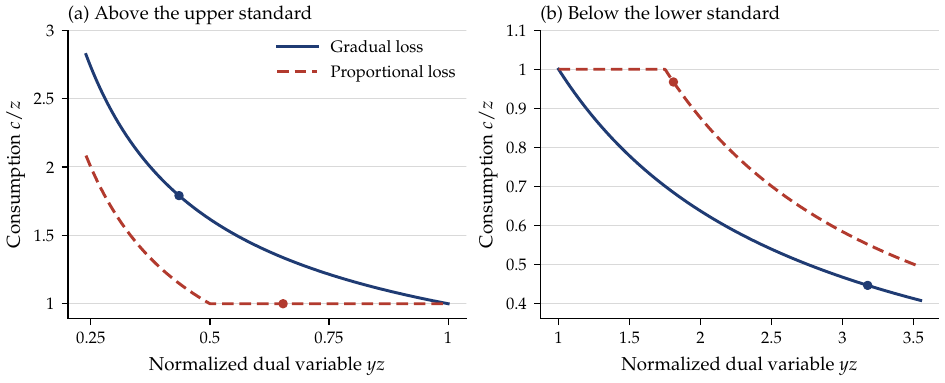}
\caption{Consumption divided by the standard when the standard is fixed, under
the gradual loss $K_i(d-1+e^{-d})$ and under the proportional loss $K_id$.
Each dot indicates the revision trigger. The part of a curve beyond the dot is
the consumption that would be chosen if the standard were never revised.}
\label{fig:gradual}
\end{figure}

\paragraph{Gradual losses.}
Let $\Phi_i(d)=K_i(d-1+e^{-d})$ with $0<K_H<1$ and $K_L>0$. The loss is
convex with $\Phi_i'(0)=0$ and $\Phi_i'\le K_i$. Hence $A_i^{\rm rec}=0$ and
consumption leaves a standard as soon as the normalized dual state $t$
crosses one. With $w=c/z$, the first order conditions are
$tw=1-K_H+K_H/w$ above the upper standard and $tw=1+K_L-K_Lw$ below the
lower standard, and the marginal losses are
\[
 B_H(t)=\frac12\Bigl(1+K_H-\sqrt{(1-K_H)^2+4K_Ht}\Bigr)^+,\qquad
 B_L(t)=\frac{K_L(t-1)^+}{t+K_L} .
\]
Both are smaller than the marginal losses of the proportional loss $K_id$.
By \eqref{eq:averages}, the upper trigger is lower and the lower trigger is
higher than under the proportional loss. The agent departs from a standard
earlier and revises it later. For example, if $K_H=0.5$, $K_L=0.75$, $A_H=0.12$ and $A_L=0.18$, solving
\eqref{eq:logboundaries} numerically, we obtain
$(T_H,T_L)=(0.4352,3.1768)$ under the gradual loss, while
$(T_H,T_L)=(0.6536,1.8092)$ under the proportional loss (see Figure
\ref{fig:gradual}).

\begin{figure}[t]
\centering
\includegraphics[width=\textwidth]{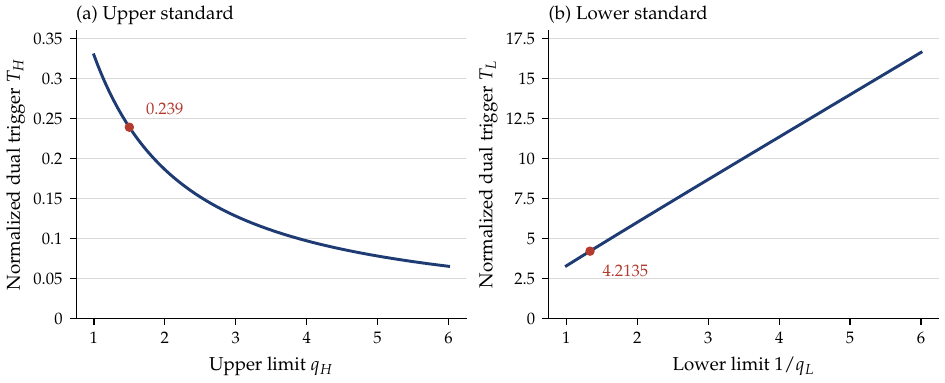}
\caption{Normalized triggers under the consumption limits
$\Gamma(\ell,h)=[q_L\ell,q_Hh]$ with proportional losses and revision costs
$A_i>K_i$. The dots mark the parameter values reported in the text.}
\label{fig:limits}
\end{figure}

\paragraph{Consumption limits.}
We next restrict consumption to $\Gamma(\ell,h)=[q_L\ell,q_Hh]$ with constants
$0<q_L\le1\le q_H<\infty$, and take $\Phi_i(d)=K_id$. By Proposition
\ref{prop:separation} the conjugate $\tF$ is still separable, and the optimal
consumption is obtained by truncating the unrestricted one to
$\Gamma(\ell,h)$. When the ceiling is binding, the derivative of the flow
payoff with respect to $\log h$ is equal to $1-q_Hyh$. When the floor is
binding, the derivative with respect to $-\log\ell$ is equal to
$q_Ly\ell-1$. We can deduce that
\begin{align*}
 B_H(t)&=\min\{K_H,(1-t)^+\}+(1-K_H-q_Ht)^+,\\
 B_L(t)&=\min\{K_L,(t-1)^+\}+(q_Lt-1-K_L)^+ .
\end{align*}
Note that $B_H(0+)=1$ and $B_L(\infty)=\infty$. Thus Assumption
\ref{ass:gains} is satisfied for all $0<A_H<1$ and $A_L>0$. This implies that
the agent revises the standards even when $A_i\ge K_i$, although without the
consumption limits the standards would never be revised in this case. The left-hand sides of the trigger equations are
\begin{gather*}
 \cK^{\rm tr}_H(1,T)-\cK^{\rm tr}_H(1-K_H,T)+\cK^{\rm tr}_H(1-K_H,q_HT),\\
 \cK^{\rm tr}_L(1,T)-\cK^{\rm tr}_L(1+K_L,T)+\cK^{\rm tr}_L(1+K_L,q_LT).
\end{gather*}
For $n_1=2$, $n_2=-1$ and $A_i>K_i$, solving the two quadratic equations
gives
\begin{align*}
 T_H&=\frac{1-A_H}{q_H+\sqrt{q_H^2-(q_H^2-K_H)(1-A_H)/(1-K_H)}},\\
 T_L&=\frac{1+A_L+\sqrt{(1+A_L)^2-(1+K_L)^2+q_LK_L(2+K_L)}}{q_L} .
\end{align*}
For $K_H=0.35$, $K_L=0.6$, $A_H=0.45$, $A_L=0.8$ and
$(q_H,q_L)=(1.5,0.75)$ we obtain $(T_H,T_L)=(0.239,4.2135)$. Figure
\ref{fig:limits} shows that $T_H$ decreases to zero as $q_H\to\infty$ and
that $T_L$ increases without bound as $q_L\downarrow0$. A change of one
limit does not affect the trigger of the other side.

\subsection{Numerical implementation and validation}\label{app:numerics}

We evaluate all policy functions in Section \ref{sec:implications} by the
closed forms in Appendix \ref{app:logformulas}. Numerical root finding is
needed only for the trigger equations \eqref{eq:logboundaries}, which are
solved by a bracketing method for $T_H\in(0,1)$ and $T_L\in(1,\infty)$, and
for the budget equation $-\partial_yJ(y,\ell,h)=x$, for which we use the
interval given by \eqref{eq:bracket}. In order to check the formulas,
our replication code considers the baseline market and also a second market
with $r=0.02$, $\rho=0.05$, $\mu=0.07$ and $\sigma=0.25$, in which the roots
$n_1=1.3508$ and $n_2=-1.8508$ are not integers. For both markets we compare
the resolvents $\cK_i$, their integrals in \eqref{eq:logvalue} and the trigger
functions $\cK^{\rm tr}_i$ with numerical quadrature of the integrals that
define them. We also differentiate \eqref{eq:logvalue} numerically and find
that the wealth map and the risky share in \eqref{eq:logwealth} are
reproduced with relative errors smaller than $10^{-9}$. The code also checks
the smooth fit condition at the triggers and the formulas for
$A_i^{\rm rec}$ and $A_i^e$, and it confirms that the value function of
\citet{merton1971} is recovered when there are no losses. Finally, the
monotonicity in Proposition \ref{prop:costs} and the formula
\eqref{eq:sharederivative} are compared with finite differences for $120$
randomly chosen sets of loss parameters and revision costs in the two
markets.

For the simulation in Section \ref{sec:simulation} we use $10{,}000$
antithetic pairs of Brownian paths. Since the logarithm of the dual process
is a Brownian motion with drift, it can be sampled without discretization
error, and we sample it on the union of three grids with 12, 52 and 252 dates
per year. On each grid we update the standards at the grid dates according to
\eqref{eq:optimalstandards}, using the extremes of the sampled values, and we
charge a revision by the change of the potentials $P_i$ at the date of the
update. The integrals of discounted consumption and of the flow utility are
approximated by the trapezoidal rule. The path in Figure \ref{fig:paths} is
the first simulated path. Because the standards are monitored only at
discrete dates, the simulated strategy is not exactly the optimal one. To see
how large this effect is, we check the two identities
\begin{align*}
 \E\left[\int_0^T\cH_tc^*_t\,\dd t+\cH_TX^*_T\right]&=x,\\
 \E\left[\int_0^Te^{-\rho t}F(c^*_t,L^*_t,H^*_t)\,\dd t
 -\int_{[0,T]}e^{-\rho t}\,\dd\Lambda^*_t
 +e^{-\rho T}V(X^*_T,L^*_T,H^*_T)\right]&=V(x,\ell,h),
\end{align*}
for $T=20$ and $x=25$ by comparing the simulated left-hand sides with the
exact right-hand sides. Table \ref{tab:validation} reports the results for
the agent with adjustable standards. For the agent with fixed standards the
estimates on the grid with 252 dates are $25.0055$ with standard error
$0.0114$ for the budget and $8.3209$ with standard error $0.01$ for the
value, compared with the exact values $25$ and $8.3244$.

\begin{table}[t]
\centering
\caption{Checks of the simulation for the agent with adjustable standards. The
numbers in parentheses are standard errors, which are computed from the
averages over antithetic pairs. In the last two columns we report the
probability (in percent) that the standard is revised at least once within
twenty years.}
\label{tab:validation}
\small
\begin{tabular}{lcccc}
\toprule
Dates per year & Budget & Value & Upper revision & Lower revision\\
\midrule
12 & 24.9864 (0.0068) & 9.6584 (0.0058) & 47.46 (0.1941) & 20.96 (0.2477)\\
52 & 24.9924 (0.0067) & 9.6633 (0.0058) & 48.545 (0.191) & 21.825 (0.249)\\
252 & 24.9955 (0.0066) & 9.6662 (0.0059) & 49.035 (0.19) & 22.175 (0.2494)\\
Exact & 25 & 9.6727 & 49.5119 & 22.7809\\
\bottomrule
\end{tabular}
\end{table}

The exact revision probabilities in the last row of Table
\ref{tab:validation} are obtained as follows. Note that $\log\cY^*$ is a
Brownian motion with drift $\gamma:=\rho-r-\theta^2/2$ and volatility
$\theta$. The upper standard is revised before time $T$ if and only if the
running minimum of $\cY^*$ over $[0,T]$ is less than or equal to $T_H/h$, and
the lower standard is revised before time $T$ if and only if the running
maximum of $\cY^*$ over $[0,T]$ is greater than or equal to $T_L/\ell$. Let
$y^*$ be the initial dual state, and let
$d_H:=\log(y^*h/T_H)>0$ and $d_L:=\log(T_L/(y^*\ell))>0$ denote the distances
from $\log y^*$ to the two triggers. Using the well known distribution of the
running maximum of a Brownian motion with drift, we define
\[
 \mathcal P(d,\gamma,T):=\mathcal N\Bigl(\frac{\gamma T-d}{\theta\sqrt T}\Bigr)
 +e^{2\gamma d/\theta^2}\,\mathcal N\Bigl(\frac{-\gamma T-d}{\theta\sqrt T}\Bigr),
\]
where $\mathcal N$ is the standard normal distribution function. Then the
upper standard is revised before time $T$ with probability
$\mathcal P(d_H,-\gamma,T)$ and the lower standard with probability
$\mathcal P(d_L,\gamma,T)$. For the probability that neither standard is
revised we use the classical series expansion for a Brownian motion with
drift killed at two barriers, which gives $28.7542\%$. Consequently, both
standards are revised with probability $1.0471\%$. As expected, the revision
probabilities are underestimated when the standards are monitored only at
discrete dates. For example, on the grid with 252 dates both standards are
revised on $0.895\%$ of the paths and neither standard is revised on
$29.685\%$ of the paths. We note that the distributions in Table
\ref{tab:simulation} are computed on this grid.

The probabilities of low consumption in Section \ref{sec:simulation} are
computed in a similar way. Let $\bar c:=a_L\ell$ and
$M_T:=\max_{0\le s\le T}\cY^*_s$, so that $L^*_T=\ell\wedge(T_L/M_T)$. By the
table in Section \ref{sec:log}, $c^*_T<\bar c$ holds, up to a null set, if and
only if one of the three disjoint events
\begin{gather*}
 \bigl\{\cY^*_T>M_L/\bar c\bigr\},\qquad
 \bigl\{m_L/\bar c<\cY^*_T\le M_L/\bar c,\ M_T>T_L/\ell\bigr\},\\
 \bigl\{1/\bar c<\cY^*_T\le m_L/\bar c,\ M_T>T_L/\bar c\bigr\}
\end{gather*}
occurs. They correspond to the slopes $M_L$, $m_L$ and $1$ of the flow
utility with respect to $\log c$ on the left of $\bar c$ when $L^*_T=\ell$,
$\bar c<L^*_T<\ell$ and $L^*_T<\bar c$, respectively. For $y^*<m$ and
$u<v\le m$, the reflection principle gives
\[
 \mathbb P\bigl(u<\cY^*_T\le v,\ M_T\ge m\bigr)
 =\Bigl(\frac{m}{y^*}\Bigr)^{2\gamma/\theta^2}
 \Bigl[\mathcal N\bigl(d_m(v)\bigr)-\mathcal N\bigl(d_m(u)\bigr)\Bigr]
\]
with $d_m(w):=(\log(wy^*/m^2)-\gamma T)/(\theta\sqrt T)$,
which can be applied to the second and the third event because
$M_L/\bar c<T_L/\ell$ in the baseline. The probability of the first event is
$1-\mathcal N\bigl((\log(M_L/(\bar cy^*))-\gamma T)/(\theta\sqrt T)\bigr)$.
With fixed standards only the first event is relevant, and $y^*$ is replaced
by the dual variable of the problem with fixed standards. The values in
Section \ref{sec:simulation} are obtained from these formulas with
$\bar c=0.8$.

\section*{Declaration of generative AI use}

During the preparation of this work, the author used Claude (Fable 5.2,
Anthropic) for English proofreading, an overall review of the manuscript, and
its revision and refinement. After using this tool, the author reviewed and
edited the text as needed and takes full responsibility for the content of the
manuscript.

\bibliographystyle{abbrvnat}
\bibliography{references}

\end{document}